\documentclass[a4paper,11pt]{article}
\usepackage{jheppub}
\usepackage{array}
\usepackage{longtable}
\usepackage{tikz}
\usepackage[vcentermath]{youngtab}
\usetikzlibrary{decorations.pathreplacing}

\newcommand\Tr{\mathrm{Tr}}
\newcommand{\cI}{\mathcal{I}}
\newcommand{\PE}{\mathrm{PE}}
\newcommand{\ft}{\mathfrak{t}}
\newcommand{\fq}{\mathfrak{q}}

\hypersetup{pdftitle={The 6d (2,0) index from M2-branes},pdfauthor={Tadashi Okazaki}}

\title{The 6d $(2,0)$ index from M2-branes}
\abstract{
We propose three formulas for the superconformal index of the 6d $(2,0)$ theory on $m$ M5-branes, which appear as the coefficients of the giant graviton expansions of the superconformal index of the ADHM and ABJM theories of $N$ M2-branes.
The first is the 5d $\mathcal{N}=1^*$ $U(m)$ instanton partition function at Higgsed Coulomb branch parameters, a sum over plane partitions,
the second is a contour integral which glues two instanton partition functions together with 2d chiral fermions,
and the third is a sum over the fluxes on $\mathbb{CP}^2$ with instantons and anti-instantons at its fixed points.
In Type IIA string theory they correspond to D4-branes ending on a D6-brane, D4-branes intersecting a D6-brane and D4-branes wrapping $\mathbb{CP}^2$, respectively.
We extend the first formula to the indices with codimension two defects by specializing the Coulomb branch parameters along general embeddings of $\mathfrak{su}(2)$.
We also extend the first formula to the 6d $(2,0)$ theories of type D by Higgsing the instanton partition function of the 5d $\mathcal{N}=1^*$ $SO(2m)$ gauge theory.
Conversely, with our formulas we confirm that the ratio of the M5-brane index to its large $m$ limit admits the giant graviton expansion in terms of M2-brane giant gravitons, whose coefficients are the indices of the M2-branes.
This expansion leads to a conjectural formula for the grand canonical index of the M2-branes.
It is an expectation value in the K-theoretic Donaldson-Thomas theory of $\mathbb{C}^3$ regarded as a deformation of the melting crystal.
Evaluated at other values of its parameters, this formula gives the ratios of the M5-brane indices to their large $m$ limit.
}

\author{Tadashi Okazaki}

\emailAdd{tokazaki@seu.edu.cn}
\affiliation{
School of Physics and Shing-Tung Yau Center, Southeast University,\\
Yifu Architecture Building, No.2 Sipailou, Xuanwu district, Nanjing, Jiangsu, 210096, China}
\allowdisplaybreaks[1]
\begin{document}
\maketitle

\section{Introduction and summary}
\label{sec_intro}
The $U(N)$ ADHM theory with $l$ flavors is the 3d $\mathcal{N}=4$ $U(N)$ gauge theory
with an adjoint hypermultiplet and $l$ fundamental hypermultiplets \cite{deBoer:1996mp,deBoer:1996ck}.
It describes $N$ M2-branes probing $\mathbb{C}^2\times\mathbb{C}^2/\mathbb{Z}_l$ \cite{Porrati:1996xi,Benini:2009qs,Bashkirov:2010kz},
and its infrared fixed point is holographically dual to M-theory on $AdS_4\times S^7/\mathbb{Z}_l$.
For $l=1$ it flows to the superconformal field theory (SCFT) of $N$ M2-branes in flat space, which is dual to M-theory on $AdS_4\times S^7$.
The same SCFT is described by the $U(N)_1\times U(N)_{-1}$ ABJM theory \cite{Aharony:2008ug},
i.e.~the two theories are dual \cite{Bashkirov:2010kz,Kapustin:2010xq,Gang:2011xp,Hayashi:2022ldo}.
The finite $N$ corrections to the supersymmetric indices \cite{Kinney:2005ej,Bhattacharya:2008zy,Kim:2009wb,Imamura:2011su}
are described by giant gravitons \cite{McGreevy:2000cw,Myers:1999ps,Grisaru:2000zn,Hashimoto:2000zp,Mikhailov:2000ya}
through the \textit{giant graviton expansions} \cite{Arai:2019xmp,Arai:2020qaj,Imamura:2021ytr,Gaiotto:2021xce,Murthy:2022ien,Imamura:2022aua,Fujiwara:2023bdc},
whose coefficients are, upon an appropriate change of variables and an analytic continuation,
the indices of the world-volume theories on the giant gravitons.
For the M2-brane SCFTs the giant gravitons are M5-branes wrapping five-spheres in $S^7$ \cite{McGreevy:2000cw,Gaiotto:2021xce,Arai:2020uwd,Hayashi:2024aaf},
so that the coefficients are expected to be the indices of the 6d $(2,0)$ theories
\cite{Bhattacharya:2008zy,Kim:2012ava,Kim:2012qf,Lockhart:2012vp,Kim:2013nva}.
Conversely, the indices of the 6d $(2,0)$ theories are expected to admit the giant graviton expansions in terms of the M2-branes wrapping two-spheres in $S^4$,
whose world-volume theories are the M2-brane SCFTs \cite{Arai:2020uwd,Imamura:2022aua,Beccaria:2023sph}.
The giant graviton expansions of the indices of the M2-branes for all $N$ also imply that their grand canonical index has poles in the fugacity for $N$, whose residues are proportional to the indices of the 6d $(2,0)$ theories times the large $N$ index.
This was found by a contour argument in \cite{Gaiotto:2021xce} for the Coulomb and Higgs indices and proposed for the full indices in \cite{Chen:2026fpe}.
For the $U(N)_1\times U(N)_{-1}$ ABJM theory the leading finite $N$ correction to the index agrees with the semiclassical partition function of an M5-brane wrapped on $S^1\times S^5$ \cite{Beccaria:2023cuo},
and the quantized fluctuations of the M5-brane and M2-brane giant gravitons reproduce the single-letter indices of the dual field theories \cite{Deddo:2025lfm}.

The superconformal index of the 6d $(2,0)$ theory on $m$ M5-branes, which we call the \textit{M5-brane index}, has been studied by means of the 5d maximal super Yang-Mills theory with the gauge group $U(m)$,
in which the Kaluza-Klein momentum along the circle is carried by the instantons \cite{Douglas:2010iu,Lambert:2010iw,Kim:2011mv}.
From the theory on $S^5$ \cite{Kim:2012ava,Lockhart:2012vp,Kim:2012qf,Imamura:2012efi} and from the theory on $\mathbb{R}\times\mathbb{CP}^2$ \cite{Kim:2012tr,Kim:2013nva}
the index is obtained as an integral over the Coulomb branch parameters, in the latter case together with a sum over the fluxes.
The integrand is the product of three Nekrasov partition functions of the 5d $\mathcal{N}=1^*$ theory \cite{Nekrasov:2002qd,Nekrasov:2003rj} and the classical and perturbative factors (see \cite{Kim:2016usy} for a review and section \ref{sec_5d}).
For $m\ge2$ these expressions have been evaluated in the unrefined limit, in which the index becomes the vacuum character of the $\mathcal{W}$-algebra $\mathcal{W}_{\mathfrak{sl}(m)}$ and the Heisenberg algebra
\cite{Kim:2012ava,Kim:2012qf,Beem:2014kka,Bullimore:2014upa}.
With all the fugacities the expression from the theory on $\mathbb{R}\times\mathbb{CP}^2$ has been evaluated to the second order in the expansion for all $m$ and to the third order for $m=2,3$ \cite{Kim:2013nva}.
The first terms of the index were also obtained from the indices of the M2-branes by means of the giant graviton expansions \cite{Arai:2020uwd,Imamura:2022aua}.
For $m\ge2$ the index with all the fugacities is thus known only to low orders.

Closed-form expressions for the indices of the M5-brane giant gravitons have been obtained in the limits in which the index reduces to the Hilbert series.
The giant graviton expansions of the Coulomb and Higgs indices of the ADHM theories were derived by a contour argument in \cite{Gaiotto:2021xce} and obtained in closed form in \cite{Hayashi:2024aaf,Hayashi:2025ukc,Dorey:2025qht} (see also \cite{Chen:2026fpe,Roehl:2026rob}).
For the superconformal index, however, it has been difficult to obtain the giant graviton expansion directly from the matrix integral,
since the index involves the sum over the magnetic fluxes.

In this paper we study the giant graviton expansions of the full superconformal index $\cI^{N\,\mathrm{M2}}$ of the 3d SCFT on $N$ M2-branes in flat space, which we call the \textit{M2-brane index}.
We call these expansions in terms of the M5-brane giant gravitons the \textit{M5-brane giant graviton expansions}.
We use both the $U(N)$ ADHM theory with one flavor and the $U(N)_1\times U(N)_{-1}$ ABJM theory,
which are dual descriptions of the same SCFT and have the same index.
In the ABJM description the giant graviton expansions were studied in \cite{Arai:2020uwd,Imamura:2022aua}.
In the ADHM theory the giant gravitons wrapping the zero loci of the Coulomb branch operators and of the Higgs branch operators give two types of expansions,
which we call the \textit{Coulomb branch expansion} and the \textit{Higgs branch expansion}.
Since the theory is self-mirror, they give the same M5-brane indices.
The ADHM description, however, treats them differently, since the Coulomb branch operators are monopole operators while the Higgs branch operators are built from the scalar fields in the adjoint hypermultiplet.
When the fugacity for one of the four planes transverse to the M2-branes vanishes, the M2-brane indices become those of the symmetric products of a single M2-brane.
We call this limit the \textit{symmetric product limit} (section \ref{sec_solvable}).
In this limit the M5-brane giant graviton expansion holds exactly, and it determines the M5-brane indices at a vanishing fugacity for one of the rotations of $S^5$ (section \ref{sec_GGdef}).
In both the ADHM and the ABJM descriptions the sum over the fluxes of the full index \cite{Kim:2009wb,Imamura:2011su,Okazaki:2019ony} is the sum over the momenta along the M-theory circle, i.e.~over the D0-brane charges in the Type IIA description.
We therefore describe the coefficients of the expansions by the 5d theories on the D4-branes obtained by the reductions of the 6d theory along the M-theory circles.
We propose three formulas, the first two from the ADHM theory and the third from the ABJM theory, whose forms are determined by the action of the M-theory circles on the giant gravitons (section \ref{sec_three}).

In the Coulomb branch expansion the giant gravitons correspond to the monopole operators of flux $(m,\cdots,m)$.
In the Type IIA description of the ADHM theory by D2-branes and a D6-brane they become D4-branes ending on the D6-brane,
whose Nahm pole boundary condition freezes the Coulomb branch parameters of the 5d theory on them (section \ref{sec_5dpicA}).
We propose that the index of $m$ M5-brane giant gravitons is the Nekrasov partition function of the 5d $\mathcal{N}=1^*$ $U(m)$ gauge theory \cite{Nekrasov:2002qd,Nekrasov:2003rj}
with the Coulomb branch parameters specialized along the principal embedding of $\mathfrak{su}(2)$, multiplied by a perturbative factor.
We call it the \textit{Higgsed Nekrasov partition function} (section \ref{sec_A_formula}).
It is the 5d counterpart of the Nahm pole half-index of the 4d $\mathcal{N}=4$ super Yang-Mills theory \cite{Gaiotto:2019jvo},
in which the instantons at the center of the four-ball on which the D4-branes live are the new ingredient.
Unlike the expressions obtained from the 5d super Yang-Mills theories on $S^5$ and on $\mathbb{R}\times\mathbb{CP}^2$,
it involves a single Nekrasov partition function, whose Coulomb branch parameters are not integrated (section \ref{sec_circles}).
By an exact identity we rewrite it as a sum over the plane partitions with the weights of the K-theoretic Donaldson-Thomas (DT) theory of $\mathbb{C}^3$ \cite{Nekrasov:2014nea,Okounkov:2015spn}.
Only the plane partitions of height at most $m$ contribute to the sum (section \ref{sec_crystal}).
For $m\rightarrow\infty$ the sum becomes the DT partition function, which together with the prefactor gives the supergravity index on $AdS_7\times S^4$ by Nekrasov's formula \cite{Nekrasov:2004vv,Okounkov:2015spn}.

In the Higgs branch expansion the giant gravitons correspond to the $m$-th powers of the determinant of one of the adjoint scalar fields.
For this expansion we propose that the index is an integral over the Coulomb branch parameters of the 5d $\mathcal{N}=1^*$ $U(m)$ gauge theory on $S^1\times S^4$,
which we call the \textit{5d Coulomb branch integral} (section \ref{sec_B_formula}).
Its integrand is the product of the perturbative part, the instanton partition functions at the two poles of $S^4$ and a 2d chiral fermion in the fundamental representation.
In the Type IIA description the giant gravitons become D4-branes on $S^1\times S^4$ which cross the D6-brane along a torus, where the D4-D6 strings give the chiral fermion (section \ref{sec_5dpicB}).

In the ABJM description all the giant gravitons correspond to dibaryons, i.e.~determinants of the bifundamental scalar fields dressed with monopole operators, and the M-theory circle of the ABJM theory acts freely on them.
We call the corresponding expansion the \textit{dibaryon expansion}.
For this expansion we propose that the index is a sum over the fluxes on $\mathbb{CP}^2$ of an integral over the Coulomb branch parameters of three Nekrasov partition functions,
which we call the \textit{$\mathbb{CP}^2$ flux sum} (section \ref{sec_C_formula}).
It has the form of the expression obtained from the theory on $\mathbb{R}\times\mathbb{CP}^2$ \cite{Kim:2013nva}, but for a different circle.
The circle of \cite{Kim:2013nva} is not the M-theory circle of a description of the M2-branes, since it involves the rotation of $AdS_4$ (section \ref{sec_circles}).
In the Type IIA description of the ABJM theory the giant gravitons are D4-branes wrapping $\mathbb{CP}^2\subset\mathbb{CP}^3$,
and the D0-branes on them are instantons at one of the three fixed points of $\mathbb{CP}^2$ and anti-instantons at the other two (section \ref{sec_5dpicC}).

In all our evaluations the three formulas agree with each other, and with the Higgsed Nekrasov partition function the Coulomb branch expansion reproduces the M2-brane indices obtained from the sums over the magnetic fluxes (appendix \ref{app_tests}).
The Higgsed Nekrasov partition function also reproduces the available results for the indices obtained from the 5d maximal super Yang-Mills theories on $S^5$ and on $\mathbb{R}\times\mathbb{CP}^2$ \cite{Kim:2012qf,Kim:2013nva},
namely the unrefined limit and the expansions to low orders, which do not rely on the M2-branes.
It is manifestly symmetric only under the exchange of two of the rotations of $S^5$, but in all our evaluations it is symmetric under their permutations and under the exchange of the two fugacities for the R-symmetry.

Replacing the principal embedding by a general embedding $\rho$ of $\mathfrak{su}(2)$, which arises when the D4-branes end on several D6-branes, we propose the indices with the codimension two defects of type $\rho$ (section \ref{sec_codim}).
In the two limits in which the indices reduce to characters of chiral algebras they give the characters of the semi-degenerate modules of $\mathcal{W}_{\mathfrak{sl}(m)}$ obtained in \cite{Bullimore:2014upa}, multiplied by the vacuum character of the Heisenberg algebra, and the vacuum characters of the $\mathcal{W}$-algebras $\mathcal{W}_{\mathfrak{gl}(m),f_{\rho}}$ \cite{Kac:2003mjg,Kac:2003jh}.
Here $\mathcal{W}_{\mathfrak{gl}(m),f_{\rho}}$ is obtained by the quantum Drinfeld-Sokolov reduction of $\mathfrak{gl}(m)$ with respect to the nilpotent element $f_{\rho}$ determined by $\rho$.
The prefactor of these indices takes the form of the K-factor of the puncture of type $\rho$ in the index of the 4d $\mathcal{N}=2$ theories of class $\mathcal{S}$ \cite{Gadde:2011ik,Gadde:2011uv,Lemos:2012ph}.

The Nahm pole which leads to the Higgsed Nekrasov partition function arises also for the 6d $(2,0)$ theory of type $D_m$.
For this theory we propose that the index is the instanton partition function of the 5d $\mathcal{N}=1^*$ $SO(2m)$ gauge theory \cite{Hwang:2016gfw} with the Coulomb branch parameters specialized along the principal embedding of $\mathfrak{su}(2)$ into $\mathfrak{so}(2m)$, multiplied by a perturbative factor (section \ref{sec_typeD}).
In all our evaluations it agrees with the Higgsed Nekrasov partition functions without the free tensor multiplet for $D_2=A_1\times A_1$ and $D_3=A_3$,
and it reproduces the vacuum character of the $\mathcal{W}$-algebra $\mathcal{W}_{\mathfrak{so}(2m)}$ \cite{Beem:2014kka} and the supergravity index on $AdS_7\times S^4/\mathbb{Z}_2$ \cite{Aharony:1998rm}.
In all our evaluations its leading finite $m$ correction has the form of the index of an M2-brane wrapped on $\mathbb{RP}^2\subset S^4/\mathbb{Z}_2$, which is dual to the BPS operator of the Pfaffian of $\mathfrak{so}(2m)$ \cite{Ahn:1998qe,Bonetti:2024etn} (section \ref{sec_inv_typeD}).
Inserting the outer automorphism of $D_m$, under which this operator is odd, gives the instanton partition function of $O(2m)$ in the component of determinant $-1$ (section \ref{sec_typeD}).
With the weight of this operator replaced by the fugacity for the number of the M2-branes, the ratio of the formula of type $D_m$ to its large $m$ limit is regarded as the grand canonical index of the M2-branes on $S^1\times\mathbb{RP}^2$.
We find their M5-brane giant graviton expansion,
whose coefficients are the indices of the states of the theory of type $D_m$ with the sign $(-1)^N$ under the outer automorphism (section \ref{sec_inv_typeD}).
Replacing the principal embedding by a general embedding $\rho$ of $\mathfrak{su}(2)$ into $\mathfrak{so}(2m)$, we also propose the indices of the theory of type $D_m$ with the codimension two defects of type $\rho$ (section \ref{sec_typeD_defect}).
In all our evaluations they agree with those of type A for $D_2=A_1\times A_1$ and $D_3=A_3$, and they reproduce the vacuum characters of the $\mathcal{W}$-algebras $\mathcal{W}_{\mathfrak{so}(2m),f_{\rho}}$.

Conversely, we study the giant graviton expansions of the M5-brane indices in terms of the M2-brane giant gravitons of the form proposed in \cite{Arai:2020uwd,Imamura:2022aua}, which we call the \textit{M2-brane giant graviton expansion} (section \ref{sec_inverse}).
It expands the ratios of the M5-brane indices to their large $m$ limit, and its coefficients are the full indices of the $U(N)$ ADHM theory with one flavor, with the fugacities changed.
For the terms which do not contain all the three fugacities for the rotations of $S^5$ the expansion follows from the symmetric product limit and the permutation symmetry of these rotations (section \ref{sec_inv_exact}).
For the other terms we confirm it order by order in the fugacities with the Higgsed Nekrasov partition function.
For $m=0$ and $m=1$ this expansion involves only the supergravity index and the index of the free tensor multiplet, so that it is tested independently of our formulas.

By the M2-brane giant graviton expansion the ratios of the M5-brane indices to their large $m$ limit are the values of a single function at the $m$-th power of a fugacity for the R-symmetry.
The plane partition form of the Higgsed Nekrasov partition function gives such a function explicitly.
This leads to a formula for the grand canonical index of the M2-branes as a generating function in the K-theoretic DT theory of $\mathbb{C}^3$, which we conjecture (sections \ref{sec_inv_gc} and \ref{sec_melting}).
In the symmetric product limit and in the Coulomb limit our formula reproduces the M2-brane indices in all our evaluations, and by Nekrasov's formula its residue at the unit fugacity for $N$ is the supergravity index on $AdS_4\times S^7$.
Our formula also has poles at the inverse powers of the fugacity for one of the four planes transverse to the M2-branes.
Assuming that the Higgsed Nekrasov partition function is symmetric under the exchange of the two fugacities for the R-symmetry, their residues give the M5-brane indices in agreement with the M5-brane giant graviton expansion.
We have tested the formula against the sums over the magnetic fluxes order by order in the fugacities.

The single-particle supergravity index on $AdS_7\times S^4$ is the expansion of the index of the 11d supergravity on $\mathbb{C}^5$ \cite{Nekrasov:2014nea} in one region of the weight of a plane transverse to the M2-branes and to their giant gravitons.
Up to the sign and a neutral mode, that on $AdS_4\times S^7$ is its expansion in the other region (section \ref{sec_sugra_C5}).
For the theories of type D the same holds for the supergravity index on $AdS_7\times S^4/\mathbb{Z}_2$ and the single-particle index of the large $N$ limit of the indices on $S^1\times\mathbb{RP}^2$, with the index on $\mathbb{C}^5$ replaced by its counterpart for the $\mathbb{Z}_2$ quotient.
We interpret the latter single-particle index as the supergravity index on $(AdS_4\times S^7)/\mathbb{Z}_2$.

The sums over the plane partitions in the Higgsed Nekrasov partition function and in our formula for the grand canonical index of the M2-branes are expectation values in the K-theoretic DT theory of $\mathbb{C}^3$ regarded as a statistical model.
We call it the \textit{K-theoretic melting crystal}, since it becomes the melting crystal \cite{Okounkov:2003sp} when the product of the three equivariant parameters is $1$ (section \ref{sec_melting}).
Both the grand canonical index and the ratios of the M5-brane indices to their large $m$ limit are given by a single expectation value in this model, which we call the \textit{M-brane generating function}.
In this model the index of $N$ M2-branes given by our conjecture is the correlation function of the depths of $N$ columns of atoms along the $(1,1,1)$ direction, which probes the shape of the surface of the crystal.
Up to a plethystic prefactor, the Higgsed Nekrasov partition function of $m$ M5-branes is the partition function of the crystal of height at most $m$, in which each removed atom carries a factor depending on its position relative to the $(m+1)$-th atom on one of the axes.
If it is the index of the M5-branes, this gives a description of the M5-branes in the DT theory, which was left for future research in \cite{Nekrasov:2014nea}.
Up to plethystic prefactors, the supergravity indices are given by the partition function of the crystal and its inverse.

\subsection{Structure}
In section \ref{sec_full} we review the indices of the M2-branes and of the M5-branes, including their integral formulas, their large $N$ and large $m$ limits and their special fugacity limits,
and derive the symmetric product limit of the indices of the M2-branes (section \ref{sec_solvable}).
In section \ref{sec_M5} we explain the three types of the expansions and the reductions along the M-theory circles (section \ref{sec_three}),
propose the Higgsed Nekrasov partition function (section \ref{sec_A}) and rewrite it as a sum over the plane partitions (section \ref{sec_crystal}).
We then propose the 5d Coulomb branch integral (section \ref{sec_B}) and the $\mathbb{CP}^2$ flux sum (section \ref{sec_C}) and compare them with the other descriptions (section \ref{sec_circles}).
We extend the Higgsed Nekrasov partition function to the indices with codimension two defects (section \ref{sec_codim}) and to the 6d $(2,0)$ theories of type D with and without the defects (section \ref{sec_typeD}).
In section \ref{sec_inverse} we study the M2-brane giant graviton expansion in special limits (section \ref{sec_inv_exact}),
the grand canonical index of the M2-branes (section \ref{sec_inv_gc}), the expansions for the theories of type D (section \ref{sec_inv_typeD})
and the relations between the supergravity indices (section \ref{sec_sugra_C5}).
In section \ref{sec_melting} we define the M-brane generating function of the K-theoretic melting crystal (section \ref{sec_Xi})
and describe the M2-branes, the M5-branes and the supergravity in the crystal (section \ref{sec_branes_crystal}).
Appendix \ref{app_flux} contains the partition function of the D2-branes carrying the D0-brane charges and the integral formulas for the Nekrasov partition function and for the instanton partition function of $SO(2m)$,
and appendix \ref{app_tests} summarizes the tests and contains the expansions of the M5-brane indices.

\subsection{Future work}
\label{sec_future}

\begin{itemize}

\item Natural extensions of our analysis are those to the ADHM theories with $l\ge2$ flavors, whose M5-brane giant gravitons give the indices of the 6d $(2,0)$ theories on the orbifolds of $S^5$ \cite{Hayashi:2024aaf,Hayashi:2025ukc},
and to the theories with orthogonal and symplectic gauge groups \cite{Hayashi:2022ldo}.
Another direction is the extension to the 6d $(1,0)$ theories on $m$ M5-branes probing the singularity $\mathbb{C}^2/\mathbb{Z}_k$ \cite{Intriligator:1997kq,Blum:1997mm,Brunner:1997gk,Hanany:1997gh},
which are dual to M-theory on $AdS_7\times S^4/\mathbb{Z}_k$ \cite{Ferrara:1998vf,Ahn:1998pb}.
Their indices have been compared with the partition functions of the 5d circular quiver gauge theories for $m=1$ \cite{Benvenuti:2016dcs},
and their finite $m$ corrections have been computed from the M2-branes wrapping 2-cycles in $S^4/\mathbb{Z}_k$ \cite{Fujiwara:2021xgu}, as in the M2-brane giant graviton expansion.

\item Our formula for the grand canonical index (section \ref{sec_inv_gc}) has poles in the fugacity for $N$ at the products of the inverse powers of the fugacities for three of the four planes transverse to the M2-branes.
By the permutation symmetry of these three fugacities, the poles at the inverse powers of one of them give the indices of the M5-brane giant gravitons wrapping one of the five-spheres in $S^7$.
This assumes that the Higgsed Nekrasov partition function is symmetric under the exchange of the two fugacities for the R-symmetry (section \ref{sec_inv_gc}).
The other poles and their residues remain to be identified with the indices of the M5-brane giant gravitons wrapping several of the four five-spheres,
which appear in the multiple sum expansions.
Their unrefined limits could then be compared with the vacuum characters of the corner vertex algebras $Y_{L,M,K}$ \cite{Gaiotto:2017euk,Rapcak:2018nsl},
which count the plane partitions not containing the box $(L,M,K)$ \cite{Bershtein:2018pcf}.
For $(L,M,K)=(0,0,m)$ they are the plane partitions of height at most $m$ in section \ref{sec_crystal}.

\item Our proposals for the codimension two defects (sections \ref{sec_codim} and \ref{sec_typeD_defect}) should be tested beyond the chiral algebra limits.
Another problem is to describe the defects on the other two three-spheres of $S^5$ in the 5d description,
where they become 3d defects on $S^1\times B^2\subset S^1\times B^4$ ending on the boundary and would add surface defects to the instanton partition function at the center of $B^4$ \cite{Gaiotto:2014ina}.
For a single defect this should reproduce our proposal with the fugacities of the rotations permuted, by the symmetry of the index, while several defects intersect along circles.

\item The K-theoretic blowup equations of the 5d $\mathcal{N}=1^*$ theory \cite{Nakajima:2005fg,Gu:2019pqj,Kim:2020hhh} relate the instanton partition function on $\mathbb{C}^2$ to that on the blowup of $\mathbb{C}^2$ at the origin.
The latter is a sum over the fluxes through the exceptional curve, whose terms are products of two instanton partition functions on $\mathbb{C}^2$ with the Coulomb branch parameters shifted by the fluxes.
The specialization of these equations to the Higgsed Nekrasov partition function relates the M5-brane index to the instanton partition functions at the shifted Coulomb branch parameters.
These relations and the functions at the shifted parameters remain to be understood in the 6d $(2,0)$ theory.
Since the M5-brane indices are the coefficients of the M5-brane giant graviton expansion, it would also be interesting to ask whether these relations have an interpretation in terms of the indices of the M2-branes.

\item Up to the factor of the supersymmetric Casimir energy, the index is the partition function on $S^1\times S^5$, and its Cardy limit is the limit in which the circle is small compared with $S^5$ at fixed squashing of $S^5$.
In this limit the leading terms of the free energy are given by the Chern-Simons terms of the background fields in the effective theory on $S^5$, which are determined by the anomalies \cite{DiPietro:2014bca,Chang:2019uag}.
For the 6d $(2,0)$ theory the reduction along the circle gives the 5d maximal super Yang-Mills theory, and on the first sheet of the chemical potentials, e.g.~when the fugacities for the R-symmetry also approach $1$, the index has the expansion from this theory on $S^5$ (section \ref{sec_5d_S5}).
The coefficients of this expansion are systematically obtained from the residues and the special values of the supersymmetric zeta function \cite{Nakayama:2025hzr}.
Since the Higgsed Nekrasov partition function depends only on the fugacities, it also applies on the second sheet of the chemical potentials, e.g.~when the two fugacities for the R-symmetry approach $-1$.
There the Cardy formula proposed in \cite{Choi:2018hmj,Nahmgoong:2019hko} has a term of order $m^3$, which accounts for the entropy of the supersymmetric black holes in $AdS_7$ (see also \cite{Kantor:2019lfo,Chen:2026fpe}).
It would be interesting to study the Cardy limit of the Higgsed Nekrasov partition function on both sheets by means of the supersymmetric zeta function, including the directions of the limit in which each sheet gives the leading behavior.

\item The BMN matrix model \cite{Berenstein:2002jq,Chang:2024lkw} is the mass deformation of the quantum mechanics of the D0-branes.
It appears in the full index of the ADHM theory at large $N$ through the D2-branes carrying the D0-brane charges (appendix \ref{app_flux}),
as for the monopole sectors of the 3d theories of the M2-branes in limits of large charge \cite{Komatsu:2026ano,Chang:2026yeg,Du:2026lbd,Duary:2026tub,Komatsu:2026tpi}.
It would be interesting to study the BMN matrix model with the D0-D4 strings.

\end{itemize}

\section{Supersymmetric indices}
\label{sec_full}
In this section we introduce the supersymmetric indices\footnote{By the supersymmetric indices we mean collectively the superconformal indices and their special fugacity limits. By the full index we mean the superconformal index itself, as opposed to its limits.} of the M2-branes and of the M5-branes,
which are related by the giant graviton expansions in sections \ref{sec_M5} and \ref{sec_inverse}.
In each case we first review the formulas from which the index is computed.
They are the integral formulas of the ADHM and ABJM theories (section \ref{sec_mono})
and the expressions obtained from the 5d maximal super Yang-Mills theory (section \ref{sec_5d}),
which are written in terms of the Nekrasov partition function of the 5d $\mathcal{N}=1^*$ theory (section \ref{sec_Nekrasov}).
We then discuss the special cases and the limits.

\subsection{M2-brane indices}
\label{sec_full_index}
The index of $N$ M2-branes in flat space is the full index of the $U(N)$ ADHM theory with one flavor,
which is equal to the superconformal index of the $U(N)_1\times U(N)_{-1}$ ABJM theory \cite{Aharony:2008ug} (section \ref{sec_mono}).
We follow the conventions in \cite{Okazaki:2019ony,Hayashi:2022ldo}.
The full index of a 3d $\mathcal{N}=4$ theory is
\begin{align}
\label{DEF_ind}
\cI(t,x,z;q)&=\Tr\,(-1)^Fq^{J+\frac{H+C}{4}}t^{H-C}x^{f_H}z^{f_C},
\end{align}
where $J$ is the spin, $H$ and $C$ are the Cartan generators of the $SU(2)_H$ and $SU(2)_C$ R-symmetry groups,
and $f_H$ and $f_C$ are the Cartan generators of the Higgs branch flavor symmetry and of the Coulomb branch flavor symmetry,
which commute with the supercharges and act on the Higgs branch and on the Coulomb branch respectively.
We use the $q$-shifted factorials $(a;q)_n=\prod_{k=0}^{n-1}(1-aq^k)$ and $(a;q)_{\infty}=\prod_{k=0}^{\infty}(1-aq^k)$ with $(ab^{\pm};q)_{\infty}=(ab;q)_{\infty}(ab^{-1};q)_{\infty}$,
and for several parameters the multiple $q$-shifted factorials
\begin{align}
(a;q_1,\cdots,q_r)_{\infty}&=\prod_{k_1,\cdots,k_r=0}^{\infty}(1-aq_1^{k_1}\cdots q_r^{k_r}).
\nonumber
\end{align}
The plethystic exponential is
\begin{align}
\PE[f(x_1,x_2,\cdots)]&=\exp\Bigl(\sum_{n=1}^{\infty}\frac{1}{n}f(x_1^n,x_2^n,\cdots)\Bigr),
\end{align}
where the variables include all the fugacities, in particular the gauge fugacities.
For $f=\sum_wn_ww$ with monomials $w\neq1$ and integers $n_w$ it is $\prod_w(1-w)^{-n_w}$,
which we take as the definition of $\PE[f]$ whenever the product converges, in particular for Laurent polynomials $f$.

We consider the $U(N)$ ADHM theory with one flavor, which we denote by $U(N)$ ADHM-$[1]$.
It has the $U(N)$ vector multiplet, an adjoint hypermultiplet and a fundamental hypermultiplet.
We denote by $x$ and $z$ the fugacities for the Higgs branch flavor symmetry $U(1)_x$ acting on the adjoint hypermultiplet and for the Coulomb branch flavor symmetry $U(1)_z$, which is the topological symmetry.
We denote the full index of the theory by $\cI^{U(N)\,\textrm{ADHM-}[1]}(t,x,z;q)$.
It is convenient to use the fugacities
\begin{align}
\label{x_def}
x_1&=q^{\frac14}tx^{-1},&
x_2&=q^{\frac14}tx,&
x_3&=q^{\frac14}t^{-1}z^{-1},&
x_4&=q^{\frac14}t^{-1}z,&
x_1x_2x_3x_4&=q.
\end{align}
The scalar fields in the adjoint hypermultiplet have the weights $x_1$ and $x_2$,
and the monopole operators of charges $-1$ and $+1$ have the weights $x_3$ and $x_4$,
so that $x_a$ are the weights of the four complex planes of $\mathbb{C}^4$ transverse to the M2-branes, whose coordinates we denote by $z_a$, $a=1,\cdots,4$.
We have $q^{\frac12}t^{2}=x_1x_2$ and $q^{\frac12}t^{-2}=x_3x_4$, so that
\begin{align}
\ft&=q^{\frac14}t=(x_1x_2)^{\frac12}.
\end{align}
The index is invariant under $x_1\leftrightarrow x_2$ and $x_3\leftrightarrow x_4$, i.e.~$x\rightarrow x^{-1}$ and $z\rightarrow z^{-1}$.
Since the theory is self-mirror \cite{deBoer:1996mp}, it is also invariant under $(x_1,x_2)\leftrightarrow(x_3,x_4)$, i.e.~$t\rightarrow t^{-1}$ and $x\leftrightarrow z$.
\subsubsection{ADHM and ABJM theories}
\label{sec_mono}
The full index of the ADHM theory is the sum over the magnetic fluxes $m\in\mathbb{Z}^N$ of the integrals over the gauge fugacities \cite{Kim:2009wb,Imamura:2011su,Okazaki:2019ony}.
In terms of $x_a$ it reads
\begin{align}
\label{mono_form}
&\cI^{U(N)\,\textrm{ADHM-}[1]}
=\frac{1}{N!}\sum_{m\in\mathbb{Z}^N}\oint\prod_{i=1}^N\frac{ds_i}{2\pi is_i}\prod_{i=1}^Nx_4^{\max(m_i,0)}x_3^{\max(-m_i,0)}
\nonumber\\
&\times
\biggl[\frac{(x_1x_2;q)_{\infty}(qx_1^{-1};q)_{\infty}(qx_2^{-1};q)_{\infty}}{(x_1;q)_{\infty}(x_2;q)_{\infty}(x_3x_4;q)_{\infty}}\biggr]^N
\prod_{i=1}^N\frac{(\ft x_3x_4q^{\frac{|m_i|}{2}}s_i^{\pm};q)_{\infty}}{(\ft q^{\frac{|m_i|}{2}}s_i^{\pm};q)_{\infty}}
\nonumber\\
&\times
\prod_{i\neq j}\Bigl(1-q^{\frac{|m_i-m_j|}{2}}\frac{s_i}{s_j}\Bigr)
\frac{(x_1x_2q^{\frac{|m_i-m_j|}{2}}\frac{s_i}{s_j};q)_{\infty}}{(x_3x_4q^{\frac{|m_i-m_j|}{2}}\frac{s_i}{s_j};q)_{\infty}}
\nonumber\\
&\times
\prod_{i\neq j}\frac{(qx_1^{-1}q^{\frac{|m_i-m_j|}{2}}\frac{s_i}{s_j};q)_{\infty}(qx_2^{-1}q^{\frac{|m_i-m_j|}{2}}\frac{s_i}{s_j};q)_{\infty}}
{(x_1q^{\frac{|m_i-m_j|}{2}}\frac{s_i}{s_j};q)_{\infty}(x_2q^{\frac{|m_i-m_j|}{2}}\frac{s_i}{s_j};q)_{\infty}}.
\end{align}
The factor in the square brackets comes from the diagonal components of the vector multiplet and of the adjoint hypermultiplet,
the next factor from the fundamental hypermultiplet, and the factors of the ordered pairs $(i,j)$ from the off-diagonal components.
Here $m_i$ and $s_i$ are the magnetic flux through $S^2$ and the holonomy around $S^1$ of the $i$-th diagonal component of the gauge field on $S^1\times S^2$.

The superconformal index of the $U(N)_1\times U(N)_{-1}$ ABJM theory is \cite{Kim:2009wb}
\begin{align}
\label{ABJM_form}
&\cI^{U(N)_1\times U(N)_{-1}}
=\frac{1}{(N!)^2}\sum_{m^{(1)},m^{(2)}\in\mathbb{Z}^N}\oint\prod_{I=1}^2\prod_{i=1}^N\frac{ds^{(I)}_i}{2\pi is^{(I)}_i}
\prod_{i=1}^N\frac{(s^{(1)}_i)^{m^{(1)}_i}}{(s^{(2)}_i)^{m^{(2)}_i}}
\nonumber\\
&\times q^{\frac12\sum_{i,j}|m^{(1)}_i-m^{(2)}_j|-\frac12\sum_{I=1}^2\sum_{i<j}|m^{(I)}_i-m^{(I)}_j|}
\times\prod_{I=1}^2\prod_{i\neq j}\Bigl(1-q^{\frac{|m^{(I)}_i-m^{(I)}_j|}{2}}\frac{s^{(I)}_i}{s^{(I)}_j}\Bigr)
\nonumber\\
&\times\prod_{i,j=1}^N
\frac{(qx_1^{-1}q^{\frac{|m^{(1)}_i-m^{(2)}_j|}{2}}s^{(1)}_i/s^{(2)}_j;q)_{\infty}(qx_3^{-1}q^{\frac{|m^{(1)}_i-m^{(2)}_j|}{2}}s^{(1)}_i/s^{(2)}_j;q)_{\infty}}{(x_2q^{\frac{|m^{(1)}_i-m^{(2)}_j|}{2}}s^{(1)}_i/s^{(2)}_j;q)_{\infty}(x_4q^{\frac{|m^{(1)}_i-m^{(2)}_j|}{2}}s^{(1)}_i/s^{(2)}_j;q)_{\infty}}
\nonumber\\
&\times\prod_{i,j=1}^N
\frac{(qx_2^{-1}q^{\frac{|m^{(1)}_i-m^{(2)}_j|}{2}}s^{(2)}_j/s^{(1)}_i;q)_{\infty}(qx_4^{-1}q^{\frac{|m^{(1)}_i-m^{(2)}_j|}{2}}s^{(2)}_j/s^{(1)}_i;q)_{\infty}}{(x_1q^{\frac{|m^{(1)}_i-m^{(2)}_j|}{2}}s^{(2)}_j/s^{(1)}_i;q)_{\infty}(x_3q^{\frac{|m^{(1)}_i-m^{(2)}_j|}{2}}s^{(2)}_j/s^{(1)}_i;q)_{\infty}},
\end{align}
where $s^{(I)}_i$ and $m^{(I)}_i$ are the holonomies and the fluxes of the $I$-th gauge group.
The factor $\prod_i(s^{(1)}_i)^{m^{(1)}_i}(s^{(2)}_i)^{-m^{(2)}_i}$ comes from the Chern-Simons terms of levels $\pm1$.
The bifundamental fields form a hypermultiplet with the flavor fugacity $x$, whose scalars have the weights $x_2$ and $x_1$,
and a twisted hypermultiplet with the flavor fugacity $z$, whose scalars have the weights $x_4$ and $x_3$.
This is the identification of the fugacities in \cite{Hayashi:2022ldo}.
Hence in the ABJM theory the four planes $z_a$ are described by the bifundamental scalars,
while in the ADHM theory $z_3$ and $z_4$ are described by the monopole operators.
The two indices (\ref{mono_form}) and (\ref{ABJM_form}) are equal, and we denote them by $\cI^{N\,\mathrm{M2}}$,
\begin{align}
\label{ADHM_ABJM}
\cI^{N\,\mathrm{M2}}&=\cI^{U(N)\,\textrm{ADHM-}[1]}=\cI^{U(N)_1\times U(N)_{-1}},
\end{align}
which was checked in \cite{Hayashi:2022ldo} for small $N$ (see also \cite{Gang:2011xp} for the unflavored indices).
The integrand of (\ref{mono_form}) is invariant under $x_1\leftrightarrow x_2$ and, with $m\rightarrow-m$, under $x_3\leftrightarrow x_4$,
and that of (\ref{ABJM_form}) is invariant under $x_1\leftrightarrow x_3$ and under $x_2\leftrightarrow x_4$, which belong to the $SU(2)\times SU(2)$ flavor symmetry acting on the bifundamental fields.
These generate all the permutations of $x_a$.
Hence the equality (\ref{ADHM_ABJM}) implies the invariance of the index under the permutations of $x_a$, i.e.~the Weyl group of the $SU(4)$ rotations of $\mathbb{C}^4$,
which is expected in the IR but is manifest in neither description.

\subsubsection{\texorpdfstring{$N=1$}{N=1}}
\label{sec_N1}
For $N=1$ the theory is a free hypermultiplet and a free twisted hypermultiplet, and
\begin{align}
\label{I1}
\cI^{1\,\mathrm{M2}}&=\PE\Bigl[\sum_{a=1}^{4}\frac{x_a-qx_a^{-1}}{1-q}\Bigr]=\prod_{a=1}^{4}\frac{(qx_a^{-1};q)_{\infty}}{(x_a;q)_{\infty}}.
\end{align}

\subsubsection{\texorpdfstring{Large $N$}{Large N}}
\label{sec_largeN}
In the large $N$ limit the index is the index of the Kaluza-Klein modes of 11d supergravity on $AdS_4\times S^7$ \cite{Bhattacharya:2008zy,Kim:2009wb},
\begin{align}
\label{I_inf}
\cI^{\infty\,\mathrm{M2}}&=\PE[i^{AdS_4\times S^7}],&
i^{AdS_4\times S^7}&=\frac{\prod_{a=1}^4(1-qx_a^{-1})}{(1-q)^2\prod_{a=1}^4(1-x_a)}-\frac{1-q+q^2}{(1-q)^2}.
\end{align}

\subsubsection{Special fugacity limits}
\label{sec_solvable}
We next consider the limits in which some of the fugacities $x_a$ vanish.
The weight of a state in the index is $\prod_ax_a^{R_a+J}$, where $R_a$ generates the rotation of the plane $z_a$, normalized so that $z_a$ has the charge one.
We have $R_a+J\ge0$ for all the states which contribute, as the integrand of (\ref{mono_form}) is a series in non-negative powers of $x_a$ in each flux sector.
Hence for $x_a\rightarrow0$ only the states with $R_a+J=0$ survive.

\paragraph{Symmetric product limit}
Consider the limit $x_4\rightarrow0$ with $x_1$, $x_2$ and $x_3$ fixed, in which $q\rightarrow0$ and $x_1x_2x_3=qx_4^{-1}$ stays finite.
The surviving states are built from $z_1$, $z_2$, $z_3$ and the fermion of the weight $qx_4^{-1}=x_1x_2x_3$, i.e.~the fermionic letter $-qx_4^{-1}$ in (\ref{I1}), without derivatives.
For $N=1$ they are the holomorphic functions on $\mathbb{C}^3$ and their products with the fermion, and (\ref{I1}) becomes
\begin{align}
\label{I1_sym}
\cI^{1\,\mathrm{M2}}\bigr|_{x_4=0}&=\PE[x_1+x_2+x_3-x_1x_2x_3]=\frac{1-x_1x_2x_3}{(1-x_1)(1-x_2)(1-x_3)},
\end{align}
in which the factor $1-x_1x_2x_3$ comes from the fermion.
For general $N$ we derive the limit from the integral formula (\ref{mono_form}).
For $x_4\rightarrow0$ the weight $x_4^{\max(m_i,0)}$ removes the positive fluxes, while the weight $x_3^{-m_i}$ of a negative flux stays finite.
All the powers of $q$ vanish, in particular $q^{\frac{|m_i-m_j|}{2}}$ for $m_i\neq m_j$ and $q^{\frac{|m_i|}{2}}$ for $m_i\neq0$,
so that the factor of a pair with different fluxes and the factor of the fundamental hypermultiplet for a non-zero flux become one,
and the $q$-shifted factorials reduce to their first factors.
Hence the diagonal components with different fluxes decouple.
Let $n_k$ be the number of the fluxes equal to $-k$ for $k\ge0$, so that $\sum_kn_k=N$.
The sum over the orderings of the fluxes cancels $\frac{1}{N!}$ up to $\prod_k\frac{1}{n_k!}$, and the integral factorizes as
\begin{align}
\label{sym_factor}
\cI^{N\,\mathrm{M2}}\bigr|_{x_4=0}&=\sum_{\sum_kn_k=N}H_{n_0}\prod_{k\ge1}x_3^{kn_k}G_{n_k},
\end{align}
where
\begin{align}
H_n&=\frac{1}{n!}\oint\prod_{i=1}^n\frac{ds_i}{2\pi is_i}\Bigl(\frac{1-x_1x_2}{(1-x_1)(1-x_2)}\Bigr)^n
\prod_{i=1}^n\frac{1}{(1-\ft s_i)(1-\ft s_i^{-1})}
\nonumber\\
&\qquad\times\prod_{i\neq j}\frac{(1-s_i/s_j)(1-x_1x_2s_i/s_j)}{(1-x_1s_i/s_j)(1-x_2s_i/s_j)}
\end{align}
is the Molien-Weyl integral of $U(n)$ with the adjoint letters $x_1+x_2-x_1x_2$ and the fundamental hypermultiplet,
i.e.~the Hilbert series of the Higgs branch $\mathrm{Sym}^n(\mathbb{C}^2)$ of the $U(n)$ ADHM theory,
and $G_n$ is the same integral without the factor $\prod_i\frac{1}{(1-\ft s_i)(1-\ft s_i^{-1})}$ of the fundamental hypermultiplet.
Their generating functions are
\begin{align}
\label{Higgs_M2}
\sum_{n=0}^{\infty}\Lambda^nH_n&=\PE\Bigl[\frac{\Lambda}{(1-x_1)(1-x_2)}\Bigr],
\\
\label{G_gen}
\sum_{n=0}^{\infty}\Lambda^nG_n&=\PE\Bigl[\frac{\Lambda(1-x_1x_2)}{(1-x_1)(1-x_2)}\Bigr].
\end{align}
The first is the generating function of the Hilbert series of $\mathrm{Sym}^n(\mathbb{C}^2)$ \cite{Benvenuti:2006qr,Okazaki:2022sxo,Hayashi:2024aaf}.
The second follows from the first and the large $N$ limit (\ref{I_inf}).
Indeed for $N\rightarrow\infty$ the sum (\ref{sym_factor}) becomes $\PE[\frac{1}{(1-x_1)(1-x_2)}-1]\prod_{k\ge1}\sum_nx_3^{kn}G_n$ by the first,
while the large $N$ index (\ref{I_inf}) at $x_4=0$ is $\PE[\frac{1-x_1x_2x_3}{(1-x_1)(1-x_2)(1-x_3)}-1]$,
and the equality of the two determines $\sum_n\Lambda^nG_n$ order by order in $x_3$.
Taking the product over $k\ge0$ in (\ref{sym_factor}) and using
\begin{align}
\frac{1}{(1-x_1)(1-x_2)}+\sum_{k=1}^{\infty}x_3^k\frac{1-x_1x_2}{(1-x_1)(1-x_2)}&=\frac{1-x_1x_2x_3}{(1-x_1)(1-x_2)(1-x_3)},
\nonumber
\end{align}
we find
\begin{align}
\label{solvable}
\sum_{N=0}^{\infty}\Lambda^N\,\cI^{N\,\mathrm{M2}}\Bigr|_{x_4=0}
&=\PE\left[\Lambda\frac{1-x_1x_2x_3}{(1-x_1)(1-x_2)(1-x_3)}\right],
\end{align}
i.e.~$\cI^{N\,\mathrm{M2}}$ becomes the symmetric product of (\ref{I1_sym}),
\begin{align}
\label{sym_LambdaN}
\cI^{N\,\mathrm{M2}}\bigr|_{x_4=0}&=\PE\Bigl[\Lambda\,\cI^{1\,\mathrm{M2}}\bigr|_{x_4=0}\Bigr]\Bigr|_{\Lambda^N},
\end{align}
where $|_{\Lambda^N}$ denotes the coefficient of $\Lambda^N$.
We call it the \textit{symmetric product limit}.
The limit $x_3\rightarrow0$ is also a symmetric product limit, in which $x_3$ in (\ref{solvable}) is replaced by $x_4$.
The generating function (\ref{solvable}) follows from the integral formula (\ref{mono_form}) and the large $N$ index (\ref{I_inf}) without our conjectures, and the direct evaluation of the integral formula reproduces it (appendix \ref{app_M2}).
Unlike the limits below, the symmetric product limit is not a sector of enhanced supersymmetry,
since the state $z_1z_2z_3\psi$ of a single M2-brane, where $\psi$ is the fermion of weight $x_1x_2x_3$, is annihilated only by the supercharge of the index and its conjugate.
Accordingly its index is not the Hilbert series of a moduli space.

\paragraph{Coulomb and Higgs indices}
For $x_3,x_4\rightarrow0$ the surviving states are the polynomials in $z_1$ and $z_2$, i.e.~the holomorphic functions on the Higgs branch $\mathrm{Sym}^N(\mathbb{C}^2)$.
The index becomes their Hilbert series $H_N$, the Higgs index \cite{Razamat:2014pta}, whose generating function over $N$ is (\ref{Higgs_M2}), the limit $x_3\rightarrow0$ of (\ref{solvable}).
These states are annihilated by four of the sixteen supercharges, i.e.~they are $1/4$-BPS.
By the mirror symmetry the limit $x_1,x_2\rightarrow0$ gives the Coulomb index, i.e.~the Hilbert series of the Coulomb branch \cite{Cremonesi:2013lqa,Cremonesi:2014kwa,Cremonesi:2014vla}, which is (\ref{Higgs_M2}) with $(x_1,x_2)$ replaced by $(x_3,x_4)$.

\paragraph{Half-BPS limit}
For $x_2,x_3,x_4\rightarrow0$ the surviving states are the polynomials in $z_1$, which are half-BPS \cite{Bhattacharyya:2007sa,Sheikh-Jabbari:2009vjj,Hayashi:2024aaf}, and
\begin{align}
\label{half_M2}
\cI^{N\,\mathrm{M2}}\Bigr|_{x_2=x_3=x_4=0}&=\frac{1}{(x_1;x_1)_N}.
\end{align}

To summarize, the specializations of the M2-brane indices are as follows.
\begin{center}
\renewcommand{\arraystretch}{1.3}
\begin{tabular}{lll}
\hline
specialization & $\cI^{N\,\mathrm{M2}}$ & \\ \hline
$N=1$ & $\prod_{a=1}^4\frac{(qx_a^{-1};q)_{\infty}}{(x_a;q)_{\infty}}$ & \begin{tabular}{@{}l@{}}free hypermultiplet and\\twisted hypermultiplet\end{tabular} \\
$N\rightarrow\infty$ & $\PE[i^{AdS_4\times S^7}]$ & supergravity on $AdS_4\times S^7$ \\
$x_4\rightarrow0$ & $\PE\Bigl[\Lambda\frac{1-x_1x_2x_3}{(1-x_1)(1-x_2)(1-x_3)}\Bigr]\Bigr|_{\Lambda^N}$ & symmetric product limit \\
$x_3,x_4\rightarrow0$ & Hilbert series of $\mathrm{Sym}^N(\mathbb{C}^2)$ & Higgs index ($1/4$-BPS) \\
$x_2,x_3,x_4\rightarrow0$ & $1/(x_1;x_1)_N$ & half-BPS index \\ \hline
\end{tabular}
\end{center}

\subsection{M5-brane indices}
\label{sec_M5var}
We denote by $\cI^{m\,\mathrm{M5}}$ the index of the 6d $(2,0)$ theory on $m$ M5-branes
\cite{Bhattacharya:2008zy,Kim:2012ava,Kim:2012qf,Lockhart:2012vp,Kim:2013nva},
i.e.~of the theory of type $A_{m-1}$ together with the free tensor multiplet of the center of mass,
\begin{align}
\label{DEF_6d}
\cI^{m\,\mathrm{M5}}(u_1,u_2;p_1,p_2,p_3)&=\Tr\,(-1)^Fu_1^{R_{12}}u_2^{R_{34}}p_1^{J_{12}}p_2^{J_{34}}p_3^{J_{56}},
\end{align}
where $J_{12}$, $J_{34}$ and $J_{56}$ generate the rotations of the three planes of $\mathbb{C}^3\supset S^5$
and $R_{12}$ and $R_{34}$ are the Cartan generators of the $SO(5)$ R-symmetry.
The five fugacities are constrained by
\begin{align}
u_1u_2&=p_1p_2p_3.
\end{align}
In this paper we write all the M5-brane indices, including those in the literature, in these fugacities.\footnote{The fugacities $(u,y_1,y_2,y_3;p)$ of \cite{Hayashi:2024aaf}, which satisfy $y_1y_2y_3=1$, are related to ours by $u_1=p^{\frac32}u$, $u_2=p^{\frac32}u^{-1}$ and $p_{\ell}=py_{\ell}$.}

We normalize $\cI^{m\,\mathrm{M5}}$ so that the vacuum contributes $1$.
Then $\cI^{1\,\mathrm{M5}}$ is the index of the free tensor multiplet and $\cI^{m\,\mathrm{M5}}/\cI^{1\,\mathrm{M5}}$ is the index of the theory of type $A_{m-1}$.
The index of \cite{Kim:2013nva} contains in addition the vacuum factor $u_1^{-m(m^2-1)/6}$,
and the partition function on $S^1\times S^5$ \cite{Kim:2012ava,Lockhart:2012vp,Kim:2012qf} contains the factor of the supersymmetric Casimir energy \cite{Bobev:2015kza}.
We compare the indices without these factors.

\subsubsection{\texorpdfstring{5d $\mathcal{N}=1^*$ Nekrasov partition function}{5d N=1* Nekrasov partition function}}
\label{sec_Nekrasov}
The known expressions for the M5-brane index in section \ref{sec_5d} and our formulas in section \ref{sec_M5} are written in terms of the Nekrasov instanton partition function of the 5d $\mathcal{N}=1^*$ $U(m)$ gauge theory,
i.e.~the $U(m)$ gauge theory with an adjoint hypermultiplet, on $S^1\times\mathbb{R}^4$ in the $\Omega$-background \cite{Nekrasov:2002qd,Nekrasov:2003rj,Kim:2011mv}.
We review it and fix our conventions.
The partition function is the sum over the fixed points of the moduli space of $U(m)$ instantons under the torus action,
which are labeled by the $m$-tuples of partitions $\vec{\lambda}=(\lambda_1,\cdots,\lambda_m)$.
In our conventions it is
\begin{align}
\label{Nek}
Z_m(\fq;q_1,q_2;\kappa;w)&=\sum_{\vec{\lambda}}\Bigl(\frac{\fq}{\kappa^m}\Bigr)^{|\vec{\lambda}|}
\prod_{a,b=1}^m\frac{N_{\lambda_a\lambda_b}(\kappa w_a/w_b)}{N_{\lambda_a\lambda_b}(w_a/w_b)},
\\
N_{\lambda\mu}(X)&=\prod_{s\in\lambda}\bigl(1-Xq_1^{-\ell_{\mu}(s)}q_2^{a_{\lambda}(s)+1}\bigr)\prod_{s\in\mu}\bigl(1-Xq_1^{\ell_{\lambda}(s)+1}q_2^{-a_{\mu}(s)}\bigr).
\end{align}
Here $|\vec{\lambda}|=\sum_a|\lambda_a|$, and $a_{\lambda}(s)=\lambda_i-j$ and $\ell_{\lambda}(s)=\lambda'_j-i$ are the arm and leg lengths of the box $s=(i,j)$ with respect to $\lambda$, which are defined by the same formulas for the boxes outside $\lambda$.
We call $N_{\lambda\mu}(X)$ the Nekrasov factor.
In terms of the characters $V_{\lambda}=\sum_{(i,j)\in\lambda}q_1^{i-1}q_2^{j-1}$ of the partitions it is \cite{Nakajima:2003pg}
\begin{align}
\label{Nek_char}
N_{\lambda\mu}(X)&=\PE[-XE_{\lambda\mu}],
\\
\label{E_char}
E_{\lambda\mu}&=q_1q_2V_{\lambda}+V_{\mu}^*-(1-q_1)(1-q_2)V_{\lambda}V_{\mu}^*,
\end{align}
where $V^*$ denotes $V$ with all the variables inverted.
The sum $\sum_{a,b=1}^m\frac{w_a}{w_b}E_{\lambda_a\lambda_b}$ is the character of the tangent space of the moduli space of $U(m)$ instantons at the fixed point $\vec{\lambda}$ \cite{Nakajima:2003pg},
so that $E_{\lambda\mu}$ is the contribution of the pair of the partitions to the tangent character.
The parameters $q_1$ and $q_2$ are those of the $\Omega$-deformation, $\kappa^{-1}$ is the exponentiated mass of the adjoint hypermultiplet,
$w_a$ are the Coulomb branch parameters and $\fq$ is the instanton counting parameter, which we call the instanton fugacity.

To compare (\ref{Nek}) with the literature, we write it in the standard form.
By the character formula (\ref{Nek_char}) the factors of $\prod_{a,b}N_{\lambda_a\lambda_b}(w_a/w_b)$ are $1-X$ for the $2m|\vec{\lambda}|$ weights $X$ of this tangent space,
and those of $\prod_{a,b}N_{\lambda_a\lambda_b}(\kappa w_a/w_b)$ are $1-\kappa X$.
The weights come in pairs $X_{ab}(s)$ and $q_1q_2/X_{ab}(s)$, which are labeled by $a,b=1,\cdots,m$ and the boxes $s\in\lambda_a$, with
\begin{align}
X_{ab}(s)&=\frac{w_b}{w_a}\,q_1^{\ell_{\lambda_b}(s)+1}q_2^{-a_{\lambda_a}(s)}.
\end{align}
Hence, with $[x]=x^{\frac12}-x^{-\frac12}$, the summand of (\ref{Nek}) is
\begin{align}
\label{Nek_sym}
\fq^{|\vec{\lambda}|}\prod_{a,b=1}^m\prod_{s\in\lambda_a}\frac{[\kappa X_{ab}(s)]\,[\kappa q_1q_2X_{ab}(s)^{-1}]}{[X_{ab}(s)]\,[q_1q_2X_{ab}(s)^{-1}]}.
\end{align}
Let $\phi_a$, $\epsilon_1$, $\epsilon_2$ and $m_{\mathrm{adj}}$ be the Coulomb branch parameters, the $\Omega$-deformation parameters and the mass of the adjoint hypermultiplet in \cite{Kim:2011mv},
which are made dimensionless by the radius of $S^1$, and let $\epsilon_+=\frac{\epsilon_1+\epsilon_2}{2}$.
For
\begin{align}
\label{Nek_dict}
q_1&=e^{-2\epsilon_2},&
q_2&=e^{-2\epsilon_1},&
\kappa&=e^{2(\epsilon_+-m_{\mathrm{adj}})},&
w_a&=e^{2\phi_a},
\end{align}
we have $X_{ab}(s)=e^{-2E_{ab}(s)}$ with $E_{ab}(s)=\phi_a-\phi_b-\epsilon_1a_{\lambda_a}(s)+\epsilon_2(\ell_{\lambda_b}(s)+1)$,
and the factor of (\ref{Nek_sym}) for the box $s$ becomes
\begin{align}
\frac{\sinh(E_{ab}(s)+m_{\mathrm{adj}}-\epsilon_+)\,\sinh(E_{ab}(s)-m_{\mathrm{adj}}-\epsilon_+)}{\sinh E_{ab}(s)\,\sinh(E_{ab}(s)-2\epsilon_+)}.
\end{align}
This is the contribution of the fixed point $\{Y_1,\cdots,Y_m\}=\vec{\lambda}$ to the instanton index of \cite{Kim:2011mv},
so that (\ref{Nek}) is the generating function of \cite{Kim:2011mv}, whose instanton fugacity $q$ is our $\fq$.
It is the 5d uplift of the formula of \cite{Bruzzo:2002xf} for the 4d $\mathcal{N}=2^*$ theory, whose factors are linear in $E_{ab}(s)$,
and the shift of the mass by $\epsilon_+$ in (\ref{Nek_dict}) is the one discussed in \cite{Okuda:2010ke,Kim:2011mv}.
For example, for $m=1$ we have
\begin{align}
\label{Nek_U1}
Z_1&=\PE\left[\frac{\fq}{1-\fq}\frac{\kappa^{-1}+\kappa q_1q_2-q_1-q_2}{(1-q_1)(1-q_2)}\right],
\end{align}
whose single-particle index is $\frac{\fq}{1-\fq}I_{\mathrm{com}}$ with the index $I_{\mathrm{com}}$ of the center of mass modes in \cite{Kim:2011mv}.
For general $m$ the one-instanton term is
\begin{align}
\label{Nek_1inst}
Z_m&=1+\fq\,\frac{\kappa^{-1}+\kappa q_1q_2-q_1-q_2}{(1-q_1)(1-q_2)}\sum_{a=1}^m\prod_{b\neq a}F\Bigl(\frac{w_a}{w_b}\Bigr)+\mathcal{O}(\fq^2),
\\
F(x)&=\frac{(1-\kappa q_1q_2x)(1-\kappa x^{-1})}{\kappa(1-q_1q_2x)(1-x^{-1})}.
\end{align}

\subsubsection{5d descriptions of the M5-brane index}
\label{sec_5d}
On a circle the 6d $(2,0)$ theory on $m$ M5-branes reduces to the 5d maximal super Yang-Mills theory with the gauge group $U(m)$, whose instantons carry the Kaluza-Klein momentum \cite{Douglas:2010iu,Lambert:2010iw,Kim:2011mv}.
We summarize the two approaches based on it, which reduce the 6d theory along the time circle and along the Hopf fiber of $S^5$.
In both approaches the expressions for the index with $m\ge2$ are integrals over the Coulomb branch parameters of the product of three Nekrasov partition functions and the classical and perturbative factors,
in the latter case together with a sum over the fluxes.
They have been evaluated in the unrefined limit $u_1=p_3$, and the latter also to low orders with all the fugacities.
The Nekrasov partition functions sit at the fixed loci of the torus action on the 5d space,
i.e.~at the three circles of $S^5$ on which two of the three coordinates vanish, or at their images, the three fixed points of $\mathbb{CP}^2$.
In section \ref{sec_M5} we propose different formulas for the index, which we compare with these expressions in section \ref{sec_circles}.
We write $p_i=e^{-\beta\omega_i}$ and $u_I=e^{-\beta\Delta_I}$ with $\Delta_1+\Delta_2=\omega_1+\omega_2+\omega_3$.
\paragraph{Super Yang-Mills theory on $S^5$}
\label{sec_5d_S5}
The reduction along the time circle of $S^1\times S^5$, which acts freely, gives the theory on $S^5$.
The index is identified with the partition function of the theory on the squashed $S^5$, in which $\beta$ is proportional to the square of the gauge coupling,
up to the factor of the supersymmetric Casimir energy \cite{Kim:2012ava,Lockhart:2012vp,Kim:2012qf,Imamura:2012efi,Bobev:2015kza}.
The localization gives \cite{Kim:2012qf} (see also \cite{Lockhart:2012vp,Haghighat:2013gba,Bullimore:2014upa,Kim:2016usy})
\begin{align}
\label{lit_S5}
&Z_{S^5}=\frac{1}{m!}\int_{\mathbb{R}^m}\prod_{a=1}^md\lambda_a\,
\exp\Bigl(-\frac{2\pi^2}{\beta\omega_1\omega_2\omega_3}\sum_{a=1}^m\lambda_a^2\Bigr)
\prod_{k=1}^3Z^{(k)}_{\mathrm{pert}}(\lambda)
\nonumber\\
&\times\prod_{k=1}^3
Z_m\Bigl(\fq=e^{-\frac{4\pi^2}{\beta\omega_k}};\,q_1=e^{\frac{2\pi i\omega_i}{\omega_k}},q_2=e^{\frac{2\pi i\omega_j}{\omega_k}};\,\kappa=e^{-\frac{2\pi i\Delta_1}{\omega_k}};\,w_a=e^{\frac{2\pi\lambda_a}{\omega_k}}\Bigr),
\end{align}
where $\{i,j,k\}=\{1,2,3\}$ and $Z_m$ is the Nekrasov partition function (\ref{Nek}).
The $k$-th factor is associated with the circle of $S^5\subset\mathbb{C}^3$ on which the two coordinates other than the $k$-th one vanish.
The perturbative factor $Z^{(k)}_{\mathrm{pert}}$ is the perturbative part of the partition function of the 5d $\mathcal{N}=1^*$ theory on $S^1\times\mathbb{R}^4$ with the same parameters,
so that $Z^{(k)}_{\mathrm{pert}}Z_m$ is the full partition function near the $k$-th circle.
The product of the three perturbative factors gives the one-loop determinant of the vector multiplet and the adjoint hypermultiplet on $S^5$,
which is written in terms of the triple sine functions \cite{Kim:2012ava,Imamura:2012efi,Lockhart:2012vp,Kim:2012qf}.
The parameters of $Z_m$ in (\ref{lit_S5}) are not the fugacities of the index but their images under the $SL(3,\mathbb{Z})$ transformation in \cite{Lockhart:2012vp}.
Namely, the parameters $(\fq,q_1,q_2,\kappa)$ of the $k$-th factor are obtained from $(p_k,p_i,p_j,u_1)=(e^{-\beta\omega_k},e^{-\beta\omega_i},e^{-\beta\omega_j},e^{-\beta\Delta_1})$
by replacing $\beta\omega_k$ with $\frac{4\pi^2}{\beta\omega_k}$ and $\beta\omega_i$, $\beta\omega_j$ and $\beta\Delta_1$ with $-\frac{2\pi i\omega_i}{\omega_k}$, $-\frac{2\pi i\omega_j}{\omega_k}$ and $\frac{2\pi i\Delta_1}{\omega_k}$.
This is because the 5d theory is obtained by the reduction along the time circle, whose size is proportional to $\beta$,
so that the square of the 5d gauge coupling is proportional to $\beta$.
Hence the instantons, which carry the Kaluza-Klein momentum along the circle \cite{Kim:2011mv}, have the weight $e^{-\frac{4\pi^2}{\beta\omega_k}}$ near the $k$-th circle \cite{Kim:2012qf}.
Thus (\ref{lit_S5}) is an expansion at small $\beta$, i.e.~at $p_i\rightarrow1$, whereas the index is an expansion at $p_i\rightarrow0$.
In these variables the index is
\begin{align}
\label{lit_S5_index}
\cI^{m\,\mathrm{M5}}(u_1,u_2;p_1,p_2,p_3)&=e^{\beta E_{\mathrm{SUSY}}}\,Z_{S^5},
\end{align}
where the perturbative determinants are normalized as in \cite{Kim:2012qf}.\footnote{The parameters of \cite{Kim:2012qf} are the squashing parameters $a$, $b$ and $c$ with $a+b+c=0$ and the mass $m$ of the adjoint hypermultiplet, which are related to ours by $(\omega_1,\omega_2,\omega_3)=(1+a,1+b,1+c)$ and $\Delta_{1,2}=\frac32\pm m$.}
The factor $e^{\beta E_{\mathrm{SUSY}}}$ is the inverse of the factor $e^{-\beta\epsilon_0}$ of the index Casimir energy in \cite{Kim:2012qf},
which was computed in \cite{Kim:2012ava,Kim:2012qf,Minahan:2013jwa,Kim:2013nva} and is identified with the supersymmetric Casimir energy determined by the anomaly polynomial of the 6d $(2,0)$ theory \cite{Bobev:2015kza}.
For $m=1$, (\ref{lit_S5_index}) is the index of \cite{Kim:2012qf}, in which the integral over the single eigenvalue gives the factor $\bigl(\frac{\beta}{2\pi}\omega_1\omega_2\omega_3\bigr)^{\frac12}$.
To obtain the index from the expression (\ref{lit_S5_index}) one has to sum over the instantons, perform the integral over $\lambda_a$ and expand the result in $e^{-\beta}$.
This has been achieved in two cases \cite{Kim:2012qf,Kim:2016usy}.
For $m=1$ the integral is trivial and the three factors combine into the index of the free tensor multiplet (section \ref{sec_m1}) \cite{Lockhart:2012vp,Kim:2012qf}.
For $m\ge2$ it has been achieved in the unrefined limit $u_1=p_3$ (section \ref{sec_limits}).
In this limit two of the instanton partition functions are trivial, the third one is a power of the Dedekind eta function
and the integral is that of a Chern-Simons matrix model \cite{Kim:2012ava,Kim:2012qf,Bullimore:2014upa}.
The result is the unrefined index in section \ref{sec_limits}.

It was suggested in \cite{Lockhart:2012vp} that the three factors in (\ref{lit_S5}) combine into a single partition function with the modular transformed parameters.
The index would then be an integral over the Coulomb branch parameters of the partition function of the 5d theory on $S^1\times\mathbb{R}^4$,
\begin{align}
\label{lit_LV}
&\cI^{m\,\mathrm{M5}}(u_1,u_2;p_1,p_2,p_3)=\int d^mw\;Z^{\mathrm{cl}}_m(w)\,Z^{\mathrm{pert}}_m(w)
\nonumber\\
&\times Z_m\Bigl(\fq=p_3;\,q_1=p_1,q_2=p_2;\,\kappa=\frac{p_3}{u_1};\,w\Bigr),
\end{align}
where the Nekrasov partition function (\ref{Nek}) is evaluated directly at the fugacities of the index,
and $Z^{\mathrm{cl}}_m$ and $Z^{\mathrm{pert}}_m$ are the classical and perturbative parts of the partition function of the 5d $\mathcal{N}=1^*$ theory on $S^1\times\mathbb{R}^4$,
i.e.~the classical action and the one-loop determinant as in $Z^{(k)}_{\mathrm{pert}}$ of (\ref{lit_S5}), but with these parameters.
In \cite{Lockhart:2012vp} this is written as an integral of the refined topological string partition function, which includes the classical part and the instanton part $Z_m$, while the measure, the perturbative part and the contour are not specified.

\paragraph{Super Yang-Mills theory on $\mathbb{R}\times\mathbb{CP}^2$}
\label{sec_5d_CP2}
The reduction of the 6d theory along the Hopf fiber of $S^5$, which acts freely, leads to a 5d theory on $\mathbb{R}\times\mathbb{CP}^2$ \cite{Kim:2012tr,Kim:2013nva},
whose index is \cite{Kim:2013nva}
\begin{align}
\label{lit_CP2}
&u_1^{-\frac{m(m^2-1)}{6}}\,\cI^{m\,\mathrm{M5}}(u_1,u_2;p_1,p_2,p_3)=\frac{1}{m!}\sum_{s\in\mathbb{Z}^m}\oint\prod_{a=1}^m\frac{d\lambda_a}{2\pi}\,
e^{\frac{\beta}{2}\sum_as_a^2-i\sum_as_a\lambda_a}
\prod_{k=1}^3Z^{(k)}_{\mathrm{pert}}(\lambda,s)
\nonumber\\
&\times\prod_{k=1}^3Z_m\Bigl(\fq=p_k;\,q_1=\frac{p_i}{p_k},q_2=\frac{p_j}{p_k};\,\kappa=\frac{p_k}{u_1};\,w\Bigr),
\end{align}
where $s_a$ are the fluxes on $\mathbb{CP}^2$, $\lambda_a$ are the holonomies along the time circle and $\{i,j,k\}=\{1,2,3\}$.
Here $\mathbb{R}$ is the time of $\mathbb{R}\times S^5$, and the index, i.e.~the trace over the Hilbert space on $\mathbb{CP}^2$, is computed by the path integral on $S^1\times\mathbb{CP}^2$, whose $S^1$ is the time circle of $S^1\times S^5$.
The three factors come from the fixed points of $\mathbb{CP}^2$.
In the $k$-th factor $Z_m$ is the Nekrasov partition function (\ref{Nek}), whose Coulomb branch parameters $w_a$ are $e^{-i\lambda_a}$ shifted by the fluxes $s_a$.
The factor $Z^{(k)}_{\mathrm{pert}}$ is the corresponding perturbative part, i.e.~the one-loop determinant of the vector multiplet and the adjoint hypermultiplet at the fixed point in the flux sector $s$ \cite{Kim:2013nva}.
In (\ref{lit_S5}) the instanton fugacity of the $k$-th factor is $\fq=e^{\frac{4\pi^2}{\log p_k}}$, the image of $p_k$ under the replacement of $\beta\omega_k$ with $\frac{4\pi^2}{\beta\omega_k}$, which is small for $p_k\rightarrow1$.
In contrast, in (\ref{lit_CP2}) it is $\fq=p_k$ itself,
so that the sums over the instantons and the fluxes give the index directly as a power series in the fugacities.
The contour is not the unit torus.
It is specified by a prescription for the poles of the instanton partition functions, which has not been derived rigorously \cite{Kim:2013nva,Kim:2016usy}.
The index is expanded in the grading in which $p_i$ and $u_1$ have degree one and $u_2=p_1p_2p_3/u_1$ has degree two.\footnote{The fugacities of \cite{Kim:2013nva} are $q=e^{-\beta}$, $y=e^{\beta\hat{m}}$ and $y_{\ell}$ with $y_1y_2y_3=1$, which are related to ours by $p_{\ell}=qy_{\ell}$, $u_1=qy$ and $u_2=q^2/y$, so that the power of $q$ is this degree.}
The vacuum comes from the flux $s=(m-1,m-3,\cdots,1-m)$ and has the factor $u_1^{-m(m^2-1)/6}$, which was interpreted in \cite{Kim:2013nva} as a contribution to the vacuum energy.
It is absent in our normalization $\cI^{m\,\mathrm{M5}}=1+\cdots$, and we have put it on the left-hand side of (\ref{lit_CP2}).
Apart from this factor, (\ref{lit_CP2}) was evaluated for $m=1$, where it gives the index of the free tensor multiplet,
in the unrefined limit, where it gives the same result as (\ref{lit_S5}),
and with all the fugacities through degree two for general $m\ge2$ and through degree three for $m=2,3$ \cite{Kim:2013nva}.
For $m=2$ the part of degree three differs from that of the supergravity index by $-u_1^3$, and for $m=3$ it agrees with it.

\subsubsection{\texorpdfstring{$m=1$}{m=1}}
\label{sec_m1}
For a single M5-brane the index is that of the free tensor multiplet \cite{Bhattacharya:2008zy},
\begin{align}
\label{I5_1}
\cI^{1\,\mathrm{M5}}&=\PE[i_1]=\frac{(p_1p_2;p_1,p_2,p_3)_{\infty}(p_1p_3;p_1,p_2,p_3)_{\infty}(p_2p_3;p_1,p_2,p_3)_{\infty}}{(u_1;p_1,p_2,p_3)_{\infty}(u_2;p_1,p_2,p_3)_{\infty}(p_1p_2p_3;p_1,p_2,p_3)_{\infty}},
\\
\label{i1_def}
i_1&=\frac{u_1+u_2-e_2(\mathbf{p})+e_3(\mathbf{p})}{(1-p_1)(1-p_2)(1-p_3)},
\end{align}
where $e_k(\mathbf{p})$ are the elementary symmetric polynomials of $\mathbf{p}=(p_1,p_2,p_3)$,
\begin{align}
\label{e_def}
e_1(\mathbf{p})&=p_1+p_2+p_3,&e_2(\mathbf{p})&=p_1p_2+p_1p_3+p_2p_3,&e_3(\mathbf{p})&=p_1p_2p_3.
\end{align}
The function $i_1$ is the single-particle index of the free tensor multiplet.

\subsubsection{\texorpdfstring{Large $m$}{Large m}}
\label{sec_largem}
In the large $m$ limit the index becomes the supergravity index on $AdS_7\times S^4$ \cite{Bhattacharya:2008zy},
\begin{align}
\label{I5_inf}
\cI^{\infty\,\mathrm{M5}}&=\PE[i^{AdS_7\times S^4}],
\end{align}
where
\begin{align}
\label{ik}
i_k&=\frac{h_k(\mathbf{u})-e_2(\mathbf{p})h_{k-1}(\mathbf{u})+e_1(\mathbf{p})e_3(\mathbf{p})h_{k-2}(\mathbf{u})-e_3(\mathbf{p})^2h_{k-3}(\mathbf{u})+\delta_{k,1}e_3(\mathbf{p})}{(1-p_1)(1-p_2)(1-p_3)},\\
\label{iAdS7}
i^{AdS_7\times S^4}&=\sum_{k=1}^{\infty}i_k=\frac{u_1+u_2-e_2(\mathbf{p})+e_1(\mathbf{p})e_3(\mathbf{p})-e_3(\mathbf{p})(u_1+u_2)}{(1-u_1)(1-u_2)(1-p_1)(1-p_2)(1-p_3)},
\end{align}
and $h_k(\mathbf{u})=h_k(u_1,u_2)=\sum_{j=0}^ku_1^ju_2^{k-j}$ are the complete symmetric polynomials of $\mathbf{u}=(u_1,u_2)$ with $h_k(\mathbf{u})=0$ for $k<0$.
For $k=1$, (\ref{ik}) is $i_1$ in (\ref{i1_def}).
For $k\ge2$, $i_k$ is the single-particle index of the modes of the $k$-th Kaluza-Klein level of 11d supergravity on $AdS_7\times S^4$
and $i^{AdS_7\times S^4}$ is the single-particle index of the supergravity on $AdS_7\times S^4$ including the free tensor multiplet \cite{Bhattacharya:2008zy}.

\subsubsection{Special fugacity limits}
\label{sec_limits}
We next consider the specializations of the fugacities which we use to test the formulas for the M5-brane indices.
In the limits $p_i\rightarrow0$ we keep $u_1$ fixed, so that $u_2=p_1p_2p_3/u_1\rightarrow0$.
Since the weight in (\ref{DEF_6d}) is $u_1^{R_{12}-R_{34}}p_1^{J_{12}+R_{34}}p_2^{J_{34}+R_{34}}p_3^{J_{56}+R_{34}}$,
for $p_3\rightarrow0$ only the states with $J_{56}+R_{34}=0$ survive, and similarly for $p_1$ and $p_2$.

\paragraph{Chiral algebra limit}
For $u_2=p_1$ the index reduces to the vacuum character of the chiral algebra $\mathcal{W}_{\mathfrak{gl}(m)}$,
i.e.~of the $\mathcal{W}$-algebra $\mathcal{W}_{\mathfrak{sl}(m)}$ and the Heisenberg algebra.
This is the chiral algebra limit of the index, in which only the operators of the chiral algebra of the 6d theory supported on the plane rotated by $J_{12}$ contribute \cite{Beem:2014kka}.
By the symmetries under $u_1\leftrightarrow u_2$ and the permutations of $p_i$ the same holds for $u_I=p_i$ with any $I$ and $i$, with $p_1$ replaced by $p_i$.
In particular the limit $u_1=p_3$, in which
\begin{align}
\label{unrefined}
\cI^{m\,\mathrm{M5}}\Bigr|_{u_1=p_3}&=\prod_{k=1}^m\frac{1}{(p_3^k;p_3)_{\infty}},
\end{align}
is the unrefined index studied in \cite{Kim:2012ava,Kim:2012qf,Kim:2013nva},
where the vacuum character of $\mathcal{W}_{\mathfrak{gl}(m)}$ was obtained from the 5d maximal super Yang-Mills theories on $S^5$ and on $\mathbb{R}\times\mathbb{CP}^2$ (section \ref{sec_5d})
before its identification with the chiral algebra \cite{Beem:2014kka}.
It was extended to the indices with the codimension two and four defects in \cite{Bullimore:2014upa}.

\paragraph{Twisted limit}
For $p_2,p_3\rightarrow0$ the M5-brane giant graviton expansion of the Higgs index of the ADHM theory with one flavor gives the $1/4$-BPS index \cite{Hayashi:2024aaf,Hayashi:2025ukc}
\begin{align}
\label{M5_quarter}
\cI^{m\,\mathrm{M5}}\Bigr|_{p_2=p_3=0}&=\prod_{k=1}^m\frac{1}{(u_1^k;p_1)_{\infty}}.
\end{align}
For $u_1=p_1$ it reduces to the vacuum character $\prod_{k=1}^m(p_1^k;p_1)_{\infty}^{-1}$ of $\mathcal{W}_{\mathfrak{gl}(m)}$ in the chiral algebra limit,
so that it refines the character of the chiral algebra by $u_1$.
Following \cite{Hayashi:2024aaf} we call it the \textit{twisted limit}.\footnote{The name comes from the fact that the chiral algebra of the 6d $(2,0)$ theory, which it refines, is obtained from a topological-holomorphic twist with an $\Omega$-deformation \cite{Yagi:2011vd,Bobev:2020vhe}, as in four dimensions \cite{Oh:2019bgz}.}

\paragraph{Refined twisted limit}
For $p_3\rightarrow0$ the M5-brane giant graviton expansion of the symmetric product limit (\ref{solvable}) gives (section \ref{sec_GGdef})
\begin{align}
\label{M5_p3zero}
\cI^{m\,\mathrm{M5}}\Bigr|_{p_3=0}&=\PE\left[\sum_{k=1}^m\frac{u_1^k-u_1^{k-1}p_1p_2}{(1-p_1)(1-p_2)}\right]=\prod_{k=1}^m\frac{(p_1p_2u_1^{k-1};p_1,p_2)_{\infty}}{(u_1^k;p_1,p_2)_{\infty}},
\end{align}
which reduces to the twisted limit (\ref{M5_quarter}) for $p_2\rightarrow0$.
We call it the \textit{refined twisted limit}, since it refines (\ref{M5_quarter}) by the fugacity $p_2$,
as the symmetric product limit (\ref{solvable}) refines the Higgs index (\ref{Higgs_M2}) by $x_3$.
For $m=1$ it is the index $\PE[(u_1-p_1p_2)/((1-p_1)(1-p_2))]$ of the free tensor multiplet at $p_3=0$.

\paragraph{Half-BPS limit}
For $p_1,p_2,p_3\rightarrow0$ the index becomes the half-BPS index \cite{Bhattacharyya:2007sa}
\begin{align}
\label{M5_half}
\cI^{m\,\mathrm{M5}}\Bigr|_{p_1=p_2=p_3=0}&=\prod_{k=1}^m\frac{1}{1-u_1^k},
\end{align}
which counts the half-BPS operators generated by the traces of the powers of degrees $1,\cdots,m$, i.e.~by the basic invariant polynomials of $\mathfrak{u}(m)$.

To summarize, the specializations of the M5-brane indices are as follows.
\begin{center}
\renewcommand{\arraystretch}{1.3}
\begin{tabular}{lll}
\hline
specialization & $\cI^{m\,\mathrm{M5}}(u_1,u_2;p_1,p_2,p_3)$ & \\ \hline
$m=1$ & $\PE[i_1]$ & free tensor multiplet \\
$m\rightarrow\infty$ & $\PE[i^{AdS_7\times S^4}]$ & supergravity on $AdS_7\times S^4$ \\
$u_I=p_i$ & $\prod_{k=1}^m(p_i^k;p_i)_{\infty}^{-1}$ & vacuum character of $\mathcal{W}_{\mathfrak{gl}(m)}$ \\
$p_3\rightarrow0$ & $\prod_{k=1}^m\frac{(p_1p_2u_1^{k-1};p_1,p_2)_{\infty}}{(u_1^k;p_1,p_2)_{\infty}}$ & refined twisted limit \\
$p_2,p_3\rightarrow0$ & $\prod_{k=1}^m(u_1^k;p_1)_{\infty}^{-1}$ & twisted limit ($1/4$-BPS) \\
$p_1,p_2,p_3\rightarrow0$ & $\prod_{k=1}^m(1-u_1^k)^{-1}$ & half-BPS index \\ \hline
\end{tabular}
\end{center}
The first three and the last are the properties expected for the index of the 6d $(2,0)$ theory,
while the refined twisted limit and the twisted limit are obtained from the indices of the M2-branes through the M5-brane giant graviton expansion.

\section{M5-brane giant graviton expansion}
\label{sec_M5}
\label{sec_GGdef}
In this section we study the giant graviton expansions of the M2-brane indices in terms of the M5-brane giant gravitons, which we call the \textit{M5-brane giant graviton expansions}.
The giant gravitons are M5-branes wrapping $S^5=S^7\cap\{z_a=0\}$ for one of the four planes \cite{McGreevy:2000cw,Mikhailov:2000ya,Arai:2020uwd,Hayashi:2024aaf}.
The $m$ giant gravitons carry the charge $mN$ under the rotation of the plane $z_a$, which gives the weight $x_a^{mN}$.
Their world-volume theory is the 6d $(2,0)$ theory on $m$ M5-branes, whose index (\ref{DEF_6d}) has the fugacities related to those of the M2-branes as follows.
The rotations $J_{12}$, $J_{34}$ and $J_{56}$ of the three planes along the giant gravitons are those of the planes $z_b$ with $b\neq a$,
and the $SO(5)$ R-symmetry rotates the normal directions, i.e.~the plane $z_a$ and the three directions of $AdS_4$.
The generator $R_{12}$ is the rotation of the plane $z_a$, whose fugacity is inverted \cite{Arai:2020uwd,Imamura:2022aua},
since an excitation in this plane moves the giant gravitons away from $z_a=0$, where their charge $mN$ is the largest, and lowers this charge.
The generator $R_{34}$ is the rotation of a plane in $AdS_4$, whose fugacity is $q$.
For the giant gravitons wrapping the locus $z_a=0$ the fugacities of the M5-brane index are thus
\begin{align}
\label{var_M5}
u_1&=x_a^{-1},&
u_2&=q,&
(p_1,p_2,p_3)&=(x_b)_{b\neq a},
\end{align}
and the constraint $u_1u_2=p_1p_2p_3$ follows from $q=x_1x_2x_3x_4$.
We consider the single sum expansions \cite{Murthy:2022ien,Imamura:2022aua,Fujiwara:2023bdc,Hayashi:2025ukc}
\begin{align}
\label{GG}
\frac{\cI^{N\,\mathrm{M2}}}{\cI^{\infty\,\mathrm{M2}}}
&=\sum_{m=0}^{\infty}x_a^{mN}\,\cI^{m\,\mathrm{M5}}\bigl(x_a^{-1},q;\,(x_b)_{b\neq a}\bigr),
\end{align}
where $\cI^{0\,\mathrm{M5}}=1$ and the coefficients $\cI^{m\,\mathrm{M5}}(u_1,u_2;p_1,p_2,p_3)$, the M5-brane indices of wrapping number $m$,
are expected to be the indices (\ref{DEF_6d}) of the 6d $(2,0)$ theory on $m$ M5-branes in section \ref{sec_M5var} at the fugacities (\ref{var_M5}).

The expansion (\ref{GG}) is understood as an identity of formal series as in \cite{Imamura:2021ytr,Gaiotto:2021xce,Imamura:2022aua,Hayashi:2025ukc}.
We first expand both sides in the three fugacities $x_b$ with $b\neq a$.
At each order the coefficients of $\cI^{m\,\mathrm{M5}}$, which we observe to be rational functions of $u_1$ (appendix \ref{app_fwd}),
are continued to $u_1=x_a^{-1}$ and expanded in $x_a$.
This is the analytic continuation of \cite{Arai:2020uwd,Imamura:2022aua}.
The giant gravitons wrapping the other loci also contribute to the index as a function of the fugacities.
We do not consider the corresponding multiple sums.
For $N=0$ we have $\cI^{0\,\mathrm{M2}}=1$, and (\ref{GG}) becomes the sum rule
\begin{align}
\label{GG_sum}
\sum_{m=0}^{\infty}\cI^{m\,\mathrm{M5}}\bigl(x_a^{-1},q;\,(x_b)_{b\neq a}\bigr)&=\frac{1}{\cI^{\infty\,\mathrm{M2}}}=\PE[-i^{AdS_4\times S^7}],
\end{align}
which relates the M5-brane indices to the supergravity index on $AdS_4\times S^7$.

In the symmetric product limit (\ref{solvable}) the expansion (\ref{GG}) with $a=1$ follows exactly, without any formula for the M5-brane indices.
The single-particle index in (\ref{solvable}) is
\begin{align}
g&=\frac{1-x_1x_2x_3}{(1-x_1)(1-x_2)(1-x_3)}=\frac{1}{(1-x_2)(1-x_3)}+\sum_{n=1}^{\infty}x_1^n\frac{1-x_2x_3}{(1-x_2)(1-x_3)}.
\nonumber
\end{align}
At each order in $x_2$ and $x_3$, $\PE[\Lambda g]$ is a polynomial in $\Lambda$ divided by $(\Lambda;x_1)_{\infty}$,
whose poles at $\Lambda=x_1^{-m}$ with $m\ge0$ are simple and come from the terms $\Lambda x_1^m$ in $\Lambda g$.
Near $\Lambda=x_1^{-m}$ we have $\PE[\Lambda g]\simeq\PE[x_1^{-m}g-1]/(1-\Lambda x_1^m)$.
For $|x_1|<1$ the function decays faster than any power of $\Lambda$ away from the poles,
so that the coefficient of $\Lambda^N$ is the sum of the residues \cite{Gaiotto:2021xce},
\begin{align}
\label{GG_sym}
\frac{\cI^{N\,\mathrm{M2}}}{\cI^{\infty\,\mathrm{M2}}}\Bigr|_{x_4=0}&=\sum_{m=0}^{\infty}x_1^{mN}\,\PE\bigl[(x_1^{-m}-1)g\bigr],
\end{align}
where $\cI^{\infty\,\mathrm{M2}}|_{x_4=0}=\PE[g-1]$.
With the identification (\ref{var_M5}) for $a=1$ we have $(x_1^{-m}-1)g=\sum_{k=1}^m(u_1^k-u_1^{k-1}p_1p_2)/((1-p_1)(1-p_2))$ at $p_3=x_4=0$,
so that (\ref{GG_sym}) is the expansion (\ref{GG}) with $a=1$ at $p_3=0$, whose coefficients are (\ref{M5_p3zero}).
The same holds for $a=4$ at $x_3=0$, since the index at $x_3=0$ is (\ref{solvable}) with $x_3$ replaced by $x_4$, whose single-particle index is symmetric under the permutations of $x_1$, $x_2$ and $x_4$.

In the rest of this section we propose three formulas for the M5-brane indices $\cI^{m\,\mathrm{M5}}$ in (\ref{GG}), one for each type of the expansions in section \ref{sec_three}.
Their forms are determined by the reductions of the 6d theory on the giant gravitons along the M-theory circles of the ADHM theory and of the ABJM theory (sections \ref{sec_A}, \ref{sec_B} and \ref{sec_C}).
They are different from the expressions in section \ref{sec_5d}, with which we compare them in section \ref{sec_circles}.
We also rewrite the first formula as a sum over the plane partitions (section \ref{sec_crystal}) and extend it to the indices with codimension two defects (section \ref{sec_codim}) and to the 6d $(2,0)$ theories of type D with and without the defects (section \ref{sec_typeD}).

\subsection{Three expansions and their M-theory circles}
\label{sec_three}
\label{sec_proposal}
\label{sec_reductions}
\label{sec_5dpic}
The two descriptions of the M2-branes in section \ref{sec_mono} describe the four planes $z_a$ of $\mathbb{C}^4$ differently, and accordingly the expansion (\ref{GG}) takes three forms.
In the ADHM theory $x_1$ and $x_2$ are the weights of the scalar fields in the adjoint hypermultiplet, from which the Higgs branch operators are built,
and $x_3$ and $x_4$ are those of the monopole operators of charges $-1$ and $+1$, which are Coulomb branch operators (section \ref{sec_full_index}).
The giant gravitons wrapping $z_4=0$ carry the weight $x_4^{mN}$ of the monopole operator of flux $(m,\cdots,m)$,
and those wrapping $z_1=0$ carry the weight $x_1^{mN}$ of the $m$-th power of the determinant of the scalar field of weight $x_1$.
We call the expansions (\ref{GG}) for $a=3,4$ and for $a=1,2$ the \textit{Coulomb branch expansion} and the \textit{Higgs branch expansion}, respectively.
In the ABJM theory all the four planes are described by the bifundamental scalar fields,
and the giant gravitons wrapping $z_a=0$ carry the weight $x_a^{mN}$ of the $m$-th power of the determinant of the bifundamental scalar field of weight $x_a$, a dibaryon operator.
We call the expansion (\ref{GG}) in this description the \textit{dibaryon expansion}, which takes the same form for all $a$.
In the Coulomb limit $x_1,x_2\rightarrow0$ the Coulomb branch expansion reduces to the giant graviton expansion of the Coulomb index,
and in the Higgs limit $x_3,x_4\rightarrow0$ the Higgs branch expansion reduces to that of the Higgs index \cite{Hayashi:2024aaf,Hayashi:2025ukc}, whose M5-brane indices are (\ref{M5_quarter}).
All the expansions should give the same functions $\cI^{m\,\mathrm{M5}}$, but the descriptions treat the giant gravitons differently, which leads to different formulas.

In both descriptions the sum over the fluxes is the sum over the momenta along the M-theory circle, i.e.~over the D0-brane charges in the Type IIA description (appendix \ref{app_flux}).
The Type IIA description of the ADHM theory consists of $N$ D2-branes inside a D6-brane \cite{deBoer:1996mp,Porrati:1996xi}.
In this description the magnetic flux through $S^2$ carries the D0-brane charge by the Wess-Zumino coupling $\int C_1\wedge\Tr\,F$ of the D2-branes to the Ramond-Ramond one-form \cite{Douglas:1995bn},
so that the M-theory circle is generated by the topological symmetry $U(1)_z$, whose charge is the total flux.
The scalar fields $z_1$ and $z_2$ of the adjoint hypermultiplet are the positions of the D2-branes along the D6-brane and are neutral under $U(1)_z$,
while the monopole operators $z_3$ and $z_4$ of fluxes $-1$ and $+1$ have the topological charges $-1$ and $+1$.
For $N=1$ they are the holomorphic coordinates of the Coulomb branch $\mathbb{C}^2$, the Taub-NUT space into which the three directions transverse to the D6-brane and the M-theory circle combine,
and $U(1)_z$ rotates them in the opposite directions.
We orient the M-theory circle so that the momentum along it is minus the total flux, as for the ABJM theory below.
This is a convention, and the opposite orientation exchanges the instantons and the anti-instantons.
With this orientation $(z_1,z_2,z_3,z_4)$ have the charges $(0,0,1,-1)$.
In the ABJM theory the M-theory circle is generated by the symmetry $U(1)_b$, under which the bifundamental scalar fields of the weights $x_a$, i.e.~$(z_1,z_2,z_3,z_4)$, have the charges $(-1,1,-1,1)$ \cite{Aharony:2008ug}.
The integrals over the overall phases of $s^{(1)}_i$ and of $s^{(2)}_i$ in (\ref{ABJM_form}) with the Chern-Simons factor $\prod_i(s^{(1)}_i)^{m^{(1)}_i}(s^{(2)}_i)^{-m^{(2)}_i}$ impose the Gauss law
\begin{align}
\label{Gauss_ABJM}
b&=-\sum_{i=1}^Nm^{(1)}_i=-\sum_{i=1}^Nm^{(2)}_i,
\end{align}
which identifies the charge $b$ of $U(1)_b$ with minus the total flux, as for the momentum along the M-theory circle of the ADHM theory.
Hence the dibaryon with $b=mN$ for the giant gravitons wrapping $z_4=0$ appears in the sectors with the total flux $-mN$.
Since it has the weight $\prod_i(s^{(1)}_i/s^{(2)}_i)^m$, it is canceled by the Chern-Simons factor in the flux sector in which all the fluxes of both gauge groups are $-m$.

The giant gravitons wrapping $z_a=0$ wrap $S^5$ in the space $\mathbb{C}^3$ of the other three coordinates $z_b$ with $b\neq a$,
whose $k$-th coordinate is rotated with the fugacity $p_k$ in (\ref{var_M5}).
The M-theory circle acts on them with the charges $\zeta_k\in\{0,\pm1\}$, $k=1,2,3$,
which are obtained from the charges of $(z_1,z_2,z_3,z_4)$ above by removing that of $z_a$.
We take $a=4$ for the Coulomb branch expansion and $a=1$ for the Higgs branch expansion, the other choices being related by $x_1\leftrightarrow x_2$ and $x_3\leftrightarrow x_4$,
so that the charges $(0,0,1,-1)$ of the ADHM theory give $(\zeta_1,\zeta_2,\zeta_3)=(0,0,1)$ and $(0,1,-1)$, respectively.
For the dibaryon expansion with $a=4$ the charges $(-1,1,-1,1)$ of the ABJM theory give $(\zeta_1,\zeta_2,\zeta_3)=(-1,1,-1)$.
In the ADHM theory only the planes $z_3$ and $z_4$ are charged.
The giant gravitons of the Coulomb branch expansion, which are defined by a monopole operator charged under $U(1)_z$, contain one of them,
while those of the Higgs branch expansion, which are defined by the neutral adjoint scalar field, contain both.
Hence the M-theory circle of the ADHM theory acts on the two types of the giant gravitons as different circles of the 6d theory.

We describe the coefficients of (\ref{GG}) by the reductions of the 6d theory along the M-theory circles,
which give the 5d $\mathcal{N}=1^*$ theory on $S^1\times S^5/U(1)$, the world-volume of the D4-branes, in which the instantons carry the D0-brane charge \cite{Douglas:1995bn,Kim:2011mv}.
The 6d index does not depend on the circle, but its 5d description does, and we determine the latter from the charges $\zeta_k$ by the following rules,
in which the torus is generated by the rotations of the three planes of $\mathbb{C}^3$.
\begin{itemize}
\item The coordinates with $\zeta_k=0$ span the locus on $S^5$ where the circle shrinks, i.e.~where the D4-branes meet the D6-brane.
\item Over each fixed point of the torus on $S^5/U(1)$ lies the circle on which only the $k$-th coordinate is non-zero, with $\zeta_k=\pm1$.
At this fixed point the D0-branes are instantons for $\zeta_k=1$ and anti-instantons for $\zeta_k=-1$, counted by $p_k$,
and the $\Omega$-deformation parameters are the weights of the two local coordinates invariant under the circle.
\item The Coulomb branch parameters are integrated over unless the D6-brane is a boundary, whose Nahm pole freezes them (section \ref{sec_A}),
and the fluxes through the 2-cycles of $S^5/U(1)$ are summed over.
\end{itemize}
The three quotients are seen explicitly as follows.
\begin{enumerate}
\item For the Coulomb branch expansion $S^5$ is $|z_1|^2+|z_2|^2+|z_3|^2=1$, and the circle rotates only $z_3$.
The orbits are labeled by $(z_1,z_2)$ with $|z_1|^2+|z_2|^2\le1$, which fix $|z_3|$, so that $S^5/U(1)$ is the ball $B^4$.
The circle shrinks on its boundary $S^3$ at $z_3=0$, along which the D4-branes end on the D6-brane.
The torus rotating $z_1$ and $z_2$ has the single fixed point $z_1=z_2=0$ at the center, over which lies the circle $|z_3|=1$ with $\zeta_3=1$.
\item For the Higgs branch expansion $S^5$ is $|z_2|^2+|z_3|^2+|z_4|^2=1$, and the circle rotates $z_3$ and $z_4$ with the charges $1$ and $-1$.
The invariants $\vec{y}=(|z_3|^2-|z_4|^2,\,2z_3z_4)\in\mathbb{R}\times\mathbb{C}=\mathbb{R}^3$ have the length $|\vec{y}|=|z_3|^2+|z_4|^2$,
so that the orbits are labeled by $(z_2,\vec{y})$ with $|z_2|^2+|\vec{y}|=1$, and $S^5/U(1)$ is $S^4$.
The circle shrinks at $\vec{y}=0$, i.e.~on the circle $|z_2|=1$ inside $S^4$, along which the D4-branes cross the D6-brane.
The torus has the two fixed points $z_2=0$ and $\vec{y}=(\pm1,0)$ at the poles,
over which lie the circles $|z_3|=1$ with $\zeta_2=1$ and $|z_4|=1$ with $\zeta_3=-1$.
\item For the dibaryon expansion $S^5$ is $|z_1|^2+|z_2|^2+|z_3|^2=1$, and the circle rotates all the three coordinates with the charges $(-1,1,-1)$.
It acts freely, so that there is no D6-brane, and $S^5/U(1)$ is $\mathbb{CP}^2$ with the homogeneous coordinates $[\bar{z}_1:z_2:\bar{z}_3]$, as for the Hopf fibration.
The torus has the three fixed points at which only one of $z_1$, $z_2$ and $z_3$ is non-zero,
over which lie the circles with $\zeta_1=-1$, $\zeta_2=1$ and $\zeta_3=-1$.
\end{enumerate}
Table \ref{tab_three} summarizes the three cases, which we discuss in sections \ref{sec_A}, \ref{sec_B} and \ref{sec_C}.
\begin{table}[htbp]
\centering
\footnotesize
\renewcommand{\arraystretch}{1.3}
\setlength{\tabcolsep}{3.5pt}
\begin{tabular}{>{\raggedright\arraybackslash}p{1.8cm}>{\raggedright\arraybackslash}p{2.9cm}lc>{\raggedright\arraybackslash}p{3.1cm}cl}
\hline
expansion & giant gravitons & charges & $S^5/U(1)$ & D6-brane & fixed points & section \\ \hline
Coulomb branch (ADHM) & $z_4=0$, monopole operator & $(0,0,1)$ & $B^4$ & D4 ending on it along $S^3$, Nahm pole & $1$ & \ref{sec_A} \\
Higgs branch (ADHM) & $z_1=0$, $\det$ of an adjoint scalar & $(0,1,-1)$ & $S^4$ & D4 crossing it along a circle, chiral fermions & $2$ & \ref{sec_B} \\
dibaryon (ABJM) & $z_4=0$, $\det$ of a bifundamental scalar & $(-1,1,-1)$ & $\mathbb{CP}^2$ & none & $3$ & \ref{sec_C} \\ \hline
\end{tabular}
\caption{The three types of the giant graviton expansions. The charges are those of $(z_1,z_2,z_3)$ for the Coulomb branch and dibaryon expansions and of $(z_2,z_3,z_4)$ for the Higgs branch expansion under the M-theory circle.}
\label{tab_three}
\end{table}

For $m=1$ the rules can be read off from the single-particle index $i_1$ of the free tensor multiplet in (\ref{i1_def}).
Let
\begin{align}
\label{f_letters}
f(q_1,q_2;\kappa)&=\frac{\kappa^{-1}+\kappa q_1q_2-q_1-q_2}{(1-q_1)(1-q_2)}
\end{align}
be the letters of the 5d $U(1)$ theory at a fixed point, so that $Z_1=\PE[\frac{\fq}{1-\fq}f]$ by the formula (\ref{Nek_U1}).
Then the single-particle index $i_1$ of the free tensor multiplet decomposes in three ways,
\begin{align}
i_1&=\frac{u_2-p_1p_2}{(1-p_1)(1-p_2)}+\frac{p_3}{1-p_3}\,f\Bigl(p_1,p_2;\frac{u_2}{p_1p_2}\Bigr)
\label{i1_A}\\
&=f\Bigl(p_1,p_2p_3;\frac{1}{u_1}\Bigr)\Bigl(1+\frac{p_2}{1-p_2}+\frac{p_3}{1-p_3}\Bigr)+\frac{p_1}{1-p_1}
\label{i1_split}\\
&=f\Bigl(p_1p_2,p_2p_3;\frac{1}{u_1p_2}\Bigr)\Bigl(1+\frac{p_2}{1-p_2}\Bigr)
+\frac{p_1}{1-p_1}\,f\Bigl(p_1p_2,\frac{p_3}{p_1};\frac{p_1}{u_1}\Bigr)
\nonumber\\
&\quad+\frac{p_3}{1-p_3}\,f\Bigl(\frac{p_1}{p_3},p_2p_3;\frac{p_3}{u_1}\Bigr),
\label{i1_C}
\end{align}
where the charges are $(0,0,1)$, $(0,1,-1)$ and $(-1,1,-1)$ in (\ref{i1_A}), (\ref{i1_split}) and (\ref{i1_C}), respectively.
In each decomposition the terms with the factors $\frac{p_k}{1-p_k}$ for $\zeta_k=\pm1$ are the instantons and anti-instantons at the fixed points.
The remaining terms are the perturbative part and, in (\ref{i1_split}), the letters $\frac{p_1}{1-p_1}$ of a chiral boson, the neutral sector of a 2d chiral fermion, on the circle where the D4-branes cross the D6-brane.
In (\ref{i1_A}) the perturbative part $\frac{u_2-p_1p_2}{(1-p_1)(1-p_2)}$ is half of $f(p_1,p_2;\frac{u_2}{p_1p_2})-1$, whose other half is its image under the inversion of all the fugacities, as for a space with a boundary.
For $m\ge2$ we assume these rules, with which the D6-brane and the fluxes determine the rest of the formulas.

\subsection{Higgsed Nekrasov partition function}
\label{sec_A_formula}
\label{sec_A}
\label{sec_5dpicA}
In this subsection we reduce the 6d theory along the M-theory circle of the Coulomb branch expansion and propose the first formula.

\subsubsection{D4-branes ending on the D6-brane}
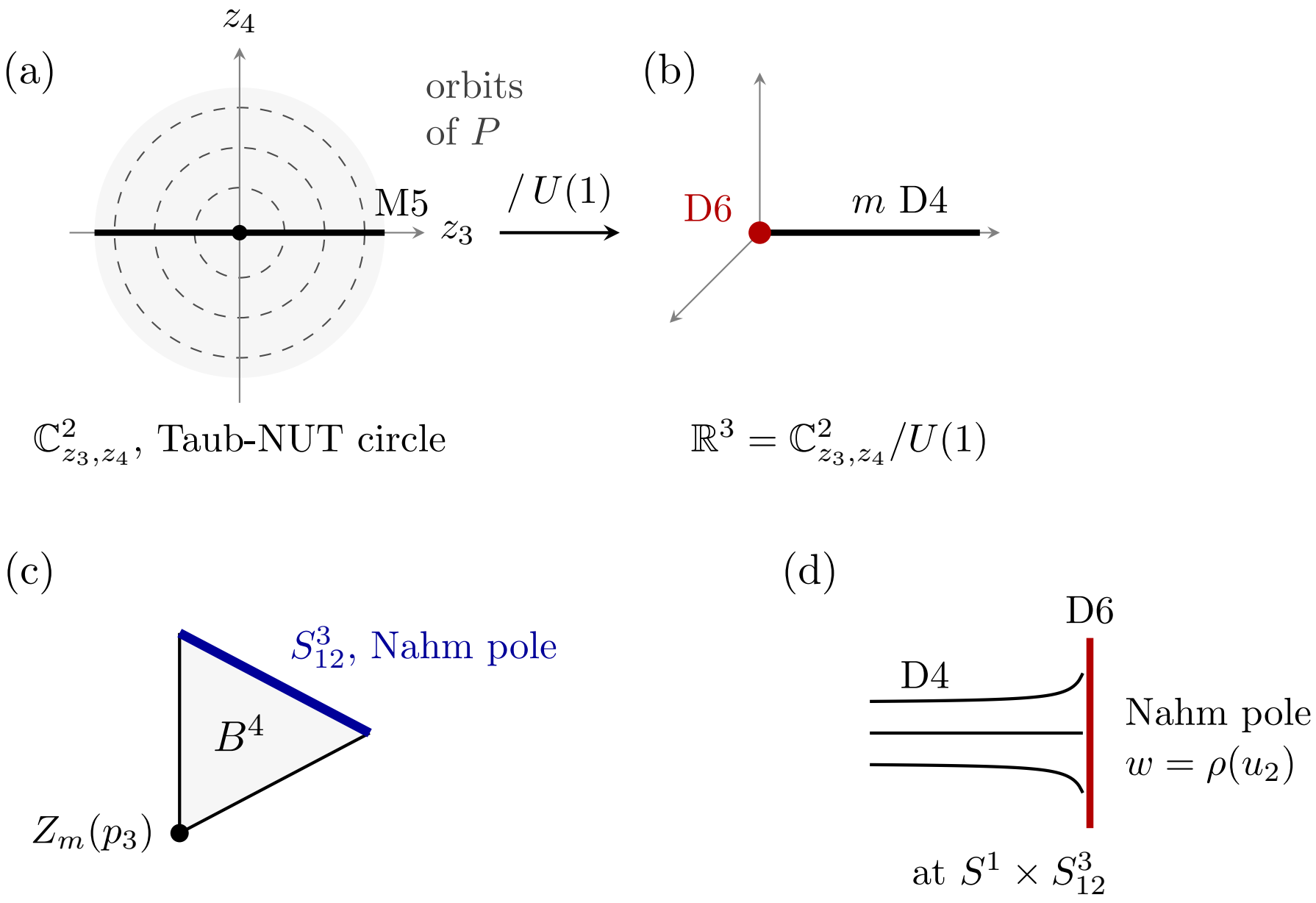
\begin{figure}[htbp]
\centering
\begin{tikzpicture}[scale=0.9,>=stealth]
\begin{scope}
\node at (-2.1,1.6) {(a)};
\fill[gray!7] (0,0) circle (1.45);
\foreach \r in {0.45,0.85,1.25} \draw[gray!60!black,dashed] (0,0) circle (\r);
\draw[->,gray] (-1.7,0) -- (1.85,0) node[right,black] {\small $z_3$};
\draw[->,gray] (0,-1.7) -- (0,1.85) node[above,black] {\small $z_4$};
\draw[line width=1.6pt] (-1.45,0) -- (1.45,0);
\node[above] at (1.62,0.02) {\small M5};
\fill (0,0) circle (2.2pt);
\node[gray!50!black,align=left] at (2.35,1.25) {\small orbits\\[-3pt]\small of $P$};
\node at (0,-2.1) {\small $\mathbb{C}^2_{z_3,z_4}$, Taub-NUT circle};
\end{scope}
\draw[->,thick] (2.6,0) -- (3.8,0);
\node[above] at (3.2,0.05) {\small $/\,U(1)$};
\begin{scope}[shift={(5.2,0)}]
\node at (-0.9,1.6) {(b)};
\draw[->,gray] (0,0) -- (2.4,0);
\draw[->,gray] (0,0) -- (0,1.6);
\draw[->,gray] (0,0) -- (-0.9,-0.9);
\draw[line width=1.6pt] (0,0) -- (2.2,0);
\node[above] at (1.4,0.05) {\small $m$ D4};
\fill[red!70!black] (0,0) circle (3.2pt);
\node[red!70!black,left] at (-0.12,0.25) {\small D6};
\node at (0.8,-2.1) {\small $\mathbb{R}^3=\mathbb{C}^2_{z_3,z_4}/U(1)$};
\end{scope}
\begin{scope}[shift={(-0.6,-5.0)}]
\node at (-1.5,1.6) {(c)};
\fill[gray!7] (0,1.0) -- (0,-1.0) -- (1.9,0) -- cycle;
\draw[thick] (0,1.0) -- (0,-1.0) -- (1.9,0);
\draw[line width=2.4pt,blue!60!black] (0,1.0) -- (1.9,0);
\fill (0,-1.0) circle (2.6pt);
\node[left] at (-0.1,-1.0) {\small $Z_m(p_3)$};
\node[above right,blue!60!black,align=left] at (0.95,0.5) {\small $S^3_{12}$, Nahm pole};
\node at (0.6,0) {$B^4$};
\end{scope}
\begin{scope}[shift={(6.3,-5.0)}]
\node at (-0.6,1.6) {(d)};
\foreach \c in {-1,0,1} {
  \draw[thick,domain=0:2.13,samples=60,smooth] plot (\x,{0.3*\c*(1+0.12/(2.25-\x))});
}
\draw[line width=1.8pt,red!70!black] (2.2,-0.95) -- (2.2,0.95);
\node[above] at (2.2,0.95) {\small D6};
\node[above] at (0.55,0.3) {\small D4};
\node[right,align=left] at (2.4,0.18) {\small Nahm pole};
\node[right,align=left] at (2.4,-0.32) {\small $w=\rho(u_2)$};
\node at (1.4,-1.4) {\small at $S^1\times S^3_{12}$};
\end{scope}
\end{tikzpicture}
\caption{The reduction along the circle of $P$.
(a) The orbits of $P$ on $\mathbb{C}^2_{z_3,z_4}$ and the M5-branes along the plane $z_3$.
(b) The D6-brane and the $m$ D4-branes ending on it in $\mathbb{R}^3=\mathbb{C}^2_{z_3,z_4}/U(1)$.
(c) The base of the torus fibration of $B^4$, whose vertex at the center of $B^4$ carries the Nekrasov partition function and whose thick edge is the boundary $S^3_{12}$.
(d) The D4-branes ending on the D6-brane along $S^1\times S^3_{12}$ with the Nahm pole.}
\label{fig_circle}
\end{figure}

In the Coulomb branch expansion the giant gravitons wrap $z_4=0$, so that $S^5\subset\mathbb{C}^3_{z_1,z_2,z_3}$, and the expansion parameters are $(p_1,p_2,p_3)=(x_1,x_2,x_3)$.
By the identification (\ref{var_M5}) the weight in the definition (\ref{DEF_6d}) is $x_4^{-R_{12}}q^{R_{34}}x_1^{J_{12}}x_2^{J_{34}}x_3^{J_{56}}$,
in which $J_{12}$, $J_{34}$ and $J_{56}$ rotate the planes $z_1$, $z_2$ and $z_3$, $R_{12}$ rotates the normal plane $z_4$ in the opposite direction,
and $R_{34}$ rotates a plane of the three spatial directions of $AdS_4$.
Since $x_3$ and $x_4$ contain the fugacity $z$ of $U(1)_z$ as $z^{-1}$ and $z$, the M-theory circle is generated by
\begin{align}
\label{P_5d}
P&=J_{56}+R_{12},
\end{align}
which commutes with the supercharge, whose charges satisfy $J_{12}=J_{34}=J_{56}=-R_{12}=-R_{34}$.
With the parameters
\begin{align}
\label{par_5d}
\fq&=p_3,&q_1&=p_1,&q_2&=p_2,&\kappa&=\frac{u_2}{p_1p_2}
\end{align}
the weight becomes
\begin{align}
\label{weight_5d}
u_1^{R_{12}}u_2^{R_{34}}p_1^{J_{12}}p_2^{J_{34}}p_3^{J_{56}}
&=\fq^{P}\,q_1^{J_{12}+R_{34}}q_2^{J_{34}+R_{34}}\,\kappa^{R_{34}-R_{12}},
\end{align}
where we used $u_1u_2=p_1p_2p_3$.
Thus $\fq$ counts $P$, i.e.~the instanton number, $q_1$ and $q_2$ count the rotations of the planes $z_1$ and $z_2$ combined with $R_{34}$, and $u_2=\kappa q_1q_2$ is the weight of $R_{34}$.
The circle shrinks on $S^3_{12}=S^5\cap\{z_3=0\}$, and the quotient is the ball $B^4=\{|z_1|^2+|z_2|^2\le1\}$,
a round hemisphere as in \cite{Gaiotto:2015una}, whose boundary is however the locus where the circle shrinks.
In flat space the circle rotates $\mathbb{C}^2_{z_3,z_4}$ with the weights $(1,-1)$, its fixed locus $z_3=z_4=0$ becomes the D6-brane in the Type IIA description, and the M5-branes contain only the cigar $z_3$ of the Taub-NUT space.
Hence they become $m$ D4-branes on $S^1\times B^4$ ending on the D6-brane along $S^1\times S^3_{12}$ \cite{Witten:2011zz},
and the instanton number is the rotation of the cigar around its tip \cite{Mikhaylov:2014aoa,Aganagic:2011sg} (Figure \ref{fig_circle}).

\subsubsection{Nahm pole half-index}
The D4-branes ending on the D6-brane obey the Nahm pole boundary condition \cite{Diaconescu:1996rk,Gaiotto:2008sa,Witten:2011zz},
under which the three scalar fields along the D6-brane have a pole at the boundary given by an embedding of $\mathfrak{su}(2)$ into $\mathfrak{u}(m)$.
Hence we identify the M5-brane index with the Nahm pole half-index, i.e.~the index of the 5d theory on $S^1\times B^4$ with this boundary condition.
For the 4d $\mathcal{N}=4$ $U(m)$ super Yang-Mills theory the Nahm pole half-index was proposed in \cite{Gaiotto:2019jvo}
(see also \cite{Hatsuda:2024lcc,Hatsuda:2025yzp} for the orthogonal and symplectic gauge groups and the 't Hooft lines, and \cite{Hatsuda:2026ysv,Okazaki:2026epb} for the quarter-indices and the 3d $\mathcal{N}=4$ gauge theories).
It is obtained from the Dirichlet half-index by Higgsing its boundary $U(m)$ symmetry with the nilpotent vacuum expectation value of a scalar field.
In the fugacities $q$ and $t$ of the 4d index of \cite{Gaiotto:2019jvo}, which are not those of (\ref{DEF_ind}), the Higgsing sets the boundary fugacities to $s_a/s_{a+1}=q^{\frac12}t^2$, at which the components of the scalar field with the vacuum expectation value are neutral,
and after removing free hypermultiplets it gives
\begin{align}
\label{Nahm_GO}
\prod_{k=1}^m\frac{(q^{\frac{k+1}{2}}t^{2(k-1)};q)_{\infty}}{(q^{\frac{k}{2}}t^{2k};q)_{\infty}}
&=\prod_{k=1}^m\frac{(q\,v^{k-1};q)_{\infty}}{(v^k;q)_{\infty}},&
v&=q^{\frac12}t^2.
\end{align}
For the 5d theory the Dirichlet half-index on $S^1\times B^4$ is, as for the 5d $\mathcal{N}=1$ gauge theories in \cite{Gaiotto:2015una},
the product of the perturbative part and of the instanton partition function at the center of $B^4$, whose Coulomb branch parameters are the fugacities of the boundary $U(m)$ symmetry.
The pole is in the three scalar fields along the D6-brane, which are rotated by $R_{34}$, so that the Higgsing sets $w_a/w_{a+1}=u_2$,
i.e.~$w=\rho(u_2)$ for the principal embedding $\rho$ of $\mathfrak{su}(2)$, or $w_a=u_2^{\frac{m+1-2a}{2}}$.
At this point the letters of the perturbative part, which consists of the Haar measure and of $\PE[f\sum_{a,b}w_a/w_b]$ with $f$ in (\ref{f_letters}), become
\begin{align}
\label{pert_half}
f\sum_{a,b=1}^m\frac{w_a}{w_b}-\sum_{a\neq b}\frac{w_a}{w_b}&=m+A+A^*,&
A&=\frac{(u_2-p_1p_2)(1-u_2^m)}{(1-u_2)(1-p_1)(1-p_2)},
\end{align}
where $A^*$ is $A$ with all the fugacities inverted, and the half-index keeps $\PE[A]$ and drops $m+A^*$, as (\ref{i1_A}) does for $m=1$.
The states with $P=0$, i.e.~the limit $p_3\rightarrow0$ with $u_2$ fixed, have the index (\ref{M5_p3zero}) with $u_1$ and $u_2$ exchanged, which is $\PE[A]$ and follows from the symmetric product limit (section \ref{sec_M5}) by the symmetry under $u_1\leftrightarrow u_2$.
We are thus led to propose
\begin{align}
\label{A}
&\cI^{m\,\mathrm{M5}}(u_1,u_2;p_1,p_2,p_3)
=\prod_{k=1}^m\frac{(p_1p_2u_2^{k-1};p_1,p_2)_{\infty}}{(u_2^k;p_1,p_2)_{\infty}}
\nonumber\\
&\times Z_m\Bigl(\fq=p_3;\,q_1=p_1,q_2=p_2;\,\kappa=\frac{u_2}{p_1p_2};\,w_a=u_2^{\frac{m+1-2a}{2}}\Bigr),
\end{align}
where $u_1u_2=p_1p_2p_3$, $Z_m$ is the Nekrasov partition function (\ref{Nek}) of the 5d $\mathcal{N}=1^*$ $U(m)$ gauge theory, and the prefactor is
\begin{align}
\label{A_pref_PE}
\prod_{k=1}^m\frac{(p_1p_2u_2^{k-1};p_1,p_2)_{\infty}}{(u_2^k;p_1,p_2)_{\infty}}&=\PE[A].
\end{align}
We call (\ref{A}) the \textit{Higgsed Nekrasov partition function}.
Its prefactor is (\ref{Nahm_GO}) with $v$ replaced by $u_2$, with $q$ in the arguments replaced by $p_1p_2$ and with the $q$-shifted factorials $(\,\cdot\,;q)_{\infty}$ replaced by the double ones $(\,\cdot\,;p_1,p_2)_{\infty}$ for the two rotations $p_1$ and $p_2$ of $B^4$.
The new ingredient in 5d is the sum over the instantons at the center of $B^4$,
which at the Higgsed Coulomb branch parameters truncates to the plane partitions of height at most $m$ (section \ref{sec_crystal}).

For $m=1$ the formula (\ref{A}) is $\PE[i_1]$ by the decomposition (\ref{i1_A}).
For $u_2=p_1$ the instanton sum is trivial and (\ref{A}) is the vacuum character of $\mathcal{W}_{\mathfrak{gl}(m)}$ (section \ref{sec_crystal}),
in agreement with the realization of the Toda theory by the edge modes at the Nahm pole \cite{Cordova:2016cmu}.
With the formula (\ref{A}) the expansion (\ref{GG}) with $a=4$ reproduces the full indices of the M2-branes in all our evaluations (appendix \ref{app_fwd}).

\subsection{Plane partitions and the Donaldson-Thomas weights}
\label{sec_crystal}
In this subsection we rewrite the formula (\ref{A}) as a sum over the plane partitions and discuss the symmetries and the limits of (\ref{A}).

\subsubsection{Sum over plane partitions}
The Coulomb branch parameters in (\ref{A}) are specialized along the principal embedding, $w_a/w_{a+1}=u_2=\kappa q_1q_2$.
At this point the factor $N_{\lambda_{a+1}\lambda_a}(\kappa w_{a+1}/w_a)=N_{\lambda_{a+1}\lambda_a}((q_1q_2)^{-1})$ in (\ref{Nek}) vanishes unless $\lambda_{a+1}\subseteq\lambda_a$.
Indeed, its factor for the last box $(i,j)$ of the $i$-th row of $\lambda_{a+1}$ vanishes if the $j$-th column of $\lambda_a$ has $i-1$ boxes,
which is the case for the smallest $i$ with $\lambda_{a+1,i}>\lambda_{a,i}$.
Therefore only the chains
\begin{align}
\lambda_1\supseteq\lambda_2\supseteq\cdots\supseteq\lambda_m
\end{align}
contribute.
We stack the Young diagrams $\lambda_1,\cdots,\lambda_m$ as the layers of boxes at the heights $0,\cdots,m-1$,
and label the boxes by $(i,j,k)\in\mathbb{Z}_{\ge0}^3$, where $(i+1,j+1)$ is the box of $\lambda_{k+1}$ in the $(i+1)$-th row and the $(j+1)$-th column.
Since $\lambda_{a+1}\subseteq\lambda_a$, each box of the $(a+1)$-th layer lies on a box of the $a$-th layer,
and since each $\lambda_a$ is a Young diagram, the set $\pi$ of the boxes contains with each box $(i,j,k)$ all the boxes $(i',j',k')$ with $i'\le i$, $j'\le j$ and $k'\le k$.
Such a pile of boxes in the corner of $\mathbb{Z}_{\ge0}^3$ is a plane partition $\pi$ with $|\pi|=\sum_a|\lambda_a|$ boxes, whose $a$-th layer is $\lambda_a$.
The heights $\pi_{ij}$, i.e.~the numbers of the boxes $(i,j,k)$ with fixed $(i,j)$, do not increase along the rows and the columns,
and we also draw $\pi$ as the Young diagram of its floor $\lambda_1$ with the heights written in its cells.
The height of $\pi$ is the largest of them, $\mathrm{ht}(\pi)=\pi_{00}$, which is the number of the non-empty layers, so that the chains are the plane partitions of height at most $m$.
For example, the chain of $\lambda_1=(3,2,1)$, $\lambda_2=(2,2)$ and $\lambda_3=(1)$ is the plane partition with $11$ boxes and the height $3$,
\begin{align}
\yng(3,2,1)\supseteq\yng(2,2)\supseteq\yng(1)\qquad\longrightarrow\qquad\young(321,22,1).
\nonumber
\end{align}
Since $\fq/\kappa^m=u_1\kappa^{1-m}$, each box has the weight $u_1$ times $\kappa^{1-m}$, which combines with the Nekrasov factors, and we find
\begin{align}
\label{Z_chain}
&Z_m\Bigl(\fq=p_3;\,q_1=p_1,q_2=p_2;\,\kappa=\frac{u_2}{p_1p_2};\,w_a=u_2^{\frac{m+1-2a}{2}}\Bigr)
\nonumber\\
&=\sum_{\pi:\ \mathrm{ht}(\pi)\le m}u_1^{|\pi|}\,W_{\pi}(p_1,p_2,u_2^{-1})\prod_{(i,j,k)\in\pi}\frac{1-p_1^ip_2^ju_2^{m-k}}{1-p_1^{i+1}p_2^{j+1}u_2^{m-k-1}},
\end{align}
where $W_{\pi}$ is the function of three variables
\begin{align}
\label{W_def}
W_{\pi}(t_1,t_2,t_3)&=(-1)^{\mathrm{ht}(\pi)}(t_1t_2t_3)^{-|\pi|}
\nonumber\\
&\times\PE\Bigl[(1-t_1t_2t_3)V_{\pi}-\Bigl(1-\frac{1}{t_1t_2t_3}\Bigr)(1-t_1)(1-t_2)V_{\pi}V_{\pi}^*\Bigr],
\end{align}
where $V_{\pi}$ is the character of the plane partition,
\begin{align}
\label{V_def}
V_{\pi}(t_1,t_2,t_3)&=\sum_{(i,j,k)\in\pi}t_1^it_2^jt_3^k,
\end{align}
as $V_{\lambda}$ in (\ref{E_char}) for the partitions, and $V_{\pi}^*$ is defined as in (\ref{E_char}).
At $(t_1,t_2,t_3)=(p_1,p_2,u_2^{-1})$ we have $t_1t_2t_3=p_1p_2/u_2=\kappa^{-1}$.
The weight $W_{\pi}$ does not depend on $m$.
It is the weight of the fixed point $\pi$ in the K-theoretic Donaldson-Thomas (DT) theory of $\mathbb{C}^3$ with the equivariant parameters $t_i$ \cite{Nekrasov:2014nea,Okounkov:2015spn},
whose standard form is
\begin{align}
\label{W_ahat}
W_{\pi}(t_1,t_2,t_3)&=\bigl(-(t_1t_2t_3)^{-\frac12}\bigr)^{|\pi|}\,\widehat{a}(T^{\mathrm{vir}}_{\pi}),
\\
\label{Tvir}
T^{\mathrm{vir}}_{\pi}&=V_{\pi}-\frac{V_{\pi}^*}{t_1t_2t_3}+\frac{(1-t_1)(1-t_2)(1-t_3)}{t_1t_2t_3}V_{\pi}V_{\pi}^*,
\end{align}
where $\widehat{a}(X)=\prod_w(w^{\frac12}-w^{-\frac12})^{-n_w}$
and $T^{\mathrm{vir}}_{\pi}$ is the character of the virtual tangent space of the Hilbert scheme of points on $\mathbb{C}^3$ at $\pi$ \cite{Maulik:2003rzb,Maulik:2004txy,Okounkov:2015spn}.
In particular $W_{\pi}$ is invariant under a permutation of $t_1$, $t_2$ and $t_3$ combined with the same permutation of the three coordinates of the boxes of $\pi$.

We derive (\ref{Z_chain}) as follows.
We write the Nekrasov factors in the form (\ref{Nek_char}) and let $T=t_1t_2t_3$.
At $(t_1,t_2,t_3)=(p_1,p_2,u_2^{-1})$ we have $(q_1,q_2)=(t_1,t_2)$, $\kappa=T^{-1}$, $u_2^{b-a}=t_3^{a-b}$ and $V_{\pi}=\sum_{a=1}^mt_3^{a-1}V_{\lambda_a}$,
so that the summand of (\ref{Nek}) for the chain becomes $u_1^{|\pi|}$ times
\begin{align}
\kappa^{(1-m)|\pi|}\prod_{a,b=1}^m\frac{N_{\lambda_a\lambda_b}(\kappa u_2^{b-a})}{N_{\lambda_a\lambda_b}(u_2^{b-a})}
&=T^{(m-1)|\pi|}\,\PE\bigl[(1-T)(1-t_3^{-m})V_{\pi}+Y-Y^*
\nonumber\\
&\qquad-(1-T^{-1})(1-t_1)(1-t_2)V_{\pi}V_{\pi}^*\bigr],
\end{align}
with $Y=-(1-T)V_{\pi}\sum_{c=0}^{m-1}t_3^{-c}$.
The character $Y=\sum_yn_yy$ has the rank zero, the constant term $-\mathrm{ht}(\pi)$ and $\prod_yy^{n_y}=T^{m|\pi|}$.
Since $\PE[n(y-y^{-1})]=(-y^{-1})^n$ for $y\neq1$, we find $\PE[Y-Y^*]=(-1)^{\mathrm{ht}(\pi)}T^{-m|\pi|}$,
and $\PE[-t_3^{-m}(1-T)V_{\pi}]$ is the product over the boxes in (\ref{Z_chain}).
For $\mathrm{ht}(\pi)\le m$ the other terms have no constant term in total,
since the constant terms of $(1-T)V_{\pi}$, $(1-t_1)(1-t_2)V_{\pi}V_{\pi}^*$ and $T^{-1}(1-t_1)(1-t_2)V_{\pi}V_{\pi}^*$ are $1$, $\mathrm{ht}(\pi)$ and $\mathrm{ht}(\pi)-1$, which cancel in the exponent,
and $\pi$ does not contain the box $(0,0,m)$.
The same counting shows that for generic $t_i$ the summand of each chain is finite and non-zero.
Similarly the exponent in (\ref{W_def}) is $T^{\mathrm{vir}}_{\pi}-G+G^*$ with $G=TV_{\pi}+(1-t_1)(1-t_2)V_{\pi}V_{\pi}^*$,
which has the rank $|\pi|$, the constant term $\mathrm{ht}(\pi)$ and the product of the monomials $T^{|\pi|}\prod_{(i,j,k)\in\pi}t_1^it_2^jt_3^k$.
Since $\widehat{a}(X)=\det(X)^{\frac12}\PE[X]$ for a character $X$ of rank zero, where $\det(X)$ is the product of its monomials,
and $\det(T^{\mathrm{vir}}_{\pi})=T^{|\pi|}\prod_{(i,j,k)\in\pi}(t_1^it_2^jt_3^k)^2$, we obtain (\ref{W_ahat}).

The dependence on $m$ is in the product over the boxes in (\ref{Z_chain}).
A plane partition of height larger than $m$ contains the box $(0,0,m)$, whose factor vanishes, while $W_{\pi}$ and the other factors are finite.
Hence we can extend the sum to all the plane partitions, and (\ref{A}) becomes
\begin{align}
\label{A_DT}
&\cI^{m\,\mathrm{M5}}
=\PE\left[\frac{(u_2-p_1p_2)(1-u_2^m)}{(1-u_2)(1-p_1)(1-p_2)}\right]
\nonumber\\
&\times\sum_{\pi}u_1^{|\pi|}\,W_{\pi}(p_1,p_2,u_2^{-1})\prod_{(i,j,k)\in\pi}\frac{1-p_1^ip_2^ju_2^{m-k}}{1-p_1^{i+1}p_2^{j+1}u_2^{m-k-1}}.
\end{align}
We call (\ref{A_DT}) the \textit{plane partition form} of (\ref{A}).
In this form $m$ enters only through $u_2^m$, and the sums for different $m$ are the sums of different functions over the plane partitions with the same weights.

For example, the plane partition $\young(1)$ with the single box $(0,0,0)$ has $V_{\tiny\young(1)}=1$, and (\ref{W_def}) gives
\begin{align}
\label{W_box}
W_{\tiny\young(1)}(t_1,t_2,t_3)&=-\frac{(1-t_1t_2)(1-t_1t_3)(1-t_2t_3)}{t_1t_2t_3\,(1-t_1)(1-t_2)(1-t_3)}.
\end{align}
For $m=1$ the factor of the box $(0,0,1)$ vanishes, so that only the Young diagrams on the floor contribute to (\ref{A_DT}), and the prefactor is $\PE\bigl[\frac{u_2-p_1p_2}{(1-p_1)(1-p_2)}\bigr]$.
The term of $\young(1)$ is then
\begin{align}
u_1W_{\tiny\young(1)}(p_1,p_2,u_2^{-1})\,\frac{1-u_2}{1-p_1p_2}&=\frac{u_1(u_2-p_1)(u_2-p_2)}{p_1p_2(1-p_1)(1-p_2)}.
\nonumber
\end{align}
The exponent of the prefactor and this term are the terms of the zeroth and the first orders in $u_1$ of the single-particle index $i_1$ in (\ref{i1_def}) at fixed $u_2$, $p_1$ and $p_2$, where $p_3=u_1u_2/(p_1p_2)$,
in accordance with $\cI^{1\,\mathrm{M5}}=\PE[i_1]$.

\subsubsection{Symmetries and limits}
\label{sec_crystal_lim}
The index (\ref{DEF_6d}) is invariant under the permutations of $p_1$, $p_2$, $p_3$ and under $u_1\leftrightarrow u_2$, the Weyl groups of the $SU(3)$ rotations and of the $SU(2)$ R-symmetry which commute with the supercharge.
The formula (\ref{A}) is manifestly symmetric only under $p_1\leftrightarrow p_2$, and its symmetry under the other permutations and under $u_1\leftrightarrow u_2$, which holds in all our evaluations (appendix \ref{app_KKKL}), is a test of the formula.
Several statements in section \ref{sec_inverse} rely on this symmetry of (\ref{A}), which we have not proven.
They are the reduction of the M2-brane giant graviton expansion to its part divisible by $p_1p_2p_3$, the form of this expansion with $u_1$ and $u_2$ exchanged and the identification of the residues of the grand canonical index with the M5-brane indices.
At special fugacities the value of (\ref{A}) is the limit of its terms in (\ref{Z_chain}) from generic $(p_1,p_2,u_2)$, i.e.~$w$ is specialized first.
For $u_2=p_1$ we have $\kappa=1/p_2$ in (\ref{A}), for which the instanton sum at generic $w$ is trivial,
since $N_{\lambda\lambda}(1/q_2)=0$ for $\lambda\neq\emptyset$ by the factor of a box $s$ with $a_{\lambda}(s)=\ell_{\lambda}(s)=0$.
At the Higgsed $w$ some denominators of the chains vanish as well, and the instanton sum is still trivial.
Indeed at $t=(p_1,p_2,u_2^{-1})$ we have $t_1t_3=p_1/u_2=1$, on which $W_{\pi}(t)=0$ for $\pi\neq\emptyset$,\footnote{To see this, we apply (\ref{Z_chain}) with the layers of $\pi$ along the second axis, i.e.~with $(q_1,q_2)=(t_1,t_3)$, $\kappa=T^{-1}$ and $w_a/w_b=t_2^{a-b}$, for $m\ge h+2$, where $h$ is the number of the non-empty layers.
On $t_1t_3=1$ we have $q_1q_2=1$, no Nekrasov factor in the denominator vanishes and the product over the boxes is finite and non-zero,
while the numerator contains $N_{\emptyset\lambda_h}(1)$, whose factor for the last box of the first row of the top layer $\lambda_h$ vanishes.
By the covariance of $W_{\pi}$ under the permutations the same holds on $t_it_j=1$ for all $i\neq j$.}
and the product over the boxes in (\ref{Z_chain}) is finite and non-zero there.
Each factor of the prefactor becomes $(p_1^kp_2;p_1,p_2)_{\infty}/(p_1^k;p_1,p_2)_{\infty}=1/(p_1^k;p_1)_{\infty}$, so that
\begin{align}
\cI^{m\,\mathrm{M5}}\Bigr|_{u_2=p_1}&=\prod_{k=1}^m\frac{1}{(p_1^k;p_1)_{\infty}}=\PE\left[\frac{p_1+p_1^2+\cdots+p_1^m}{1-p_1}\right].
\end{align}
This is the vacuum character of $\mathcal{W}_{\mathfrak{gl}(m)}$ in section \ref{sec_limits},
in agreement with the chiral algebra of the 6d $(2,0)$ theory \cite{Beem:2014kka}.
The same character arises from the formula (\ref{A}) in a different way for $u_1=p_3$, the unrefined index (\ref{unrefined}), which is related to $u_2=p_1$ by $u_1\leftrightarrow u_2$ and a permutation of $p_i$ (section \ref{sec_limits}).
In this case $u_2=p_1p_2$ and $\kappa=1$, while the limit $\kappa\rightarrow1$ at generic $w$ gives $(p_3;p_3)_{\infty}^{-m}$ instead.
At $\kappa=1$ the numerator and the denominator of each summand of (\ref{Nek}) coincide, and for the chains they do not vanish, so that each chain contributes $p_3^{|\pi|}$.
Hence the prefactor, all the weights $W_{\pi}$ and all the products over the boxes in (\ref{Z_chain}) are equal to $1$, and
\begin{align}
\label{MacMahon_limit}
\cI^{m\,\mathrm{M5}}\Bigr|_{u_1=p_3}&=\sum_{\pi:\ \mathrm{ht}(\pi)\le m}p_3^{|\pi|}=\prod_{k=1}^m\frac{1}{(p_3^k;p_3)_{\infty}}
\end{align}
by MacMahon's formula for the plane partitions of bounded height.
For $m\rightarrow\infty$ with $|u_2|<1$ the product over the boxes in (\ref{A_DT}) goes to $1$ for each $\pi$,
and the sum becomes $Z_{\mathrm{DT}}(u_1;p_1,p_2,u_2^{-1})$, where
\begin{align}
\label{Z_DT}
Z_{\mathrm{DT}}(q;t)&=\sum_{\pi}q^{|\pi|}W_{\pi}(t_1,t_2,t_3)=\PE[F_1(q;t)],
\\
\label{F1_def}
F_1(q;t)&=-\frac{q(1-t_1t_2)(1-t_1t_3)(1-t_2t_3)}{(1-q)(t_1t_2t_3-q)(1-t_1)(1-t_2)(1-t_3)},
\end{align}
is the partition function of the K-theoretic DT theory of $\mathbb{C}^3$ with the equivariant parameters $t=(t_1,t_2,t_3)$ and the box-counting parameter $q$,
and $F_1$ is its single-particle index.
The second equality with (\ref{F1_def}) is Nekrasov's formula, which was conjectured in \cite{Nekrasov:2004vv} and proved in \cite{Okounkov:2015spn}.
At $(q;t)=(u_1;p_1,p_2,u_2^{-1})$ we have $F_1=u_1W_{\tiny\young(1)}(p_1,p_2,u_2^{-1})/((1-u_1)(1-p_3))$, where
\begin{align}
W_{\tiny\young(1)}(p_1,p_2,u_2^{-1})&=\frac{(1-p_1p_2)(1-u_2/p_1)(1-u_2/p_2)}{(1-p_1)(1-p_2)(1-u_2)}
\end{align}
is the weight (\ref{W_box}) at $t=(p_1,p_2,u_2^{-1})$.
Together with the prefactor of (\ref{A_DT}) this gives $\cI^{\infty\,\mathrm{M5}}=\PE[i^{AdS_7\times S^4}]$ exactly, since
\begin{align}
i^{AdS_7\times S^4}&=\frac{u_2-p_1p_2}{(1-u_2)(1-p_1)(1-p_2)}+\frac{u_1W_{\tiny\young(1)}(p_1,p_2,u_2^{-1})}{(1-u_1)(1-p_3)}.
\end{align}
The single-particle index (\ref{F1_def}) is also written as
\begin{align}
\label{F1_sym}
F_1(q;t)&=\frac{[t_1t_2][t_1t_3][t_2t_3]}{[t_1][t_2][t_3][t_4][t_5]},&
t_4&=\frac{q}{t_1t_2t_3},&
t_5&=\frac{1}{q},
\end{align}
where $[t]=t^{\frac12}-t^{-\frac12}$.
The five parameters satisfy $\prod_{i=1}^5t_i=1$, and at $(q;t)=(u_1;p_1,p_2,u_2^{-1})$ we have $(t_4,t_5)=(p_3,u_1^{-1})$.
In this form the DT partition function is identified with the index of M-theory in \cite{Nekrasov:2014nea}.
The finite $m$ corrections come from the factor $1-u_2^m$ in the prefactor and from the product over the boxes in (\ref{A_DT}).
The index $\PE[\sum_{k=1}^mi_k]$ of the free gas of the single-particle states (\ref{ik}) with $k\le m$ was conjectured in \cite{Raghavendran:2022hnl} as the M5-brane index, and in all our evaluations it differs from (\ref{A}) for $m\ge2$ by terms divisible by $p_1p_2p_3$ (appendix \ref{app_KKKL}).

\subsection{5d Coulomb branch integral}
\label{sec_B_formula}
\label{sec_B}
\label{sec_5dpicB}
In this subsection we reduce the 6d theory along the M-theory circle of the Higgs branch expansion and propose the second formula.

\subsubsection{D4-branes intersecting the D6-brane}
\begin{figure}[htbp]
\centering
\begin{tikzpicture}[scale=0.9,>=stealth]
\begin{scope}
\node at (-2.1,1.6) {(a)};
\fill[gray!30] (0,0) circle (1.45);
\foreach \r in {0.45,0.85,1.25} \draw[gray!60!black,dashed] (0,0) circle (\r);
\draw[->,gray] (-1.7,0) -- (1.85,0) node[right,black] {\small $z_3$};
\draw[->,gray] (0,-1.7) -- (0,1.85) node[above,black] {\small $z_4$};
\node at (0.72,-0.98) {\small M5};
\fill (0,0) circle (2.2pt);
\node[gray!50!black,align=left] at (2.35,1.25) {\small orbits\\[-3pt]\small of $P'$};
\node at (0,-2.1) {\small $\mathbb{C}^2_{z_3,z_4}$, Taub-NUT circle};
\end{scope}
\draw[->,thick] (2.6,0) -- (3.8,0);
\node[above] at (3.2,0.05) {\small $/\,U(1)$};
\begin{scope}[shift={(5.2,0)}]
\node at (-0.9,1.6) {(b)};
\fill[gray!30] (0,0) circle (1.2);
\draw[->,gray] (0,0) -- (2.4,0);
\draw[->,gray] (0,0) -- (0,1.6);
\draw[->,gray] (0,0) -- (-0.9,-0.9);
\node at (0.75,-0.55) {\small $m$ D4};
\fill[red!70!black] (0,0) circle (3.2pt);
\node[red!70!black,left] at (-0.12,0.25) {\small D6};
\node at (0.8,-2.1) {\small $\mathbb{R}^3=\mathbb{C}^2_{z_3,z_4}/U(1)$};
\end{scope}
\begin{scope}[shift={(-0.6,-5.0)}]
\node at (-1.5,1.6) {(c)};
\fill[gray!7] (0,1.0) -- (0,-1.0) -- (1.9,0) -- cycle;
\draw[thick] (0,-1.0) -- (1.9,0) -- (0,1.0);
\draw[thick,dashed] (0,1.0) -- (0,-1.0);
\fill (0,1.0) circle (2.6pt);
\filldraw[fill=white,draw=black,thick] (0,-1.0) circle (2.6pt);
\fill[red!70!black] (1.9,0) ++(-0.09,-0.09) rectangle ++(0.18,0.18);
\node[left] at (-0.1,1.0) {\small $Z_m(p_2)$};
\node[left] at (-0.1,-1.0) {\small $Z_m(p_3)$};
\node[left] at (-0.05,0) {\small $S^2$};
\node[right,red!70!black,align=left] at (2.05,0) {\small $\theta(w_a)$ at $|z_2|=1$};
\node at (0.6,0) {$S^4$};
\end{scope}
\begin{scope}[shift={(6.3,-5.0)}]
\node at (-0.6,1.6) {(d)};
\foreach \c in {-1,0,1} {
  \draw[thick] (0,0.3*\c) -- (3.0,0.3*\c);
  \fill[red!70!black] (1.5,0.3*\c) circle (2.2pt);
}
\draw[line width=1.8pt,red!70!black] (1.5,-0.95) -- (1.5,0.95);
\node[above] at (1.5,0.95) {\small D6};
\node[above] at (0.55,0.3) {\small D4};
\node[right,align=left] at (3.2,0.18) {\small chiral fermions};
\node[right,align=left] at (3.2,-0.32) {\small $\theta(w_a)$};
\node at (1.4,-1.4) {\small at $S^1\times\{|z_2|=1\}$};
\end{scope}
\end{tikzpicture}
\caption{The reduction along the circle of $P'$.
(a) The orbits of $P'$ on $\mathbb{C}^2_{z_3,z_4}$ and the M5-branes along the whole $\mathbb{C}^2_{z_3,z_4}$.
(b) The D6-brane and the $m$ D4-branes crossing it in $\mathbb{R}^3=\mathbb{C}^2_{z_3,z_4}/U(1)$.
The gray disks in (a) and (b) are the M5-branes and the D4-branes, respectively.
(c) The base of the torus fibration of $S^4$, whose vertices at the poles of $S^4$ carry the Nekrasov partition functions and whose vertex marked by the square is the circle $|z_2|=1$.
The open dot denotes the anti-instantons.
The dashed edge is the two-sphere $z_2=0$.
(d) The D4-branes crossing the D6-brane along $S^1\times\{|z_2|=1\}$ with the chiral fermions.}
\label{fig_circleB}
\end{figure}
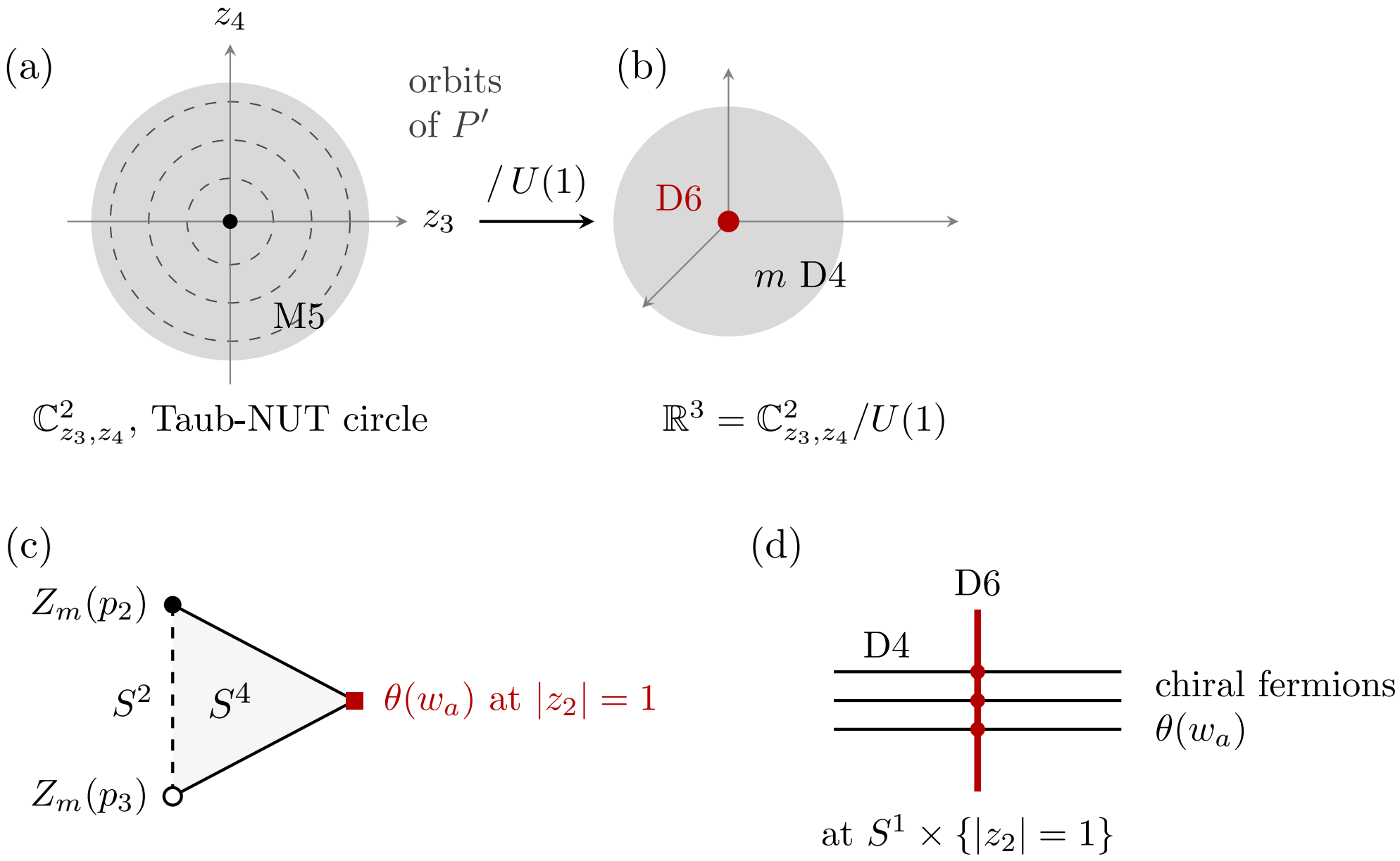

In the Higgs branch expansion the giant gravitons wrap $z_1=0$, so that $S^5\subset\mathbb{C}^3_{z_2,z_3,z_4}$, and the expansion parameters are $(p_1,p_2,p_3)=(x_2,x_3,x_4)$.
By the identification (\ref{var_M5}) with $a=1$ the charges $J_{12}$, $J_{34}$ and $J_{56}$ rotate the planes $z_2$, $z_3$ and $z_4$, and the M-theory circle is generated by
\begin{align}
\label{P_B}
P'&=J_{34}-J_{56},
\end{align}
which commutes with the supercharge, since the charges of the latter satisfy $J_{34}=J_{56}$.
With the parameters
\begin{align}
\label{par_B}
q_1&=p_1,&q_2&=p_2p_3,&\kappa&=u_1^{-1},
\end{align}
the weight in (\ref{DEF_6d}) can be written in two ways,
\begin{align}
\label{weight_B}
u_1^{R_{12}}u_2^{R_{34}}p_1^{J_{12}}p_2^{J_{34}}p_3^{J_{56}}
&=p_2^{P'}\,q_1^{J_{12}+R_{34}}q_2^{J_{56}+R_{34}}\,\kappa^{R_{34}-R_{12}}
\nonumber\\
&=p_3^{-P'}\,q_1^{J_{12}+R_{34}}q_2^{J_{34}+R_{34}}\,\kappa^{R_{34}-R_{12}},
\end{align}
where we used $u_1u_2=p_1p_2p_3$.
The circle shrinks on the circle $|z_2|=1$ of $S^5$, and the quotient is $S^4$ with the coordinates $z_2$, $z_3z_4$ and $|z_3|^2-|z_4|^2$, over whose two poles lie the circles $|z_3|=1$ and $|z_4|=1$.
By the rules of section \ref{sec_three} the D4-branes live on $S^1\times S^4$ and cross the D6-brane along $S^1\times\{|z_2|=1\}$,
and the D0-branes are instantons counted by $p_2$ at one pole and anti-instantons counted by $p_3$ at the other, with $(q_1,q_2)=(p_1,p_2p_3)$ at both, as in the two expressions in (\ref{weight_B}).
Hence the 5d theory on the D4-branes is the 5d $\mathcal{N}=1^*$ $U(m)$ gauge theory on $S^1\times S^4$ with a surface defect on the torus $S^1\times\{|z_2|=1\}$, which carries the modes of the D4-D6 strings (Figure \ref{fig_circleB}).
We first recall the index of the 5d theory on $S^1\times S^4$ without the defect, and then modify it for the D4-branes and add the contribution of the defect.

The index of the 5d $\mathcal{N}=1^*$ $U(m)$ gauge theory on $S^1\times S^4$ is obtained by gluing the Dirichlet half-indices on the two hemispheres,
i.e.~by gauging their boundary $U(m)$ symmetries \cite{Gaiotto:2015una}, and it is \cite{Kim:2012gu}
\begin{align}
\label{KKL}
&\cI^{\mathrm{5d}\;\mathcal{N}=1^*\;U(m)}(q_I)=\frac{1}{m!}\oint\prod_{a=1}^m\frac{dw_a}{2\pi iw_a}
\times\underbrace{\bigl[(q_1;q_1,q_2)_{\infty}(q_2;q_1,q_2)_{\infty}\bigr]^m}_{\text{vector multiplet, $a=b$}}
\nonumber\\
&\times\underbrace{\prod_{a\neq b}\Bigl(\frac{w_a}{w_b};q_1,q_2\Bigr)_{\infty}\Bigl(q_1q_2\frac{w_a}{w_b};q_1,q_2\Bigr)_{\infty}}_{\text{vector multiplet, $a\neq b$}}
\times\underbrace{\prod_{a,b=1}^m\frac{1}{(u_1\frac{w_a}{w_b};q_1,q_2)_{\infty}(u_2\frac{w_a}{w_b};q_1,q_2)_{\infty}}}_{\text{adjoint hypermultiplet}}
\nonumber\\
&\times\underbrace{Z_m(q_I;\,q_1,q_2;\,\kappa;\,w)\,Z_m(q_I^{-1};\,q_1,q_2;\,\kappa;\,w)}_{\text{instantons at the two poles}},
\end{align}
where $w_a$ are the holonomies along $S^1$, the contour is the unit torus, $\kappa=u_1^{-1}$ with $u_1u_2=q_1q_2$,
the vector multiplet for $a\neq b$ contains the Haar measure and $q_I$ counts the instantons at one pole and the anti-instantons at the other.\footnote{In the notation of \cite{Kim:2012gu} we have $q_1=xy$, $q_2=x/y$ and $\{u_1,u_2\}=\{xe^{im},xe^{-im}\}$.
The contribution of the anti-instantons is obtained from that of the instantons by $q_I\rightarrow q_I^{-1}$, $w\rightarrow w^{-1}$ and $u_1\leftrightarrow u_2$ \cite{Kim:2012gu},
and it is $Z_m(q_I^{-1};q_1,q_2;\kappa;w)$, since $Z_m$ is invariant under $w\rightarrow w^{-1}$ and under $\kappa\rightarrow1/(q_1q_2\kappa)$.}
For the D4-branes the instanton numbers at the two poles are the momenta along the two different circles $|z_3|=1$ and $|z_4|=1$ of $S^5$.
We therefore replace $q_I$ and $q_I^{-1}$ by $p_2$ and $p_3=q_2/p_2$, whose product is $q_2$ instead of $1$.
On the defect the D4-D6 strings, which have eight directions of mixed Neumann and Dirichlet boundary conditions, give a 2d complex chiral fermion in the fundamental representation of $U(m)$,
as for the I-branes \cite{Itzhaki:2005tu,Dijkgraaf:2007sw}.
It cancels the gauge anomaly induced by the D6-brane and arises from the modes of the 6d theory localized at the fixed locus of the Taub-NUT space \cite{Lambert:2018mfb,Gustavsson:2022jpo}.
On the torus $S^1\times\{|z_2|=1\}$, whose nome is the fugacity $p_1$ of the rotation of $z_2$, it contributes the factor $\prod_a\theta(w_a)$.
We are thus led to propose
\begin{align}
\label{B}
&\cI^{m\,\mathrm{M5}}(u_1,u_2;p_1,p_2,p_3)
=\frac{1}{m!}\oint\prod_{a=1}^m\frac{dw_a}{2\pi iw_a}
\times\underbrace{\bigl[(p_1;p_1,p_2p_3)_{\infty}(p_2p_3;p_1,p_2p_3)_{\infty}\bigr]^m}_{\text{vector multiplet, $a=b$}}
\nonumber\\
&\times\underbrace{\prod_{a\neq b}\Bigl(\frac{w_a}{w_b};p_1,p_2p_3\Bigr)_{\infty}\Bigl(p_1p_2p_3\frac{w_a}{w_b};p_1,p_2p_3\Bigr)_{\infty}}_{\text{vector multiplet, $a\neq b$}}
\times\underbrace{\prod_{a,b=1}^m\frac{1}{(u_1\frac{w_a}{w_b};p_1,p_2p_3)_{\infty}(u_2\frac{w_a}{w_b};p_1,p_2p_3)_{\infty}}}_{\text{adjoint hypermultiplet}}
\nonumber\\
&\times\underbrace{\prod_{a=1}^m\theta(w_a)}_{\text{2d chiral fermion}}
\;\underbrace{Z_m(p_2;w)\,Z_m(p_3;w)}_{\text{instantons at the two poles}},
\end{align}
where the contour is the unit torus and
\begin{align}
\label{B_def}
\theta(w)&=(p_1^{\frac12}w;p_1)_{\infty}(p_1^{\frac12}w^{-1};p_1)_{\infty},
\\
Z_m(\fq;w)&=Z_m\bigl(\fq;\,q_1=p_1,q_2=p_2p_3;\,\kappa=u_1^{-1};\,w\bigr).
\end{align}
We call (\ref{B}) the \textit{5d Coulomb branch integral}, since the Coulomb branch parameters of the 5d theory are integrated over.

\subsubsection{Symmetries and limits}
The formula (\ref{B}) is manifestly symmetric only under $p_2\leftrightarrow p_3$, and it is symmetric under $u_1\leftrightarrow u_2$ term by term,
since each term of the instanton sum (\ref{Nek}) is invariant under $\kappa\rightarrow1/(q_1q_2\kappa)$, which is $u_1\leftrightarrow u_2$ for $\kappa=u_1^{-1}$.
For $m=1$ the integral over $w$ gives $1/(p_1;p_1)_{\infty}$, and (\ref{B}) is $\PE[i_1]$ by the decomposition (\ref{i1_split}).
For $u_2=p_1$ we have $Z_m=1$, and the adjoint hypermultiplet cancels the vector multiplet except for the Haar measure,
so that (\ref{B}) counts the invariants of $m$ complex fermions, which form $\mathcal{W}_{1+\infty}$ with the central charge $m$ \cite{Frenkel:1994em},
and gives the vacuum character of $\mathcal{W}_{\mathfrak{gl}(m)}$, as (\ref{A}) does (section \ref{sec_crystal}).
In the twisted limit $p_2,p_3\rightarrow0$ the formula (\ref{B}) reduces to the Macdonald average of the fermions $\theta(w_a)$ with the parameters $(q,t)=(p_1,u_1)$,
i.e.~to the index (\ref{M5_quarter}) of the M5-brane giant gravitons in the expansion of the Higgs index, as in \cite{Hayashi:2025ukc}.
In all our evaluations (appendix \ref{app_KKKL}) the formula (\ref{B}) agrees with (\ref{A}).

\subsection{\texorpdfstring{$\mathbb{CP}^2$ flux sum}{CP2 flux sum}}
\label{sec_C_formula}
\label{sec_C}
\label{sec_5dpicC}
In the dibaryon expansion the giant gravitons wrap $z_4=0$, and they appear in the flux sector in which all the fluxes of both gauge groups are $-m$ (section \ref{sec_three}).
In this sector the factors of the pairs in (\ref{ABJM_form}) are those of zero flux, and the giant gravitons arise from the Chern-Simons factor $\prod_i(s^{(2)}_i/s^{(1)}_i)^m$.
On them the M-theory circle is generated by
\begin{align}
\label{P_C}
P''&=J_{34}-J_{12}-J_{56}-R_{12},
\end{align}
which commutes with the supercharge, since the charges of the latter satisfy $J_{12}=J_{34}=J_{56}=-R_{12}$, and under which $(z_1,z_2,z_3)$ have the charges $(-1,1,-1)$.
It acts freely on $S^5$ with the quotient $\mathbb{CP}^2$ with the homogeneous coordinates $[\bar{z}_1:z_2:\bar{z}_3]$.
In flat space it rotates both $\mathbb{C}^2_{z_1,z_2}$ and $\mathbb{C}^2_{z_3,z_4}$ with the weights $(-1,1)$, so that it shrinks only at the origin of $\mathbb{C}^4$.
The reduction of $AdS_4\times S^7$ along it is the background $AdS_4\times\mathbb{CP}^3$ of the Type IIA description of the ABJM theory \cite{Aharony:2008ug},
in which the giant gravitons become D4-branes wrapping $\mathbb{CP}^2\subset\mathbb{CP}^3$ \cite{Herrero:2011bk}, the duals of the dibaryons \cite{Murugan:2011zd}.
At level $1$ this description is strongly coupled, and we use it only to determine the form of the formula.
Up to the rotation of $S^5$ which conjugates $z_1$ and $z_3$, $P''$ is the Hopf fiber combined with $-R_{12}$, i.e.~the circle of one of the reductions in \cite{Kim:2012tr}.

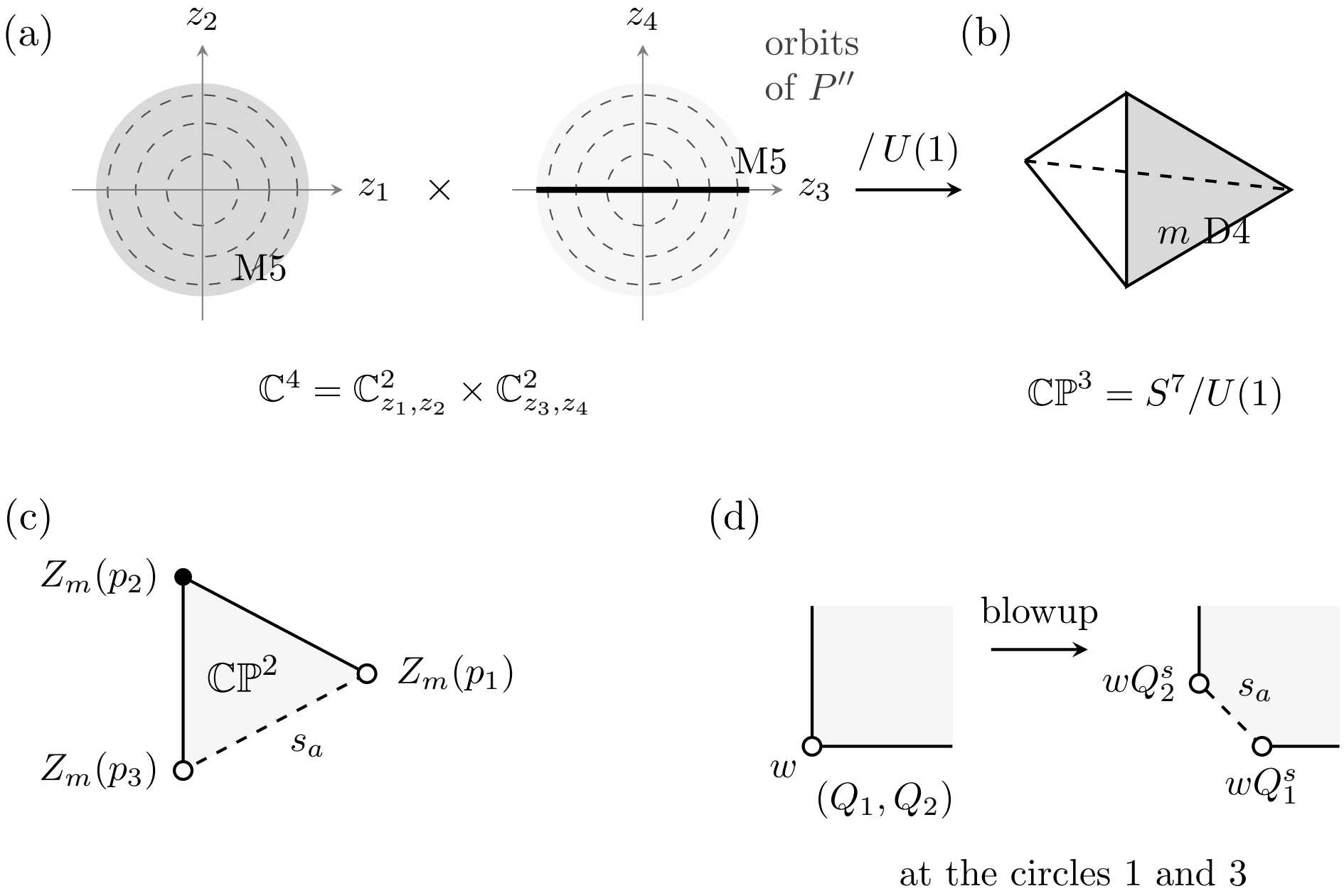
\begin{figure}[htbp]
\centering
\begin{tikzpicture}[scale=0.9,>=stealth]
\begin{scope}
\node at (-1.8,1.6) {(a)};
\fill[gray!30] (0,0) circle (1.1);
\foreach \r in {0.37,0.69,0.98} \draw[gray!60!black,dashed] (0,0) circle (\r);
\draw[->,gray] (-1.35,0) -- (1.45,0) node[right,black] {\small $z_1$};
\draw[->,gray] (0,-1.35) -- (0,1.5) node[above,black] {\small $z_2$};
\node at (0.6,-0.8) {\small M5};
\node at (2.45,0) {$\times$};
\begin{scope}[shift={(4.55,0)}]
\fill[gray!7] (0,0) circle (1.1);
\foreach \r in {0.37,0.69,0.98} \draw[gray!60!black,dashed] (0,0) circle (\r);
\draw[->,gray] (-1.35,0) -- (1.45,0) node[right,black] {\small $z_3$};
\draw[->,gray] (0,-1.35) -- (0,1.5) node[above,black] {\small $z_4$};
\draw[line width=1.6pt] (-1.1,0) -- (1.1,0);
\node[above] at (1.22,0.02) {\small M5};
\node[gray!50!black,align=left] at (1.75,1.3) {\small orbits\\[-3pt]\small of $P''$};
\end{scope}
\node at (2.3,-2.1) {\small $\mathbb{C}^4=\mathbb{C}^2_{z_1,z_2}\times\mathbb{C}^2_{z_3,z_4}$};
\end{scope}
\draw[->,thick] (6.75,0) -- (7.85,0);
\node[above] at (7.3,0.05) {\small $/\,U(1)$};
\begin{scope}[shift={(9.55,0)}]
\node at (-1.45,1.6) {(b)};
\coordinate (v1) at (1.7,0);
\coordinate (v2) at (0,1.0);
\coordinate (v3) at (0,-1.0);
\coordinate (v4) at (-1.05,0.3);
\fill[gray!30] (v1) -- (v2) -- (v3) -- cycle;
\draw[thick] (v1) -- (v2) -- (v3) -- cycle;
\draw[thick] (v4) -- (v2);
\draw[thick] (v4) -- (v3);
\draw[thick,dashed] (v4) -- (v1);
\node at (0.8,-0.42) {\small $m$ D4};
\node at (0.3,-2.1) {\small $\mathbb{CP}^3=S^7/U(1)$};
\end{scope}
\begin{scope}[shift={(-0.2,-5.0)}]
\node at (-1.6,1.6) {(c)};
\fill[gray!7] (0,1.0) -- (0,-1.0) -- (1.9,0) -- cycle;
\draw[thick] (0,-1.0) -- (0,1.0) -- (1.9,0);
\draw[thick,dashed] (1.9,0) -- (0,-1.0);
\fill (0,1.0) circle (2.6pt);
\filldraw[fill=white,draw=black,thick] (0,-1.0) circle (2.6pt);
\filldraw[fill=white,draw=black,thick] (1.9,0) circle (2.6pt);
\node[left] at (-0.1,1.0) {\small $Z_m(p_2)$};
\node[left] at (-0.1,-1.0) {\small $Z_m(p_3)$};
\node[right] at (2.05,0) {\small $Z_m(p_1)$};
\node[below right] at (0.95,-0.48) {\small $s_a$};
\node at (0.62,0) {$\mathbb{CP}^2$};
\end{scope}
\begin{scope}[shift={(6.3,-5.75)}]
\node at (-0.8,2.35) {(d)};
\fill[gray!7] (0,0) -- (1.45,0) -- (1.45,1.45) -- (0,1.45) -- cycle;
\draw[thick] (1.45,0) -- (0,0) -- (0,1.45);
\filldraw[fill=white,draw=black,thick] (0,0) circle (2.6pt);
\node[below left] at (0,0) {\small $w$};
\node at (0.75,-0.55) {\small $(Q_1,Q_2)$};
\draw[->,thick] (1.85,1.0) -- (2.85,1.0);
\node[above] at (2.35,1.05) {\small blowup};
\begin{scope}[shift={(4.0,0)}]
\fill[gray!7] (0.65,0) -- (1.45,0) -- (1.45,1.45) -- (0,1.45) -- (0,0.65) -- cycle;
\draw[thick] (1.45,0) -- (0.65,0);
\draw[thick] (0,0.65) -- (0,1.45);
\draw[thick,dashed] (0.65,0) -- (0,0.65);
\filldraw[fill=white,draw=black,thick] (0.65,0) circle (2.6pt);
\filldraw[fill=white,draw=black,thick] (0,0.65) circle (2.6pt);
\node[below] at (0.65,-0.08) {\small $wQ_1^{s}$};
\node[left] at (-0.08,0.65) {\small $wQ_2^{s}$};
\node at (0.58,0.58) {\small $s_a$};
\end{scope}
\node at (2.7,-1.3) {\small at the circles $1$ and $3$};
\end{scope}
\end{tikzpicture}
\caption{The reduction along the circle of $P''$.
(a) The orbits of $P''$ on $\mathbb{C}^2_{z_1,z_2}\times\mathbb{C}^2_{z_3,z_4}$, which shrink only at the origin of $\mathbb{C}^4$, and the M5-branes along the whole $\mathbb{C}^2_{z_1,z_2}$ and the plane $z_3$.
(b) The $m$ D4-branes wrapping $\mathbb{CP}^2\subset\mathbb{CP}^3=S^7/U(1)$ on the base of the torus fibration of $\mathbb{CP}^3$, with no D6-brane.
The gray regions in (a) and (b) are the M5-branes and the D4-branes, respectively.
(c) The base of the torus fibration of $\mathbb{CP}^2$, whose vertices carry the Nekrasov partition functions and whose dashed edge is the two-sphere $z_2=0$.
The open dots denote the anti-instantons.
(d) The blowup of $\mathbb{C}^2$ at the origin with the parameters $(Q_1,Q_2)$, whose exceptional curve corresponds to the dashed edge in (c) and whose two fixed points correspond to the circles $1$ and $3$.}
\label{fig_circleC}
\end{figure}

By the rules of section \ref{sec_three} there is no D6-brane, and over the three fixed points of $\mathbb{CP}^2$ lie the circles $|z_k|=1$, which we call the circles $k=1,2,3$ (Figure \ref{fig_circleC}).
There the D0-branes are anti-instantons counted by $p_1$ and $p_3$ at the circles $1$ and $3$ and instantons counted by $p_2$ at the circle $2$,
a distribution which is compatible with supersymmetry \cite{Festuccia:2018rew,Lundin:2021zeb}.
The local coordinates $(z_1z_2,z_3/z_1)$, $(z_1z_2,z_2z_3)$ and $(z_1/z_3,z_2z_3)$ invariant under $P''$ give the parameters, as in (\ref{weight_B}) for the Higgs branch expansion,
\begin{align}
(\fq;q_1,q_2;\kappa)&=\Bigl(p_1;\,p_1p_2,\frac{p_3}{p_1};\,\frac{p_1}{u_1}\Bigr),\qquad
\Bigl(p_2;\,p_1p_2,p_2p_3;\,\frac{1}{u_1p_2}\Bigr),
\nonumber\\
&\qquad\Bigl(p_3;\,\frac{p_1}{p_3},p_2p_3;\,\frac{p_3}{u_1}\Bigr),
\label{par_C}
\end{align}
and the fluxes $s_a$ of the $U(m)$ gauge field through the 2-cycle of $\mathbb{CP}^2$ are summed over.
Since $\mathbb{CP}^2$ is not spin, the flux on a D4-brane wrapping it is shifted by a half by the Freed-Witten anomaly \cite{Freed:1999vc},
and in the background $AdS_4\times\mathbb{CP}^3$ the flat $B$-field cancels this shift \cite{Aharony:2009fc,Gutierrez:2010bb}, so that the fluxes $s_a$ of the gauge-invariant field strength are integers.
We propose
\begin{align}
\label{C}
&\cI^{m\,\mathrm{M5}}(u_1,u_2;p_1,p_2,p_3)
=\frac{1}{m!}\sum_{s\in\mathbb{Z}^m}\oint\prod_{a=1}^m\frac{dw_a}{2\pi iw_a}
\times\underbrace{\prod_{a=1}^mw_a^{s_a}(u_1u_2)^{\frac{s_a^2}{2}}\prod_{a<b}u_2^{-\frac{|s_a-s_b|}{2}}}_{\text{classical part}}
\nonumber\\*
&\times\underbrace{\PE\Bigl[m(\ell_0+1)+\sum_{a\neq b}\ell_{s_a-s_b}\frac{w_a}{w_b}\Bigr]}_{\text{perturbative part}}
\,\underbrace{Z_m\Bigl(p_1;\,p_1p_2,\tfrac{p_3}{p_1};\,\tfrac{p_1}{u_1};\,wQ_1^s\Bigr)}_{\text{anti-instantons at the circle $1$}}
\nonumber\\*
&\times\underbrace{Z_m\Bigl(p_2;\,p_1p_2,p_2p_3;\,\tfrac{1}{u_1p_2};\,w\Bigr)}_{\text{instantons at the circle $2$}}
\,\underbrace{Z_m\Bigl(p_3;\,\tfrac{p_1}{p_3},p_2p_3;\,\tfrac{p_3}{u_1};\,wQ_2^s\Bigr)}_{\text{anti-instantons at the circle $3$}},
\end{align}
where the contour is the unit torus, $Q_1=p_1p_2$, $Q_2=p_2p_3$, $(wQ_1^s)_a=w_aQ_1^{s_a}$ and
\begin{align}
\label{ell_def}
\ell_c&=(u_2-1)D_c+(u_1-p_1p_2p_3)\,p_2D_{c-1},&
D_c&=\sum_{i,j\ge0,\ i+j\ge c}Q_1^iQ_2^j.
\end{align}
The integrand has poles at $w_a/w_b=(p_3/p_1)^{\beta}$ with integers $\beta\neq0$, which lie on the unit torus for $|p_1|=|p_3|$, so that we take $|p_1|\neq|p_3|$.
Here $w_a$ are the Coulomb branch parameters at the circle $2$,
and the integral over their overall phase restricts the sum to $\sum_as_a=0$, since the other factors depend only on $w_a/w_b$.
The classical part is the product of the classical parts of the three Nekrasov partition functions and of the zero-point factors of the off-diagonal components,
and $\ell_c$ is $p_2^c$ times the part of $\frac{u_1+u_2-1-p_1p_2p_3}{(1-p_1)(1-p_2)(1-p_3)}$ with $P''=-c$.
For $s=0$ the perturbative part is that of (\ref{KKL}) with $(q_1,q_2)=(Q_1,Q_2)$ and with $(u_1,u_2)$ replaced by $(u_1p_2,u_2)$.
The vacuum comes from the sector $s=0$, whose integrand at degree zero in the grading of section \ref{sec_5d_CP2} is the Haar measure.
In the flux sector $s$ the perturbative part is the product of those at the three circles with the Coulomb branch parameters $wQ_1^s$, $w$ and $wQ_2^s$.
The integrand of this sector starts at the degree $\frac32\sum_as_a^2-\sum_{a<b}|s_a-s_b|$ of its classical part, so that each degree receives the contributions of finitely many flux sectors.
For $m\ge3$ this degree is negative for some $s$, e.g.~$-1$ for $s=(1,0,-1)$.
In all our evaluations (appendix \ref{app_KKKL}) the terms of degree at most zero of the sectors with $s\neq0$ cancel each other,
so that unlike (\ref{lit_CP2}) the formula (\ref{C}) has no factor such as $u_1^{-m(m^2-1)/6}$.
The blowup of $\mathbb{C}^2$ at the origin replaces the origin by a two-sphere, the exceptional curve, which contains two fixed points of the rotations of $\mathbb{C}^2$.
For the parameters $(Q_1,Q_2)$ of $\mathbb{C}^2$ their parameters are $(Q_1,Q_2/Q_1)$ and $(Q_1/Q_2,Q_2)$.
The instanton partition function on the blowup is a sum over the fluxes $s_a$ through the exceptional curve, in which the Coulomb branch parameters at the two fixed points are $wQ_1^s$ and $wQ_2^s$ \cite{Nakajima:2003pg,Nakajima:2005fg}.
These are the $\Omega$-deformation parameters in (\ref{par_C}) and the Coulomb branch parameters in (\ref{C}) at the circles $1$ and $3$, which lie over the two fixed points on the two-sphere $z_2=0$ of $\mathbb{CP}^2$.
Since $\mathbb{CP}^2$ with the opposite orientation is the blowup of $S^4$ at a point, whose exceptional curve is this two-sphere, (\ref{C}) has the form of (\ref{KKL}) in which the pole of the anti-instantons is blown up.
We call (\ref{C}) the \textit{$\mathbb{CP}^2$ flux sum}, since the fluxes through the 2-cycle of $\mathbb{CP}^2$ are summed over.
The formula (\ref{C}) is manifestly symmetric only under $p_1\leftrightarrow p_3$.
For $m=1$ it is $\PE[i_1]$ by the decomposition (\ref{i1_C}).
In all our evaluations (appendix \ref{app_KKKL}) the formula (\ref{C}) agrees with (\ref{A}).

\subsection{Comparison of the circles}
\label{sec_circles}
The 5d descriptions of the index are the reductions of the 6d theory on $S^1\times S^5$ along different circles, as listed in Table \ref{tab_circles}.
They are the time circle and the Hopf fiber for the expressions (\ref{lit_S5}) and (\ref{lit_CP2}) obtained from the 5d maximal super Yang-Mills theories (section \ref{sec_5d}),
and the M-theory circles of the ADHM and ABJM theories for our formulas (section \ref{sec_three}).
The time circle and the Hopf fiber are combined with rotations of the R-symmetry \cite{Kim:2012ava,Kim:2013nva}.
\begin{table}[htbp]
\centering
\renewcommand{\arraystretch}{1.3}
\footnotesize
\setlength{\tabcolsep}{2.5pt}
\begin{tabular}{llllll}
\hline
circle & fixed locus & 5d space & $Z_m$ at & Coulomb branch & formula \\ \hline
time circle & none & $S^5$ & three circles & integral & (\ref{lit_S5}) \\
Hopf fiber, $J_{12}+J_{34}+J_{56}+R_{12}+2R_{34}$ & none & $S^1\times\mathbb{CP}^2$ & three points & integral, fluxes & (\ref{lit_CP2}) \\
$P=J_{56}+R_{12}$ & $S^3_{12}$ & $S^1\times B^4$ & the center & frozen & (\ref{A}) \\
$P'=J_{34}-J_{56}$ & a circle & $S^1\times S^4$ & two poles & integral & (\ref{B}) \\
$P''=J_{34}-J_{12}-J_{56}-R_{12}$ & none & $S^1\times\mathbb{CP}^2$ & three points & integral, fluxes & (\ref{C}) \\ \hline
\end{tabular}
\caption{The 5d descriptions of the index of the M5-branes by the reductions along the circles in the first column.}
\label{tab_circles}
\end{table}

\subsubsection{\texorpdfstring{Actions on $S^5$}{Actions on S5}}
The time circle does not act on $S^5$.
In the torus generated by $J_{12}$, $J_{34}$ and $J_{56}$, which rotate the three planes of $\mathbb{C}^3\supset S^5$,
the Hopf fiber is the diagonal circle $(1,1,1)$, which acts freely on $S^5$.
The circles of (\ref{A}) and (\ref{B}), $(0,0,1)$ combined with the R-symmetry rotation $R_{12}$ for $P$ and $(0,1,-1)$ for $P'$, have fixed loci on $S^5$.
The circle of (\ref{C}), $(-1,1,-1)$ combined with $-R_{12}$ for $P''$, is the M-theory circle of the ABJM theory and acts freely on $S^5$ with the quotient $\mathbb{CP}^2$, as the Hopf fiber does.
Since the charges of the supercharge satisfy $J_{12}=J_{34}=J_{56}$, the Hopf fiber alone does not commute with it,
and it is combined with a rotation of the R-symmetry \cite{Kim:2012tr,Kim:2013nva}, which does not change its action on $S^5$.
In (\ref{lit_CP2}) the instanton fugacity $\fq=p_k$ counts $J_{12}+J_{34}+J_{56}+R_{12}+2R_{34}$ by the definition (\ref{DEF_6d}), which is the instanton number of \cite{Kim:2013nva}.
Up to the conjugation of $z_1$ and $z_3$, (\ref{C}) and (\ref{lit_CP2}) are the reductions along the Hopf fiber combined with the two rotations $-R_{12}$ and $R_{12}+2R_{34}$ of the R-symmetry, respectively.
Moreover the generator of the latter contains $R_{34}$, which is the rotation of $AdS_4$ for the giant gravitons, so that it is not the M-theory circle of a description of the M2-branes.
In contrast, the circles of (\ref{A}) and (\ref{B}) and that of (\ref{C}) are the M-theory circles of the ADHM theory and of the ABJM theory, respectively.
Thus among the circles which act on $S^5$ only that of $P'$ involves no rotation of the R-symmetry,
so that it commutes with the whole $SO(5)$ R-symmetry, while those of $P$ and $P''$ commute only with $SO(2)\times SO(3)$, where $SO(2)$ is generated by $R_{12}$.

\subsubsection{\texorpdfstring{Base of $S^5$}{Base of S5}}
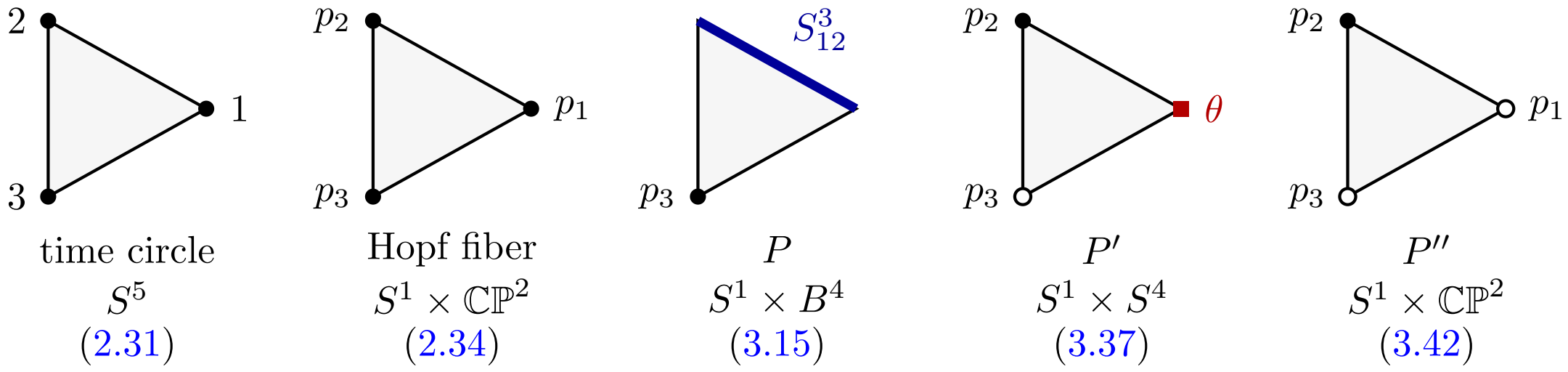
\begin{figure}[tbp]
\centering
\begin{tikzpicture}[scale=0.8]
\foreach \x in {0,3.7,7.4,11.1,14.8} {
  \begin{scope}[shift={(\x,0)}]
  \fill[gray!7] (0,1.0) -- (0,-1.0) -- (1.8,0) -- cycle;
  \draw[thick] (0,1.0) -- (0,-1.0) -- (1.8,0) -- cycle;
  \end{scope}
}
\foreach \p in {(0,1.0),(0,-1.0),(1.8,0)} \fill \p circle (2.6pt);
\node[left] at (-0.08,1.0) {\small $2$};
\node[left] at (-0.08,-1.0) {\small $3$};
\node[right] at (1.9,0) {\small $1$};
\node at (0.9,-1.6) {\small time circle};
\node at (0.9,-2.15) {\small $S^5$};
\node at (0.9,-2.7) {\small (\ref{lit_S5})};
\begin{scope}[shift={(3.7,0)}]
\foreach \p in {(0,1.0),(0,-1.0),(1.8,0)} \fill \p circle (2.6pt);
\node[left] at (-0.08,1.0) {\small $p_2$};
\node[left] at (-0.08,-1.0) {\small $p_3$};
\node[right] at (1.9,0) {\small $p_1$};
\node at (0.9,-1.6) {\small Hopf fiber};
\node at (0.9,-2.15) {\small $S^1\times\mathbb{CP}^2$};
\node at (0.9,-2.7) {\small (\ref{lit_CP2})};
\end{scope}
\begin{scope}[shift={(14.8,0)}]
\fill (0,1.0) circle (2.6pt);
\filldraw[fill=white,draw=black,thick] (0,-1.0) circle (2.6pt);
\filldraw[fill=white,draw=black,thick] (1.8,0) circle (2.6pt);
\node[left] at (-0.08,1.0) {\small $p_2$};
\node[left] at (-0.08,-1.0) {\small $p_3$};
\node[right] at (1.9,0) {\small $p_1$};
\node at (0.9,-1.6) {\small $P''$};
\node at (0.9,-2.15) {\small $S^1\times\mathbb{CP}^2$};
\node at (0.9,-2.7) {\small (\ref{C})};
\end{scope}
\begin{scope}[shift={(11.1,0)}]
\fill (0,1.0) circle (2.6pt);
\filldraw[fill=white,draw=black,thick] (0,-1.0) circle (2.6pt);
\fill[red!70!black] (1.8,0) ++(-0.09,-0.09) rectangle ++(0.18,0.18);
\node[left] at (-0.08,1.0) {\small $p_2$};
\node[left] at (-0.08,-1.0) {\small $p_3$};
\node[right,red!70!black] at (1.9,0) {\small $\theta$};
\node at (0.9,-1.6) {\small $P'$};
\node at (0.9,-2.15) {\small $S^1\times S^4$};
\node at (0.9,-2.7) {\small (\ref{B})};
\end{scope}
\begin{scope}[shift={(7.4,0)}]
\draw[line width=2.4pt,blue!60!black] (0,1.0) -- (1.8,0);
\fill (0,-1.0) circle (2.6pt);
\node[left] at (-0.08,-1.0) {\small $p_3$};
\node[above right,blue!60!black] at (0.9,0.5) {\small $S^3_{12}$};
\node at (0.9,-1.6) {\small $P$};
\node at (0.9,-2.15) {\small $S^1\times B^4$};
\node at (0.9,-2.7) {\small (\ref{A})};
\end{scope}
\end{tikzpicture}
\caption{The descriptions in Table \ref{tab_circles} on the base of $S^5$ regarded as a $T^3$ fibration.
The dots denote the Nekrasov partition functions, labeled by $k$ for the time circle and by their instanton fugacities $p_k$ for the others, and the open dots are those of the anti-instantons.
The square denotes the chiral fermion with the factor $\prod_a\theta(w_a)$, and the thick edge is $S^3_{12}$ with the Nahm pole.}
\label{fig_triangles}
\end{figure}

The descriptions are compared in Figure \ref{fig_triangles} on the base of $S^5$ regarded as a $T^3$ fibration.
We label the three planes by $k=1,2,3$ according to $J_{12}$, $J_{34}$ and $J_{56}$, whose fugacities are $p_1$, $p_2$ and $p_3$.
The base is a triangle whose vertex $k$ is the circle on which only the coordinate of the $k$-th plane is non-zero
and whose edges are the three-spheres on which one of the coordinates vanishes.
The $k$-th plane is the plane $z_k$ of $\mathbb{C}^4$ for the giant gravitons wrapping $z_4=0$ and the plane $z_{k+1}$ for those wrapping $z_1=0$.
In (\ref{lit_CP2}), (\ref{A}), (\ref{B}) and (\ref{C}) the Nekrasov partition function at the vertex $k$ has the instanton fugacity $p_k$,
which counts minus the charge of the circle at the open dots in Figure \ref{fig_triangles}, i.e.~for the anti-instantons, as $p_3$ in (\ref{weight_B}) and $p_1$ and $p_3$ in (\ref{C}).
The Nekrasov partition function in (\ref{A}) has the same arguments as that in the integrand of (\ref{lit_LV}), since $p_3/u_1=u_2/(p_1p_2)$,
but it is evaluated at the Higgsed Coulomb branch parameters instead of integrated over them.

\subsection{Codimension two defects}
\label{sec_formulas}
\label{sec_codim}
In the 5d description of section \ref{sec_5dpicA} it is natural to replace the principal Nahm pole by a general one.
When the D4-branes end on several D6-branes, $n_i$ of them on the $i$-th one, the Nahm pole is given by the embedding $\rho=[n_1,\cdots,n_s]$,
i.e.~the sum of the irreducible representations of dimensions $n_1,\cdots,n_s$ \cite{Gaiotto:2008sa},
and the 5d theory on $S^1\times B^4$ has the boundary condition labeled by $\rho$.
From the viewpoint of the 6d theory the boundary $S^1\times S^3_{12}$ is the fixed locus of $P$, which has codimension two on the M5-branes.
The reduction along a circle around a codimension two locus gives the Nahm pole $\rho$ at the boundary of the 5d theory
for the codimension two defect of type $\rho$ \cite{Chacaltana:2012zy}.
The principal embedding $\rho=[m]$ corresponds to the absence of a defect, as in (\ref{A}) \cite{Cordova:2016cmu},
and $\rho=[1^m]$ to the maximal defect.
For $s\ge2$ the lift of the D6-branes to M-theory is a multi-center Taub-NUT space,
and we use the 5d description only to propose the index with the defect supported on $S^1\times S^3_{12}$,
whose flavor symmetry is the commutant of $\rho$.
The embedding $\rho$ determines the two ingredients of the formula below.
Under $\rho$ the fundamental representation $\mathbb{C}^m$ of $\mathfrak{u}(m)$ decomposes into the irreducible representations $\mathbb{C}^{n_i}$ of $\mathfrak{su}(2)$,
i.e.~the $m$ D4-branes form $s$ groups, the $i$-th of which consists of the $n_i$ D4-branes ending on the $i$-th D6-brane.
Accordingly the Coulomb branch parameters are frozen within each group to the principal specialization of section \ref{sec_5dpicA} for $U(n_i)$, multiplied by $y_i$,
\begin{align}
\label{A_rho_w}
w&=\bigl(y_iu_2^{\frac{n_i+1-2a}{2}}\bigr)_{i=1,\cdots,s;\ a=1,\cdots,n_i},
\end{align}
where $y_i$ are the fugacities of the flavor symmetry, i.e.~of the Cartan subalgebra of the commutant of $\rho$.
This is analogous to the Higgsing prescription of \cite{Gaiotto:2012xa,Gaiotto:2014ina}, in which surface defects are introduced by specializing the parameters of the partition function of a larger theory.
Under $\rho(\mathfrak{su}(2))$ the adjoint representation decomposes as
\begin{align}
\label{A_rho_adj}
\mathfrak{u}(m)&=\bigoplus_{i,j=1}^s\mathbb{C}^{n_i}\otimes(\mathbb{C}^{n_j})^*=\bigoplus_{i,j=1}^s\bigoplus_{k\in K_{ij}}V_k,
\\
\label{A_rho_K}
K_{ij}&=\Bigl\{\frac{|n_i-n_j|}{2},\,\frac{|n_i-n_j|}{2}+1,\,\cdots,\,\frac{n_i+n_j}{2}-1\Bigr\},
\end{align}
where $V_k$ is the irreducible representation of spin $k$, so that $K_{ij}$ is the set of the spins in $\mathbb{C}^{n_i}\otimes(\mathbb{C}^{n_j})^*$.
The splitting (\ref{pert_half}) holds for each $V_k$, which contributes to the half of the perturbative part
the letters $\frac{u_2-p_1p_2}{(1-p_1)(1-p_2)}$ times its highest weight $u_2^k$ and its flavor charge $y_i/y_j$.
We are thus led to propose that the index with this defect is
\begin{align}
\label{A_rho}
\cI^{m\,\mathrm{M5}}_{\rho}&=\PE[A_{\rho}]\,Z_m\Bigl(\fq=p_3;\,q_1=p_1,q_2=p_2;\,\kappa=\frac{u_2}{p_1p_2};\,w\Bigr),
\\
A_{\rho}&=\frac{u_2-p_1p_2}{(1-p_1)(1-p_2)}\sum_{i,j=1}^s\frac{y_i}{y_j}\sum_{k\in K_{ij}}u_2^{k},
\end{align}
with $w$ in (\ref{A_rho_w}).
The Nekrasov partition function $Z_m$ is that of (\ref{A}), and it depends on $\rho$ through $w$.
Since $w_a/w_{a+1}=u_2$ within each group, its instanton sum truncates within each group as in section \ref{sec_crystal},
so that it becomes a sum over the $s$-tuples $(\pi_1,\cdots,\pi_s)$ of plane partitions with $\mathrm{ht}(\pi_i)\le n_i$.
For $\rho=[m]$ we have $s=1$ and $K_{11}=\{0,1,\cdots,m-1\}$, and (\ref{A_rho}) reduces to (\ref{A}).
For $\rho=[1^m]$ we have $n_i=1$ and $K_{ij}=\{0\}$, so that $w=(y_1,\cdots,y_m)$ is not frozen,
$A_{\rho}=\frac{u_2-p_1p_2}{(1-p_1)(1-p_2)}\sum_{i,j}y_i/y_j$ and $Z_m$ is the full instanton sum.
Namely (\ref{A_rho}) is then the Dirichlet half-index of section \ref{sec_A},
whose boundary fugacities $y_i$ enter only through the ratios $y_i/y_j$ and are those of the $SU(m)$ flavor symmetry of the maximal defect.

Two limits of (\ref{A_rho}) can be compared with \cite{Bullimore:2014upa}, where the indices with the codimension two defects on the three-spheres of $S^5$ were computed in the chiral algebra limits from the 5d theory on $S^5$.
For $u_1=p_3$ we have $\kappa=1$, the prefactor is $1$, and as in (\ref{MacMahon_limit}) the Higgsed instanton sum gives the plane partitions of height at most $n_i$ for each $i$, so that
\begin{align}
\label{A_rho_semi}
\cI^{m\,\mathrm{M5}}_{\rho}\Bigr|_{u_1=p_3}&=\prod_{i=1}^s\prod_{k=1}^{n_i}\frac{1}{(p_3^k;p_3)_{\infty}}
=\frac{1}{(p_3;p_3)_{\infty}^m}\prod_{i=1}^s\prod_{k=1}^{n_i-1}(1-p_3^k)^{n_i-k}.
\end{align}
In this limit the plane of the chiral algebra is transverse to the defect, and up to an overall power of $p_3$, (\ref{A_rho_semi}) is the character of the semi-degenerate module of $\mathcal{W}_{\mathfrak{sl}(m)}$ obtained in \cite{Bullimore:2014upa} for the defect of type $\rho$,
multiplied by the vacuum character $1/(p_3;p_3)_{\infty}$ of the Heisenberg algebra.
For $u_2=p_1$ and generic $y_i$ the instanton sum is trivial, since $W_{\pi}(t)=0$ on $t_it_j=1$ for $\pi\neq\emptyset$ (section \ref{sec_crystal_lim}), and
\begin{align}
\label{A_rho_W}
\cI^{m\,\mathrm{M5}}_{\rho}\Bigr|_{u_2=p_1}&=\PE\Bigl[\sum_{i,j=1}^s\frac{y_i}{y_j}\sum_{k\in K_{ij}}\frac{p_1^{k+1}}{1-p_1}\Bigr].
\end{align}
This is the vacuum character of the $\mathcal{W}$-algebra $\mathcal{W}_{\mathfrak{gl}(m),f_{\rho}}$ obtained by the quantum Drinfeld-Sokolov reduction of $\mathfrak{gl}(m)$ with respect to the nilpotent element $f_{\rho}$, the image of the lowering operator of $\mathfrak{sl}(2)$ under $\rho$ \cite{Kac:2003mjg,Kac:2003jh}.
It has a generator of dimension $k+1$ for each irreducible representation of spin $k$.
In this limit the plane of the chiral algebra lies in the defect.
For $\rho=[1^m]$, (\ref{A_rho_W}) is the vacuum character of the affine Kac-Moody algebra $\widehat{\mathfrak{gl}}(m)$, in agreement with \cite{Bullimore:2014upa},
and for general $\rho$ the $\mathcal{W}$-algebras of the non-principal reductions were expected in \cite{Tachikawa:2011dz,Beem:2014kka,Bullimore:2014upa}, where the index was not computed.
For example, for $\rho=[2,1^{m-2}]$ the flavor symmetry is $\mathfrak{u}(1)\times\mathfrak{u}(m-2)$ and
\begin{align}
w&=\bigl(y_1u_2^{\frac12},\,y_1u_2^{-\frac12},\,y_2,\cdots,y_{m-1}\bigr).
\end{align}
Then (\ref{A_rho_semi}) is $(1-p_3)/(p_3;p_3)_{\infty}^m$, and (\ref{A_rho_W}) is
\begin{align}
\label{A_rho_min}
\cI^{m\,\mathrm{M5}}_{[2,1^{m-2}]}\Bigr|_{u_2=p_1}&=\PE\Bigl[\frac{1}{1-p_1}\Bigl(p_1^2+p_1^{\frac32}\sum_{j=2}^{m-1}\Bigl(\frac{y_1}{y_j}+\frac{y_j}{y_1}\Bigr)+p_1\Bigl(1+\sum_{i,j=2}^{m-1}\frac{y_i}{y_j}\Bigr)\Bigr)\Bigr],
\end{align}
with a generator of dimension $2$, $2(m-2)$ generators of dimension $\frac32$ and the currents of the flavor symmetry.

The prefactor $\PE[A_{\rho}]$ and the specialization of $w$ in (\ref{A_rho}) have counterparts in the index of the 4d $\mathcal{N}=2$ theories of class $\mathcal{S}$ \cite{Gadde:2011uv}.
The index is a sum over the irreducible representations $\lambda$ of $SU(m)$ of the products of the wave functions $\psi_{\lambda}$ of the flavor fugacities at the punctures,
which are the Macdonald polynomials in the Macdonald limit.
At a puncture of type $\rho$ the arguments of the wave function are the flavor fugacities shifted by $t^{\rho}$,
and the puncture contributes in addition a prefactor, called the K-factor \cite{Gadde:2011ik,Gadde:2011uv,Lemos:2012ph}, which depends only on $\rho$ and on the flavor fugacities.
With $(p,q,t)=(p_2,p_1,u_2)$ they take the form of the K-factor of the puncture of type $\rho$ and of the shift by $t^{\rho}$.
Indeed, for $p\rightarrow0$ we have $A_{\rho}=\sum_k\frac{t^{k+1}}{1-q}\Tr_{R_k}(y)$,
where $R_k$ is the representation of the flavor symmetry which accompanies the spin $k$ representation of $\rho(\mathfrak{su}(2))$ in the adjoint representation,
and this is the K-factor in the Macdonald limit \cite{Gadde:2011uv}.
For $t=q$, i.e.~$u_2=p_1$, (\ref{A_rho_W}) is the K-factor in the Schur limit.
In both cases the defects arise from the Nahm poles of the 5d maximal super Yang-Mills theory \cite{Chacaltana:2012zy}.

\subsection{Theories of type D}
\label{sec_typeD}
In this subsection we extend the formula (\ref{A}) to the 6d $(2,0)$ theories of type $D_m$, which live on $m$ M5-branes on the orbifold $\mathbb{R}^5/\mathbb{Z}_2$ \cite{Witten:1995em,Aharony:1998rm}.

\subsubsection{\texorpdfstring{Higgsed $SO(2m)$ instanton partition function}{Higgsed SO(2m) instanton partition function}}
The formula (\ref{A}) is the Nahm pole half-index of the 5d theory on $S^1\times B^4$ obtained by the reduction along the circle of $P$, which shrinks on $S^3_{12}$ (section \ref{sec_A}).
The Nahm pole arises also for the 6d $(2,0)$ theory of type $D_m$.
The reduction along a circle which shrinks on a locus of codimension two gives the 5d maximal super Yang-Mills theory with the gauge group $SO(2m)$ on a space with a boundary.
At the boundary the scalar fields have the Nahm pole of the principal embedding $\rho$ of $\mathfrak{su}(2)$ into $\mathfrak{so}(2m)$ \cite{Witten:2011zz,Cordova:2016cmu}.
Hence the half-index of section \ref{sec_A} is defined also for $\mathfrak{so}(2m)$, with the perturbative part, the Higgsing and the instanton partition function of $SO(2m)$.

The principal embedding decomposes the vector representation of $\mathfrak{so}(2m)$ into the irreducible representations of dimensions $2m-1$ and $1$.
Hence the Higgsing sets the Coulomb branch parameters, i.e.~the eigenvalues $w_a^{\pm1}$ of the holonomy in the vector representation, to
\begin{align}
\label{w_D}
w_a&=u_2^{m-a},&a&=1,\cdots,m.
\end{align}
As in section \ref{sec_codim}, each irreducible representation $V_k$ of $\rho(\mathfrak{su}(2))$ in the adjoint representation contributes to the half of the perturbative part the letters $\frac{u_2-p_1p_2}{(1-p_1)(1-p_2)}$ times $u_2^k$.
For $\mathfrak{so}(2m)$ the spins $k$ are the exponents $1,3,\cdots,2m-3$ and $m-1$.
We propose that the index of the 6d $(2,0)$ theory of type $D_m$ is
\begin{align}
\label{A_D}
&\cI^{D_m}(u_1,u_2;p_1,p_2,p_3)
\nonumber\\
&=\PE[A_{D_m}]\,Z^{SO(2m)}\Bigl(\fq=p_3;\,q_1=p_1,q_2=p_2;\,\kappa=\frac{u_2}{p_1p_2};\,w_a=u_2^{m-a}\Bigr),
\end{align}
where $u_1u_2=p_1p_2p_3$,
\begin{align}
\label{A_pert_D}
A_{D_m}&=\frac{u_2-p_1p_2}{(1-p_1)(1-p_2)}\Bigl(u_2^{m-1}+\sum_{j=1}^{m-1}u_2^{2j-1}\Bigr),
\end{align}
and $Z^{SO(2m)}$ is the instanton partition function of the 5d $\mathcal{N}=1^*$ $SO(2m)$ gauge theory with the parameters as in the Nekrasov partition function (\ref{Nek}).
It is obtained from the quantum mechanics of $k$ D0-branes on $m$ D4-branes and an O4$^-$-plane, whose gauge group is $USp(2k)$ \cite{Nekrasov:2004vw}, as \cite{Hwang:2016gfw}
\begin{align}
\label{Z_SO}
Z^{SO(2m)}&=\Bigl(1+\sum_{k=1}^{\infty}\fq^kI_k\Bigr)\,
\PE\left[-\frac{\fq}{1-\fq}\,\frac{(1+q_1q_2)\,f(q_1,q_2;\kappa)}{2(1+\kappa q_1q_2)(1+\kappa^{-1})}\right],
\end{align}
where $f$ is in (\ref{f_letters}) and $I_k$ is the index of the quantum mechanics \cite{Hwang:2016gfw}.
In the variables of the formula (\ref{A_D}) it is
\begin{align}
\label{I_k_D}
&I_k=\frac{c^k}{2^kk!}\oint\prod_{I=1}^k\frac{d\sigma_I}{2\pi i\sigma_I}
\underbrace{\prod_{I=1}^k\prod_{\pm}\frac{(1-\sigma_I^{\pm2})(p_1p_2-\sigma_I^{\pm2})}{(1-u_2\sigma_I^{\pm2})(1-p_1p_2\sigma_I^{\pm2}/u_2)}}_{\text{vector multiplet, $\sigma_I^{\pm2}$}}
\nonumber\\
&\times\underbrace{\prod_{I<J}\prod_{\pm,\pm}\frac{(1-\sigma_I^{\pm}\sigma_J^{\pm})(p_1p_2-\sigma_I^{\pm}\sigma_J^{\pm})}{(1-u_2\sigma_I^{\pm}\sigma_J^{\pm})(1-p_1p_2\sigma_I^{\pm}\sigma_J^{\pm}/u_2)}}_{\text{vector multiplet, $\sigma_I^{\pm}\sigma_J^{\pm}$}}
\underbrace{\prod_{I<J}\prod_{\pm,\pm}\frac{(u_2-p_1\sigma_I^{\pm}\sigma_J^{\pm})(u_2-p_2\sigma_I^{\pm}\sigma_J^{\pm})}{p_1p_2u_2(1-\sigma_I^{\pm}\sigma_J^{\pm}/p_1)(1-\sigma_I^{\pm}\sigma_J^{\pm}/p_2)}}_{\text{antisymmetric hypermultiplet}}
\nonumber\\
&\times\underbrace{\prod_{I=1}^k\prod_{a=1}^m\prod_{\pm}\frac{(u_2-\gamma w_a\sigma_I^{\pm})(u_2-\gamma w_a^{-1}\sigma_I^{\pm})}{p_1p_2u_2(1-w_a\sigma_I^{\pm}/\gamma)(1-w_a^{-1}\sigma_I^{\pm}/\gamma)}}_{\text{D0-D4 strings}},
\end{align}
where $\prod_{\pm}$ and $\prod_{\pm,\pm}$ are the products over the signs, which are independent in $\prod_{\pm,\pm}$, $\gamma=(p_1p_2)^{\frac12}$, and
\begin{align}
\label{c_D}
c&=-\frac{(1-p_1p_2)(u_2-p_1)(u_2-p_2)}{(1-p_1)(1-p_2)(1-u_2)(u_2-p_1p_2)}
\end{align}
comes from the zero weights of the vector multiplet and of the hypermultiplet.
The integral is the sum of the Jeffrey-Kirwan residues \cite{Benini:2013xpa,Hori:2014tda,Hwang:2014uwa,Hwang:2016gfw}, in which a factor $1-\sigma_1^{Q_1}\cdots\sigma_k^{Q_k}y$ of the denominator has the charge vector $(Q_1,\cdots,Q_k)$.
The second factor of (\ref{Z_SO}) removes the contribution of the D0-branes in the background of the O4$^-$-plane without the D4-branes.
At the point (\ref{w_D}) the factors of the D0-D4 strings of neighboring D4-branes cancel each other in the product over the signs,
and only those of the first and the last D4-branes remain, so that the factor of the D0-D4 strings for each $I$ can be replaced by
\begin{align}
\label{B_D}
\prod_{\pm}\frac{(u_2-\gamma\sigma_I^{\pm})(u_2-\gamma u_2^{1-m}\sigma_I^{\pm})}{p_1p_2u_2(1-\sigma_I^{\pm}/\gamma)(1-u_2^{1-m}\sigma_I^{\pm}/\gamma)}.
\end{align}
Hence the formula (\ref{A_D}) depends on $m$ only through $u_2^m$, as the plane partition form (\ref{A_DT}) does.
At $u_2^m=1$ the product (\ref{B_D}) is $1$, so that the instanton part is $1$.
For $k=1$ the residues at $\sigma_1=\gamma u_2^{m-1}$, $\sigma_1^2=u_2/(p_1p_2)$ and $\sigma_1^2=u_2^{-1}$ give the term of the first order in $p_3$, and the residue at $\sigma_1=\gamma$ vanishes, so that
\begin{align}
\label{Z1_D}
Z^{SO(2m)}&=1+p_3\,\frac{(1-\frac{p_1}{u_2})(1-\frac{p_2}{u_2})}{1-p_1p_2u_2^{2m-3}}\,A_{D_m}+\mathcal{O}(p_3^2).
\end{align}
For the type $A_{m-1}$ the plane partition with a single box in (\ref{Z_chain}) gives $Z_m/Z_1$ of the same form,
with $A_{D_m}$ replaced by $\frac{u_2-p_1p_2}{(1-p_1)(1-p_2)}\sum_{k=1}^{m-1}u_2^k$ and $u_2^{2m-3}$ by $u_2^{m-1}$.
In both cases the powers of $u_2$ in the sums are the exponents, and that in the denominator is $h^{\vee}-1$ with the dual Coxeter number $h^{\vee}$.

For $m=1$ the formula (\ref{A_D}) is $\PE[i_1]$, since $Z^{SO(2)}=Z_1$ \cite{Hwang:2016gfw}.
For $p_1,p_2,p_3\rightarrow0$ with $u_2$ fixed it becomes the half-BPS index $\PE[u_2^m+\sum_{j=1}^{m-1}u_2^{2j}]$,
which counts the half-BPS operators generated by the traces of the even powers of degrees $2,4,\cdots,2m-2$ and the Pfaffian of degree $m$, i.e.~by the basic invariant polynomials of $\mathfrak{so}(2m)$.
In all our evaluations (appendix \ref{app_typeD}) the formula (\ref{A_D}) has the following properties.
For $m=2$ and $m=3$ it agrees with $(\cI^{2\,\mathrm{M5}}/\cI^{1\,\mathrm{M5}})^2$ and with $\cI^{4\,\mathrm{M5}}/\cI^{1\,\mathrm{M5}}$ given by the formula (\ref{A}), in accordance with $D_2=A_1\times A_1$ and $D_3=A_3$.
It is symmetric under the permutations of $p_i$ and under $u_1\leftrightarrow u_2$, of which only $p_1\leftrightarrow p_2$ is manifest.
For $u_2=p_1$ the instanton part is trivial, and the formula becomes
\begin{align}
\label{W_D}
\cI^{D_m}\Bigr|_{u_2=p_1}&=\PE\left[\frac{p_1^m+\sum_{j=1}^{m-1}p_1^{2j}}{1-p_1}\right],
\end{align}
the vacuum character of the $\mathcal{W}$-algebra $\mathcal{W}_{\mathfrak{so}(2m)}$, which is the chiral algebra of the 6d theory of type $D_m$ \cite{Beem:2014kka} and is realized by the edge modes at the Nahm pole \cite{Cordova:2016cmu}.
For $u_1=p_3$ the prefactor is $1$, and the instanton part gives (\ref{W_D}) with $p_1$ replaced by $p_3$,
which is the unrefined index first reported in \cite{Kim:2012qf} and derived from the 5d theory on $S^5$ in \cite{Hwang:2016gfw}.

The outer automorphism $\tau$ of $D_m$ is the reflection in $O(2m)$ of the singlet of $\rho(\mathfrak{su}(2))$ in the vector representation.
The index $\cI^{D_m}_{\tau}$ with $\tau$ inserted is the half-index with the holonomy in the component of $O(2m)$ of determinant $-1$,
in which the eigenvalue of the singlet, one of the two eigenvalues $w_m^{\pm1}=1$ at the point (\ref{w_D}), is replaced by $-1$.
In the perturbative part $\tau$ acts as $-1$ on the representation of spin $m-1$, which gives the first term $u_2^{m-1}$ in (\ref{A_pert_D}).
In the instanton part the eigenvalue $-1$ of the singlet replaces the factors $(u_2-\gamma\sigma_I^{\pm})/(1-\sigma_I^{\pm}/\gamma)$ of the singlet in (\ref{B_D}) by $(u_2+\gamma\sigma_I^{\pm})/(1+\sigma_I^{\pm}/\gamma)$.
Since the factors of the vector multiplet and of the hypermultiplet depend on $\sigma_I$ only through $\sigma_I^{\pm2}$ and $\sigma_I^{\pm}\sigma_J^{\pm}$, they are invariant under $\sigma_I\rightarrow-\sigma_I$ for all $I$,
and this change of the integration variables maps the integral (\ref{I_k_D}) to that with $u_2^m$ replaced by $-u_2^m$.
Hence
\begin{align}
\label{A_D_tau}
\cI^{D_m}_{\tau}&=\cI^{D_m}\bigr|_{u_2^m\rightarrow-u_2^m},
\end{align}
where $u_2^m$ is replaced as a fugacity, i.e.~in $\PE[A_{D_m}]$ the factors $(1-x)^{\mp1}$ of the letters $x$ of the term $u_2^{m-1}$ become $(1+x)^{\mp1}$.
In particular $\tau$ acts as $-1$ on the BPS operator of the Pfaffian, whose weight is $u_2^m$.
In all our evaluations (appendix \ref{app_typeD}) $\cI^{D_2}_{\tau}$ is $\cI^{2\,\mathrm{M5}}/\cI^{1\,\mathrm{M5}}$ with all the fugacities squared,
in accordance with the exchange of the two factors of $D_2=A_1\times A_1$ by $\tau$.
The indices of the states even and odd under $\tau$ are
\begin{align}
\label{I_pm}
\cI^{D_m^{\pm}}&=\frac12\bigl(\cI^{D_m}\pm\cI^{D_m}_{\tau}\bigr),
\end{align}
and $\cI^{D_m^{+}}$ is the index of the theory in which $\tau$ is gauged.
This theory is the counterpart of the 4d $\mathcal{N}=4$ theory with the gauge group $O(2m)$, whose index is the average over the two components of $O(2m)$ and which has no Pfaffian \cite{Aharony:2016kai,Fujiwara:2023bdc}.
The formula (\ref{A_D}) counts the BPS operator of the Pfaffian and is the index of the theory in which $\tau$ is a global symmetry.
In the holographic dual $AdS_7\times S^4/\mathbb{Z}_2$ a global symmetry of the 6d theory corresponds to a gauge field in $AdS_7$.
For $\tau$ it is a 7d $\mathbb{Z}_2$ gauge field, which arises from the four-form flux of M-theory on a torsion class of $S^4/\mathbb{Z}_2=\mathbb{RP}^4$ \cite{Bonetti:2024etn}.
The theory with the global symmetry $\tau$, whose index is (\ref{A_D}), and the theory with the gauged $\tau$, whose index is $\cI^{D_m^{+}}$,
correspond to the Dirichlet and the Neumann boundary conditions of this gauge field at the boundary of $AdS_7$, respectively \cite{Bonetti:2024etn}.

\subsubsection{\texorpdfstring{Large $m$}{Large m}}
The 6d $(2,0)$ theory of type $D_m$ is holographically dual to M-theory on $AdS_7\times S^4/\mathbb{Z}_2$, where $\mathbb{Z}_2$ acts on $S^4$ as the antipodal map.
The projection keeps the Kaluza-Klein modes of the even levels \cite{Aharony:1998rm}, so that the single-particle index of the supergravity is
\begin{align}
\label{i_S4Z2}
&i^{AdS_7\times S^4/\mathbb{Z}_2}(u_1,u_2;p_1,p_2,p_3)=\sum_{k=1}^{\infty}i_{2k}
\nonumber\\
&=\frac{1}{\prod_{i=1}^3(1-p_i)}\left[\frac{\prod_{i<j}(1-p_ip_j)}{2(1-u_1)(1-u_2)}+\frac{\prod_{i<j}(1+p_ip_j)}{2(1+u_1)(1+u_2)}-1\right]
\end{align}
with $i_k$ in (\ref{ik}).
For $m\rightarrow\infty$ with $|u_2|<1$ the exponent (\ref{A_pert_D}) becomes $\frac{u_2(u_2-p_1p_2)}{(1-u_2^2)(1-p_1)(1-p_2)}$, which is the part of (\ref{i_S4Z2}) of the zeroth order in $p_3$ at fixed $u_2$.
Similarly the first order term in (\ref{Z1_D}) becomes the part of the first order.
In all our evaluations (appendix \ref{app_typeD}) we find
\begin{align}
\label{D_inf}
\cI^{D_{\infty}}&=\PE[i^{AdS_7\times S^4/\mathbb{Z}_2}].
\end{align}

\subsubsection{Codimension two defects}
\label{sec_typeD_defect}
As in section \ref{sec_codim}, we replace the principal Nahm pole by a general one, which gives the codimension two defects of the theory of type $D_m$ on $S^1\times S^3_{12}$ \cite{Chacaltana:2012zy}.
An embedding $\rho$ of $\mathfrak{su}(2)$ into $\mathfrak{so}(2m)$ is labeled by a partition of $2m$ in which each even part appears an even number of times.\footnote{
A partition with only even parts corresponds to two embeddings, which are exchanged by $\tau$.
Since $Z^{SO(2m)}$ is invariant under $w_a\rightarrow w_a^{-1}$ for each $a$, the two give the same index.}
Let $r_n$ be the number of the parts equal to $n$.
The vector representation decomposes as $\bigoplus_n\mathbb{C}^n\otimes\mathbb{C}^{r_n}$,
and the flavor symmetry, i.e.~the commutant of $\rho$, is $\prod_{n\ \mathrm{odd}}\mathfrak{so}(r_n)\times\prod_{n\ \mathrm{even}}\mathfrak{usp}(r_n)$.
Accordingly the Higgsing sets the $2m$ eigenvalues of the holonomy in the vector representation to
\begin{align}
\label{w_D_rho}
y\,u_2^{\frac{n+1-2a}{2}},\qquad a=1,\cdots,n,
\end{align}
for each $n$ and each weight $y$ of $\mathbb{C}^{r_n}$.
The weights are $y_i^{\pm1}$ with the flavor fugacities $y_i$, together with $1$ for odd $r_n$.
The eigenvalues (\ref{w_D_rho}) form $m$ pairs $w_a^{\pm1}$, which give the Coulomb branch parameters $w_a$.
Under $\rho(\mathfrak{su}(2))$ and the flavor symmetry the adjoint representation decomposes as $\mathfrak{so}(2m)=\bigoplus_kV_k\otimes R_k$,
where $V_k$ is the irreducible representation of spin $k$ of $\rho(\mathfrak{su}(2))$ and $R_k$ is the representation of the flavor symmetry which accompanies it.
Each $V_k$ contributes to the half of the perturbative part as in section \ref{sec_codim}.
We are thus led to propose that the index with the defect of type $\rho$ is
\begin{align}
\label{A_D_rho}
\cI^{D_m}_{\rho}&=\PE[A_{D_m,\rho}]\,Z^{SO(2m)}\Bigl(\fq=p_3;\,q_1=p_1,q_2=p_2;\,\kappa=\frac{u_2}{p_1p_2};\,w\Bigr),
\\
A_{D_m,\rho}&=\frac{u_2-p_1p_2}{(1-p_1)(1-p_2)}\sum_ku_2^k\,\Tr_{R_k}(y).
\end{align}
For the principal embedding $\rho=[2m-1,1]$ we have $w_a=u_2^{m-a}$ and $\sum_ku_2^k\,\Tr_{R_k}=u_2^{m-1}+\sum_{j=1}^{m-1}u_2^{2j-1}$, and (\ref{A_D_rho}) is (\ref{A_D}).

In all our evaluations (appendix \ref{app_typeD}) the formula (\ref{A_D_rho}) has the following properties.
For $m=2$ and $m=3$ the instanton partition function $Z^{SO(2m)}$ at generic $w_a$ agrees with those of type A according to $D_2=A_1\times A_1$ and $D_3=A_3$,
so that (\ref{A_D_rho}) agrees with (\ref{A_rho}) for the corresponding embeddings.
For $u_2=p_1$ the instanton part is trivial, and
\begin{align}
\label{A_D_rho_W}
\cI^{D_m}_{\rho}\Bigr|_{u_2=p_1}&=\PE\Bigl[\sum_k\frac{p_1^{k+1}}{1-p_1}\,\Tr_{R_k}(y)\Bigr],
\end{align}
which is the vacuum character of the $\mathcal{W}$-algebra $\mathcal{W}_{\mathfrak{so}(2m),f_{\rho}}$, as (\ref{A_rho_W}) for type A.
For $u_1=p_3$ the prefactor is $1$.
When the eigenvalues (\ref{w_D_rho}) are distinct except for a pair of eigenvalues $1$, the instanton part is
\begin{align}
\label{A_D_rho_semi}
\cI^{D_m}_{\rho}\Bigr|_{u_1=p_3}&=\frac{1}{(p_3;p_3)_{\infty}^m}\prod_{\alpha}\bigl(1-p_3^{k_{\alpha}}\bigr),
\end{align}
where the product is over the positive roots $\alpha$ of $\mathfrak{so}(2m)$ for which $w^{\alpha}=u_2^{k_{\alpha}}$ with a positive integer $k_{\alpha}$ at generic $y_i$.
This is the counterpart of (\ref{A_rho_semi}), and for the principal embedding it is (\ref{W_D}) with $p_1$ replaced by $p_3$.

For the maximal defect $\rho=[1^{2m}]$ the flavor symmetry is $\mathfrak{so}(2m)$, the Coulomb branch parameters $w_a=y_a$ are not frozen and $R_0$ is the adjoint representation.
Then (\ref{A_D_rho}) is the Dirichlet half-index, (\ref{A_D_rho_W}) is the vacuum character $\PE[\frac{p_1}{1-p_1}\chi_{\mathrm{adj}}(y)]$ of the affine Kac-Moody algebra $\widehat{\mathfrak{so}}(2m)$,
and (\ref{A_D_rho_semi}) is $1/(p_3;p_3)_{\infty}^m$.
For $\rho=[3,1^{2m-3}]$ the flavor symmetry is $\mathfrak{so}(2m-3)$, $w=(u_2,y_1,\cdots,y_{m-2},1)$ and
\begin{align}
\sum_ku_2^k\,\Tr_{R_k}(y)&=u_2\bigl(1+\chi_{\mathrm{vec}}(y)\bigr)+\chi_{\mathrm{adj}}(y),
\end{align}
with the characters of the vector and adjoint representations of $\mathfrak{so}(2m-3)$.
Then (\ref{A_D_rho_W}) has $2m-2$ generators of dimension $2$ and the currents of the flavor symmetry, and (\ref{A_D_rho_semi}) is $(1-p_3)^2/(p_3;p_3)_{\infty}^m$.

\section{M2-brane giant graviton expansion}
\label{sec_inverse}
\label{sec_inv_statement}
In this section we study the giant graviton expansions of the M5-brane indices in terms of the M2-brane giant gravitons, which we call the \textit{M2-brane giant graviton expansions}.

The 6d $(2,0)$ theory on $m$ M5-branes is holographically dual to M-theory on $AdS_7\times S^4$,
and its giant gravitons are M2-branes wrapping $S^2\subset S^4$ \cite{McGreevy:2000cw,Arai:2020uwd,Beccaria:2023sph}.
The world-volume theory of $N$ coincident M2-brane giant gravitons is the M2-brane SCFT,
so that the index of the 6d theory is expected to admit the giant graviton expansion
whose coefficients are the full indices $\cI^{N\,\mathrm{M2}}$ with the fugacities changed appropriately \cite{Arai:2020uwd,Imamura:2022aua}.
For the M5-brane indices $\cI^{m\,\mathrm{M5}}$ in the M5-brane giant graviton expansions (\ref{GG}) this expansion takes the form
\begin{align}
\label{inv}
\frac{\cI^{m\,\mathrm{M5}}(u_1,u_2;p_1,p_2,p_3)}{\cI^{\infty\,\mathrm{M5}}(u_1,u_2;p_1,p_2,p_3)}
&=\sum_{N=0}^{\infty}u_1^{mN}\,\widehat{\cI}^{N\,\mathrm{M2}}(u_1;p_1,p_2,p_3),
\\
\widehat{\cI}^{N\,\mathrm{M2}}(u_1;p_1,p_2,p_3)&=\cI^{N\,\mathrm{M2}}\bigl(x_1=p_1,\,x_2=p_2,\,x_3=p_3,\,x_4=u_1^{-1}\bigr),
\end{align}
where $\cI^{\infty\,\mathrm{M5}}=\PE[i^{AdS_7\times S^4}]$ and $q=x_1x_2x_3x_4=u_2$.
Namely, the M5-brane index is expanded in terms of the M2-brane giant gravitons in the background of the $m$ M5-branes.
Each M2-brane giant graviton carries the weight $u_1^m$,
and the coefficient $\widehat{\cI}^{N\,\mathrm{M2}}$ of the term with $N$ M2-brane giant gravitons is the full index of the $U(N)$ ADHM theory with one flavor after the change of variables.
The relation between the variables is the same as in the Coulomb branch expansion (\ref{GG}) with $a=4$.

The expansion (\ref{inv}) is understood as an identity of formal series as in section \ref{sec_GGdef}.
We first expand both sides in $p_1$, $p_2$ and $p_3$.
At each order the coefficients of $\cI^{N\,\mathrm{M2}}$ are rational functions of $x_4$, which are continued to $x_4=u_1^{-1}$ and expanded in $u_1$.
In all our evaluations only finitely many $N$ contribute to each order (appendix \ref{app_inv}).

For $m=0$ and $m=1$ the left-hand side of (\ref{inv}) is $\PE[-i^{AdS_7\times S^4}]$ and $\PE[i_1-i^{AdS_7\times S^4}]$,
so that (\ref{inv}) becomes a relation between the full indices of the M2-branes, the supergravity index and the index of the free tensor multiplet,
which does not involve the formulas of section \ref{sec_M5}.
For $m=0$ we have $\cI^{0\,\mathrm{M5}}=1$ and (\ref{inv}) is the sum rule
\begin{align}
\label{inv_sum}
\sum_{N=0}^{\infty}\widehat{\cI}^{N\,\mathrm{M2}}(u_1;p_1,p_2,p_3)&=\frac{1}{\cI^{\infty\,\mathrm{M5}}}=\PE[-i^{AdS_7\times S^4}].
\end{align}
It is the counterpart of the sum rule (\ref{GG_sum}) for the M5-brane giant graviton expansion.
The cases $m=0$ and $m=1$ are non-trivial predictions of the M2-brane giant graviton expansion, which hold in all our evaluations (appendix \ref{app_inv}).

We discuss the special limits in which (\ref{inv}) holds exactly in section \ref{sec_inv_exact}
and propose a formula for the grand canonical index of the M2-branes in section \ref{sec_inv_gc}.
We then study the expansions for the theories of type D in section \ref{sec_inv_typeD}
and relate the supergravity indices on $AdS_4\times S^7$ and on $AdS_7\times S^4$ through the index of the 11d supergravity on $\mathbb{C}^5$ in section \ref{sec_sugra_C5}, where we also treat the theories of type D.

\subsection{Special limits}
\label{sec_inv_exact}
\label{sec_inv_test}
We present the limits in which both sides of (\ref{inv}) are known in closed form and (\ref{inv}) holds exactly.

\subsubsection{Half-BPS limit}
\label{sec_inv_halfBPS}
At $p_i=0$ we have $\cI^{m\,\mathrm{M5}}=1/(u_1;u_1)_m$ and $\cI^{N\,\mathrm{M2}}=1/(x_4;x_4)_N$, and (\ref{inv}) is Euler's identity
\begin{align}
\label{Euler}
\prod_{i=m+1}^{\infty}(1-u_1^i)&=\sum_{N=0}^{\infty}\frac{(-1)^Nu_1^{mN+\frac{N(N+1)}{2}}}{(u_1;u_1)_N}.
\end{align}
The term with $N=1$ is $-u_1^{m+1}/(1-u_1)$, whose leading term $-u_1^{m+1}$ corresponds to the generator of degree $m+1$ of the half-BPS index, which is absent for $m$ M5-branes.
This identity is also the giant graviton expansion of the half-BPS index of the 4d $\mathcal{N}=4$ $U(m)$ super Yang-Mills theory, which was derived in \cite{Eleftheriou:2023jxr} from the maximal D3-brane giant gravitons in $AdS_5\times S^5$ and argued there to take the same form for the M2-brane giant gravitons in $AdS_7\times S^4$.

\subsubsection{Refined twisted limit}
\label{sec_inv_analytic}
More generally, (\ref{inv}) holds at $p_3=0$, where $\cI^{m\,\mathrm{M5}}$ is given by the formula (\ref{M5_p3zero}).
By the generating function (\ref{solvable}) with $x_3\leftrightarrow x_4$, the generating function of $\cI^{N\,\mathrm{M2}}$ at $x_3=0$ is
$\PE[\Lambda g]$ with $g=\frac{1-x_1x_2x_4}{(1-x_1)(1-x_2)(1-x_4)}$.
For $x_4=u_1^{-1}$ we have $g=-\frac{u_1(1-p_1p_2/u_1)}{(1-u_1)(1-p_1)(1-p_2)}$, so that
\begin{align}
\sum_{N=0}^{\infty}u_1^{mN}\,\widehat{\cI}^{N\,\mathrm{M2}}\Bigr|_{p_3=0}
&=\PE\left[-\frac{u_1^{m+1}(1-p_1p_2/u_1)}{(1-u_1)(1-p_1)(1-p_2)}\right]
\nonumber\\
&=\PE\left[-\sum_{i=m+1}^{\infty}\frac{u_1^i-u_1^{i-1}p_1p_2}{(1-p_1)(1-p_2)}\right],
\end{align}
which is $\cI^{m\,\mathrm{M5}}/\cI^{\infty\,\mathrm{M5}}$ at $p_3=0$ by the formula (\ref{M5_p3zero}).
Namely the sum over the Kaluza-Klein modes with $i>m$ and the continuation of the geometric series $\frac{1}{1-x_4}$ in $g$ give the same function.
In the twisted limit $p_2=p_3=0$ it is the M2-brane giant graviton expansion of the indices (\ref{M5_quarter}), which appear in the M5-brane giant graviton expansion of the Higgs index.

Both sides of (\ref{inv}) are symmetric under the permutations of $p_i$,
which are those of $x_1$, $x_2$ and $x_3$ for $\cI^{N\,\mathrm{M2}}$ and those of the rotations of $\mathbb{C}^3\supset S^5$ for $\cI^{m\,\mathrm{M5}}$.
Hence (\ref{inv}) holds for all the monomials which are not divisible by $p_1p_2p_3$.
For the formula (\ref{A}) this uses its symmetry under the permutations of $p_i$ (section \ref{sec_crystal_lim}).
The non-trivial part of (\ref{inv}) is therefore the part divisible by $e_3(\mathbf{p})=p_1p_2p_3$.
In all our evaluations (appendix \ref{app_inv}) this part of (\ref{inv}) holds as well.

\subsection{Grand canonical index of the M2-branes}
\label{sec_inv_dt}
\label{sec_inv_gc}
By the expansion (\ref{inv}) the ratios $\cI^{m\,\mathrm{M5}}/\cI^{\infty\,\mathrm{M5}}$ for all $m$ are the values at $\Lambda=u_1^m$ of a single function,
the grand canonical index $\sum_N\Lambda^N\widehat{\cI}^{N\,\mathrm{M2}}$ of the M2-brane giant gravitons.
It is related to the grand canonical index of the M2-branes as follows.
Assuming that the expansion (\ref{GG}) holds for all $N\ge0$, we have
\begin{align}
\label{residue}
\sum_{N=0}^{\infty}\Lambda^N\frac{\cI^{N\,\mathrm{M2}}}{\cI^{\infty\,\mathrm{M2}}}
&=\sum_{m=0}^{\infty}\frac{\cI^{m\,\mathrm{M5}}\bigl(x_a^{-1},q;\,(x_b)_{b\neq a}\bigr)}{1-\Lambda x_a^m},
\end{align}
so that the M5-brane index is, up to a factor, the residue of the grand canonical index of the M2-branes at $\Lambda=x_a^{-m}$,
as in the contour argument of \cite{Gaiotto:2021xce} and in the relation proposed in \cite{Chen:2026fpe}.

The plane partition form (\ref{A_DT}) gives such a function explicitly.
Since $\cI^{\infty\,\mathrm{M5}}$ is (\ref{A_DT}) at $u_2^m=0$, the ratio $\cI^{m\,\mathrm{M5}}/\cI^{\infty\,\mathrm{M5}}$ depends on $m$ only through $u_2^m$,
and the coefficients of its expansion in powers of $u_2^m$ do not depend on $m$.
The expansion is understood order by order in $u_1$.
With $u_2^m$ replaced by $\Lambda$, at the order $u_1^n$ the sum over the plane partitions in (\ref{A_DT}) is a rational function of $\Lambda$ whose poles can only be at $\Lambda=u_2^{k+1}/(p_1^{i+1}p_2^{j+1})$ with $i+j+k<n$,
so that for $|p_1|,|p_2|,|u_2|<1$ its expansion in powers of $\Lambda$ converges at $\Lambda=u_2^m$ for $m\ge n$.
By the symmetry of $\cI^{m\,\mathrm{M5}}$ under $u_1\leftrightarrow u_2$, which for the formula (\ref{A}) we assume (section \ref{sec_crystal_lim}), the expansion (\ref{inv}) also holds with $u_1$ and $u_2$ exchanged,
\begin{align}
\label{inv_exch}
\frac{\cI^{m\,\mathrm{M5}}(u_1,u_2;p_1,p_2,p_3)}{\cI^{\infty\,\mathrm{M5}}(u_1,u_2;p_1,p_2,p_3)}
&=\sum_{N=0}^{\infty}u_2^{mN}\,\cI^{N\,\mathrm{M2}}\bigl(x_1=p_1,\,x_2=p_2,\,x_3=p_3,\,x_4=u_2^{-1}\bigr),
\end{align}
in which $q=x_1x_2x_3x_4=u_1$ and which corresponds to the M2-brane giant gravitons wrapping the other two-sphere in $S^4$.
We do not consider the expansions with both types of the giant gravitons.

In the variables
\begin{align}
\label{dict_exch}
\Lambda&=u_2^m,&(t_1,t_2,t_3)&=(x_1,x_2,x_4)=(p_1,p_2,u_2^{-1}),&q&=u_1,
\end{align}
the left-hand side of (\ref{inv_exch}) is given by the plane partition form (\ref{A_DT}).
Since
\begin{align}
\frac{1-t_1t_2t_3}{(1-t_1)(1-t_2)(1-t_3)}&=-\frac{u_2-p_1p_2}{(1-u_2)(1-p_1)(1-p_2)},
\nonumber
\end{align}
the prefactor of (\ref{A_DT}) is $\PE[(\Lambda-1)\frac{1-t_1t_2t_3}{(1-t_1)(1-t_2)(1-t_3)}]$, its products over the boxes are
\begin{align}
\prod_{(i,j,k)\in\pi}\frac{1-\Lambda t_1^it_2^jt_3^k}{1-\Lambda t_1^{i+1}t_2^{j+1}t_3^{k+1}},
\nonumber
\end{align}
and its value at $\Lambda=0$ is $\cI^{\infty\,\mathrm{M5}}=\PE[-\frac{1-t_1t_2t_3}{(1-t_1)(1-t_2)(1-t_3)}]\,Z_{\mathrm{DT}}(q;t)$ by the definition (\ref{Z_DT}).
Hence the M2-brane giant graviton expansion (\ref{inv_exch}) of (\ref{A}) is equivalent to the following formula for the full indices of the M2-branes.
We conjecture that the grand canonical index of the M2-branes is
\begin{align}
\label{M2_DT}
&\sum_{N=0}^{\infty}\Lambda^N\,\cI^{N\,\mathrm{M2}}(x_1,x_2,x_3,x_4)
\nonumber\\
&=\underbrace{\PE\left[\frac{\Lambda(1-x_1x_2x_4)}{(1-x_1)(1-x_2)(1-x_4)}\right]}_{\text{M2-branes at $x_3=0$}}
\,\underbrace{\PE\left[\frac{x_3(1-x_1x_2)(1-x_1x_4)(1-x_2x_4)}{(1-q)(1-x_3)(1-x_1)(1-x_2)(1-x_4)}\right]}_{1/Z_{\mathrm{DT}}(q;\,x_1,x_2,x_4)}
\nonumber\\
&\times\underbrace{\sum_{\pi}q^{|\pi|}\,W_{\pi}(x_1,x_2,x_4)\prod_{(i,j,k)\in\pi}\frac{1-\Lambda x_1^ix_2^jx_4^k}{1-\Lambda x_1^{i+1}x_2^{j+1}x_4^{k+1}}}_{\text{plane partitions}},
\end{align}
where $q=x_1x_2x_3x_4$.
It is understood as an identity of formal series in $x_3$ and $\Lambda$, whose coefficients are rational functions of $(x_1,x_2,x_4)$.

The first factor is the grand canonical index in the symmetric product limit (\ref{solvable}) with $x_3$ and $x_4$ exchanged,
and the second factor is $1/Z_{\mathrm{DT}}$ by Nekrasov's formula (\ref{Z_DT}).
At $\Lambda=1$ the sum of the exponents of the first two factors is $i^{AdS_4\times S^7}+1$ with the single-particle index $i^{AdS_4\times S^7}$ of the supergravity in (\ref{I_inf}).
For $x_3\rightarrow0$ the second factor becomes $1$ and only the empty plane partition contributes, so that (\ref{M2_DT}) reduces to the first factor.
Near $\Lambda=x_4^{-m}$ with $m\ge0$ the formula (\ref{M2_DT}) behaves as $C_m/(1-\Lambda x_4^m)$, where at each order in $q$ only the plane partitions of height at most $m$ contribute to $C_m$.
By Nekrasov's formula (\ref{Z_DT}) and the identity (\ref{Z_chain}), $C_m$ is the supergravity index $\cI^{\infty\,\mathrm{M2}}$ times the formula (\ref{A}) with $(u_1,u_2)=(q,x_4^{-1})$ and $(p_1,p_2,p_3)=(x_1,x_2,x_3)$, i.e.~with $u_1$ and $u_2$ exchanged with respect to the Coulomb branch expansion.
Hence these poles agree with the relation (\ref{residue}) for $a=4$ if (\ref{A}) is symmetric under $u_1\leftrightarrow u_2$, which holds in all our evaluations (appendix \ref{app_KKKL}).
For $m=0$ and $m=1$, for which (\ref{A}) is $1$ and $\PE[i_1]$, they agree exactly (appendix \ref{app_gc}).

Combining the first factor with the product over the boxes, we find the index of $N$ M2-branes as a sum over the plane partitions,
\begin{align}
\label{M2_DT_N}
&\cI^{N\,\mathrm{M2}}(x_1,x_2,x_3,x_4)
=\frac{1}{Z_{\mathrm{DT}}(q;\,x_1,x_2,x_4)}\sum_{\pi}q^{|\pi|}\,W_{\pi}(x_1,x_2,x_4)
\nonumber\\
&\times\PE\left[\Lambda(1-x_1x_2x_4)\Bigl(\frac{1}{(1-x_1)(1-x_2)(1-x_4)}-\sum_{(i,j,k)\in\pi}x_1^ix_2^jx_4^k\Bigr)\right]\Bigr|_{\Lambda^N},
\end{align}
with the coefficient $|_{\Lambda^N}$ of $\Lambda^N$ as in (\ref{sym_LambdaN}).

Since $q^{|\pi|}(x_1x_2x_4)^{-|\pi|}=x_3^{|\pi|}$, the fugacity $x_3$ enters the summand only through the factor $x_3^{|\pi|}$ of $q^{|\pi|}W_{\pi}(x_1,x_2,x_4)$ in (\ref{W_def}), i.e.~$x_3$ counts the boxes.
Hence the equivariant parameters of the weights $W_{\pi}$ in (\ref{M2_DT}) are $t=(x_1,x_2,x_4)$, the weights of the planes $z_1$, $z_2$ and $z_4$.
In the Coulomb branch expansion, i.e.~for (\ref{A_DT}) with the identification (\ref{var_M5}) for $a=4$, they are instead $t=(p_1,p_2,u_2^{-1})=(x_1,x_2,q^{-1})$,
the weights of the planes $z_1$ and $z_2$ and of the plane along the M2-branes, along which the D6-brane of the Type IIA description of the ADHM theory extends (section \ref{sec_three}).
The two sets of the equivariant parameters are related by $u_1\leftrightarrow u_2$, which maps the circle $P=J_{56}+R_{12}$ of (\ref{A}) to $J_{56}+R_{34}$,
the rotation of $z_3$ and of the plane along the M2-branes, whose fixed locus is spanned by $z_1$, $z_2$ and $z_4$.
Since this circle rotates the plane along the M2-branes, it is not the M-theory circle of a description of the M2-branes (section \ref{sec_circles}),
so that its fixed locus spanned by $z_1$, $z_2$ and $z_4$ is not a D6-brane of a Type IIA description of the M2-branes.

In (\ref{M2_DT}) the permutations of $x_1$, $x_2$ and $x_4$ are manifest, including $x_1\leftrightarrow x_4$, which is not manifest in (\ref{mono_form}).
The symmetry under $x_3\leftrightarrow x_4$, which is manifest in (\ref{mono_form}), is not manifest in (\ref{M2_DT}), but it holds in all our evaluations (appendix \ref{app_gc}).
In (\ref{M2_DT}) the sum over the plane partitions replaces the integral over $U(N)$ and the sum over the fluxes,
and the expansion in $\Lambda$ gives the indices for all $N$ at once.
In all our evaluations (appendix \ref{app_gc}) the formula (\ref{M2_DT_N}) reproduces the full indices of the M2-branes, and in the Coulomb limit $x_1,x_2\rightarrow0$ and in the symmetric product limit $x_4\rightarrow0$ the formula (\ref{M2_DT}) reproduces the grand canonical Coulomb index and the generating function (\ref{solvable}).

\subsection{Theories of type D}
\label{sec_inv_typeD}
We next consider the M2-brane giant graviton expansion of the index (\ref{A_D}) of the 6d $(2,0)$ theory of type $D_m$.
Since the formula (\ref{A_D}) depends on $m$ only through $u_2^m$, the ratio $\cI^{D_m}/\cI^{D_{\infty}}$ is a series in $u_2^m$ whose coefficients do not depend on $m$, as in the expansion (\ref{inv_exch}).
Its first term is of the order $u_2^m$, which is the weight of the BPS operator of the Pfaffian.
This operator is dual to an M2-brane wrapped on $\mathbb{RP}^2\subset S^4/\mathbb{Z}_2$ \cite{Ahn:1998qe,Bonetti:2024etn},
as the Pfaffian of the 4d $\mathcal{N}=4$ $SO(2m)$ gauge theory is dual to a D3-brane wrapped on $\mathbb{RP}^3\subset S^5/\mathbb{Z}_2$ \cite{Witten:1998xy}, which contributes to the giant graviton expansion of its index \cite{Fujiwara:2023bdc}.
In all our evaluations (appendix \ref{app_typeD}) we find
\begin{align}
\label{RP2}
\frac{\cI^{D_m}}{\cI^{D_{\infty}}}&=1+u_2^m\,\cI^{1\,\mathbb{RP}^2}+\mathcal{O}(u_2^{2m}),
\\
\label{I_RP2}
\cI^{1\,\mathbb{RP}^2}&=\PE\Bigl[\sum_{a=1}^{3}\frac{x_a-qx_a^{-1}}{1-q^2}+\frac{qx_4-q^2x_4^{-1}}{1-q^2}\Bigr]
=\frac{(q^2x_4^{-1};q^2)_{\infty}}{(qx_4;q^2)_{\infty}}\prod_{a=1}^{3}\frac{(qx_a^{-1};q^2)_{\infty}}{(x_a;q^2)_{\infty}},
\end{align}
where $(x_1,x_2,x_3,x_4)=(p_1,p_2,p_3,u_2^{-1})$, so that $q=x_1x_2x_3x_4=u_1$.
The index (\ref{I1}) of a single M2-brane, which is the coefficient of $u_2^m$ in (\ref{inv_exch}), has the letters $x_aq^n$ and $-x_a^{-1}q^{n+1}$ with $n\ge0$.
Of these, the index (\ref{I_RP2}) keeps those with even $n$ for $a=1,2,3$ and those with odd $n$ for $a=4$.
We interpret $\cI^{1\,\mathbb{RP}^2}$ as the index of the M2-brane wrapped on $\mathbb{RP}^2$.
The antipodal map of $S^4$ acts on the two-sphere wrapped by the M2-brane as the antipodal map, which gives the sign $(-1)^n$ to the letters with $n$ derivatives,
and it reflects the plane $z_4$ transverse to the M2-brane in $S^4$.
Accordingly $\cI^{1\,\mathbb{RP}^2}$ has the form of the index on $S^1\times\mathbb{RP}^2$ of four free chiral multiplets \cite{Tanaka:2014oda},
of which the one for $z_4$ has the holonomy $-1$ along the non-contractible cycle.
In the half-BPS limit $p_i\rightarrow0$ with $u_2$ fixed we have $\cI^{1\,\mathbb{RP}^2}=1$, while the ratio is $(1+u_2^m)\prod_{j=m+1}^{\infty}(1-u_2^{2j})$.

The M2-brane wrapped on $\mathbb{RP}^2$ is odd under $\tau$, as the BPS operator of the Pfaffian.
By the relation (\ref{A_D_tau}) the ratios $\cI^{D_m^{\pm}}/\cI^{D_{\infty}}$ are the parts of even and odd order in $u_2^m$ of the ratio in (\ref{RP2}).
Hence the index of the theory with the gauged $\tau$ receives contributions only from even numbers of the M2-branes on $\mathbb{RP}^2$,
as that of the 4d theory with the gauge group $O(2N)$ does only from the D3-brane giant gravitons of even wrapping numbers \cite{Fujiwara:2023bdc}.

As in section \ref{sec_inv_gc}, we regard the ratio $\cI^{D_m}/\cI^{D_{\infty}}$ with $u_2^m$ replaced by $\Lambda$ as a grand canonical index $\sum_N\Lambda^N\cI^{N\,\mathbb{RP}^2}$.
We interpret $\cI^{N\,\mathbb{RP}^2}$ as the index on $S^1\times\mathbb{RP}^2$ of $N$ M2-branes, in which the plane $z_4$ has the holonomy $-1$ along the non-contractible cycle.
In the variables of (\ref{I_RP2}) this grand canonical index is
\begin{align}
\label{GC_RP2}
\sum_{N=0}^{\infty}\Lambda^N\cI^{N\,\mathbb{RP}^2}
&=\PE\left[\frac{1-x_1x_2x_4}{(1-x_1)(1-x_2)}\Bigl(\Lambda+\frac{\Lambda^2x_4^2}{1-x_4^2}\Bigr)\right]
\frac{Z^{SO(2m)}|_{u_2^m=\Lambda}}{Z^{SO(2m)}|_{u_2^m=0}},
\end{align}
where $Z^{SO(2m)}$ in (\ref{A_D}), which depends on $m$ only through $u_2^m$, is evaluated at $p_i=x_i$ and $u_2=x_4^{-1}$.
The pole of the grand canonical index (\ref{GC_RP2}) at $\Lambda=1$ comes from the term $\Lambda$ in the exponent.
Since $Z^{SO(2m)}|_{u_2^m=1}=1$ (section \ref{sec_typeD}), the residue at $\Lambda=1$ and the large $m$ limit (\ref{D_inf}) give the large $N$ limit
\begin{align}
\label{I_inf_RP2}
\cI^{\infty\,\mathbb{RP}^2}&=\PE\bigl[-1-i^{AdS_7\times S^4/\mathbb{Z}_2}\bigl(x_4^{-1},q;\,x_1,x_2,x_3\bigr)\bigr],
\end{align}
as the residue of (\ref{M2_DT}) at $\Lambda=1$ gives $\cI^{\infty\,\mathrm{M2}}$.
Here $i^{AdS_7\times S^4/\mathbb{Z}_2}$ is the rational function (\ref{i_S4Z2}), and the exponent is expanded in powers of $x_a$.
Expanded in $x_1$ and $x_2$, the grand canonical index (\ref{GC_RP2}) has the other poles at $\Lambda=\pm x_4^{-m}$ with $m\ge1$.
They come from the terms $\Lambda^2x_4^{2m}$ in its exponent, which arise from the truncation of the sum in (\ref{A_pert_D}) at $j=m-1$.
Assuming the symmetry of (\ref{A_D}) under $u_1\leftrightarrow u_2$, which holds in all our evaluations (appendix \ref{app_typeD}), the residues at $\Lambda=x_4^{-m}$ and $\Lambda=-x_4^{-m}$ give $\cI^{D_m}$ and $\cI^{D_m}_{\tau}$ in the variables (\ref{var_M5}) for $a=4$, each with the factor $\frac12$.
Assuming that (\ref{GC_RP2}) is the sum over its poles as in (\ref{residue}), we obtain the M5-brane giant graviton expansion
\begin{align}
\label{GG_RP2}
\frac{\cI^{N\,\mathbb{RP}^2}}{\cI^{\infty\,\mathbb{RP}^2}}&=1+\sum_{m=1}^{\infty}x_4^{mN}\,\cI^{D_m^{\pm}}\bigl(x_4^{-1},q;\,x_1,x_2,x_3\bigr),&(-1)^N&=\pm1,
\end{align}
with $\cI^{D_m^{\pm}}$ in (\ref{I_pm}), i.e.~$\cI^{D_m^{+}}$ for even $N$ and $\cI^{D_m^{-}}$ for odd $N$.
In all our evaluations (appendix \ref{app_fwd}) the expansion (\ref{GG_RP2}) holds for $N\le4$, where $\cI^{N\,\mathbb{RP}^2}$ is given by (\ref{I_RP2}) for $N=1$ and by (\ref{GC_RP2}) for $N=2,3,4$.
Their expansions for $N\le4$ (appendix \ref{app_fwd}) can be compared with the indices on $S^1\times\mathbb{RP}^2$ computed by localization \cite{Tanaka:2014oda}.

In the description of the M2-branes the $\mathbb{Z}_2$ is the antipodal map of $S^2$ combined with the reflection of the plane $z_4$.
Extended to $AdS_4$ it fixes the center, so that the M5-brane giant gravitons wrapping $z_4=0$ lie on its fixed locus,
where the space transverse to them is $\mathbb{R}^5/\mathbb{Z}_2$ as for the 6d $(2,0)$ theory of type $D_m$.
By the expansion (\ref{GG_RP2}) they carry the states of this theory whose sign under $\tau$ is $(-1)^N$.
For even $N$ these are the states of the theory with the gauged $\tau$, as the D3-brane giant gravitons on the O3-plane carry the gauge group $O(m)$ \cite{Fujiwara:2023bdc}.

\subsection{\texorpdfstring{Supergravity indices and the index on $\mathbb{C}^5$}{Supergravity indices and the index on C5}}
\label{sec_sugra_C5}
The sum rules (\ref{GG_sum}) and (\ref{inv_sum}) relate the indices of the branes to the supergravity index of the other background.
In this subsection we relate the two supergravity indices to each other and do the same for the theories of type D.

\subsubsection{\texorpdfstring{Index of the 11d supergravity on $\mathbb{C}^5$}{Index of the 11d supergravity on C5}}
Consider the 11d supergravity on $S^1\times\mathbb{C}^5$, in which the five planes of $\mathbb{C}^5$ are rotated with the weights $t_1,\cdots,t_5$ around $S^1$, where $\prod_{i=1}^5t_i=1$ so that a supercharge is preserved.
The single-particle index of its fields is \cite{Nekrasov:2014nea}
\begin{align}
\label{f_C5}
i^{\mathbb{C}^5}(t)&=\frac{\sum_{i=1}^5(t_i-t_i^{-1})}{\prod_{i=1}^5(1-t_i)},
\end{align}
which is a rational function symmetric under the permutations of $t_i$.\footnote{
The index (\ref{f_C5}) was obtained in \cite{Nekrasov:2014nea} from the linearized fields of the supergravity, i.e.~the metric, the three-form and the gravitino modulo the gauge transformations.
On the Calabi-Yau fivefold $\mathbb{C}^5$ their character reduces by the Dolbeault complex to the holomorphic Euler characteristic $\chi(\mathbb{C}^5,T^*\mathbb{C}^5-T\mathbb{C}^5)$.}
It is defined without reference to any brane.
The twisted 11d supergravity on $\mathbb{R}\times\mathbb{C}^5$ and its fields on the complement of the M2-branes or of the M5-branes are studied in \cite{Raghavendran:2021qbh}.
For the single-particle indices (\ref{iAdS7}) and (\ref{I_inf}) of the supergravity on $AdS_7\times S^4$ and on $AdS_4\times S^7$ we find
\begin{align}
\label{sugra_5}
i^{AdS_7\times S^4}(u_1,u_2;p_1,p_2,p_3)&=i^{\mathbb{C}^5}(p_1,p_2,p_3,u_1^{-1},u_2^{-1}),
\\
\label{sugra_5b}
i^{AdS_4\times S^7}(x_1,x_2,x_3,x_4)+1&=-i^{\mathbb{C}^5}(x_1,x_2,x_3,x_4,q^{-1}).
\end{align}
For the M5-branes the five planes are the three planes along them, with the weights $p_i$, and two planes transverse to them, which are rotated by $R_{12}$ and $R_{34}$.
For the M2-branes they are the four planes $z_a$ transverse to them and the plane along them, which is rotated by $J$.
Since the M5-branes and the M2-branes are six- and three-dimensional, $S^1$ is transverse to the M5-branes and along the M2-branes.
With the identification (\ref{var_M5}) for the giant gravitons wrapping $z_a=0$ the two sets of weights coincide.
They are the weights $x_b$ with $b\neq a$ of the three planes along the giant gravitons, the weight $x_a$ of the plane $z_a$, which is transverse to both the M2-branes and the giant gravitons, and the weight $q^{-1}$ of the plane of $AdS_4$ rotated by $J$.
Hence
\begin{align}
\label{sugra_rel}
i^{AdS_7\times S^4}\bigl(x_a^{-1},q;(x_b)_{b\neq a}\bigr)&=-1-i^{AdS_4\times S^7}(x_1,x_2,x_3,x_4)
\end{align}
as rational functions.
Since $\prod_it_i=1$, the function $i^{\mathbb{C}^5}$ is invariant under the inversion $t_i\rightarrow t_i^{-1}$ of all the weights, which exchanges the weights inside and outside the unit circle.
Hence, up to the permutations of $t_i$, its expansions in the regions $|t_i|\neq1$ are of two types, with four or one of the weights inside the unit circle and with three or two of them.
The supergravity indices in (\ref{sugra_5}) and (\ref{sugra_5b}) are the expansions in the regions of the second and the first types, respectively.
While (\ref{sugra_5}) is a specialization of the index (\ref{f_C5}), (\ref{sugra_5b}) contains the opposite sign and the term $1$, which we now explain.

\subsubsection{Towers of modes}
The two sides of the relation (\ref{sugra_rel}) are expanded in different regions.
The supergravity index on $AdS_4\times S^7$ is a series in $x_a$, i.e.~it is expanded for $|x_a|<1$,
while that on $AdS_7\times S^4$ is a series in $u_1=x_a^{-1}$, i.e.~it is expanded for $|x_a|>1$.
The regions of the other weights are the same.
Thus $i^{AdS_7\times S^4}$ and $-1-i^{AdS_4\times S^7}$ are the expansions of the same rational function in the two regions of the weight of the plane $z_a$.

The simplest example is the half-BPS limit $x_b\rightarrow0$ for $b\neq a$, in which only the plane $z_a$ remains and $u_2=q\rightarrow0$.
Then the single-particle index (\ref{iAdS7}) gives
\begin{align}
\label{halfBPS7}
i^{AdS_7\times S^4}&=\frac{u_1}{1-u_1}=u_1+u_1^2+\cdots,
\end{align}
which counts the half-BPS gravitons on $AdS_7\times S^4$.
With $u_1=x_a^{-1}$ their charges under the rotation of the plane $z_a$ are $k\le-1$, and (\ref{halfBPS7}) becomes
\begin{align}
\label{geom_out}
i^{AdS_7\times S^4}\bigr|_{u_1=x_a^{-1}}&=-\frac{1}{1-x_a}=\sum_{k\le-1}x_a^k\qquad(|x_a|>1),
\end{align}
i.e.~the rational function $-1/(1-x_a)$ expanded for $|x_a|>1$.
On the other hand the single-particle index in (\ref{I_inf}) gives
\begin{align}
\label{geom_in}
i^{AdS_4\times S^7}+1&=\frac{1}{1-x_a}=\sum_{k\ge0}x_a^k\qquad(|x_a|<1),
\end{align}
which counts the half-BPS gravitons on $AdS_4\times S^7$ with the charges $k\ge1$ together with the term $1$ for $k=0$.
As rational functions the two indices (\ref{geom_out}) and (\ref{geom_in}) differ only by the sign, which is (\ref{sugra_rel}) in this limit.
Namely the minus sign in (\ref{sugra_rel}) is that of the continuation of the geometric series, and the two towers of bosonic modes, with the charges $k\le-1$ on $AdS_7\times S^4$ and $k\ge0$ on $AdS_4\times S^7$, together cover all the charges $k\in\mathbb{Z}$ once.
The dependence of the expansions on the region of $x_a$ is analogous to the chamber dependence of the equivariant indices on non-compact spaces, which the character $1/(1-x_a)$ in (\ref{geom_out}) and (\ref{geom_in}) also shows
(see \cite{Gaiotto:2021xce,Lee:2022vig} for the analytic continuation of the indices of the giant gravitons).

The same holds at every order in $x_b$.
With the identification (\ref{var_M5}), in which $\mathbf{p}=(x_b)_{b\neq a}$, the index (\ref{iAdS7}) is
\begin{align}
\label{sugra_pole7}
i^{AdS_7\times S^4}&=\frac{u_1+u_2-e_2(\mathbf{p})+e_1(\mathbf{p})e_3(\mathbf{p})-e_3(\mathbf{p})(u_1+u_2)}{(1-u_1)(1-u_2)\prod_{b\neq a}(1-x_b)},
\end{align}
where $u_2=e_3(\mathbf{p})u_1^{-1}$ with the elementary symmetric polynomials $e_k(\mathbf{p})$ in (\ref{e_def}).
At each order in $x_b$ the numerator and the factor $1/(1-u_2)$ are Laurent polynomials in $u_1$, since $e_3(\mathbf{p})$ is of the third order in $x_b$,
and the factor $1/\prod_{b\neq a}(1-x_b)$ does not depend on $u_1$.
Hence at each order in $x_b$ the only pole of (\ref{sugra_pole7}) in $u_1$ is the simple pole at $u_1=1$,
and by (\ref{sugra_rel}) we have $i^{AdS_4\times S^7}+1=P(x_a)/(1-x_a)$ with a Laurent polynomial $P(x_a)=\sum_nc_nx_a^n$, whose coefficients $c_n$ are integers times monomials in $x_b$ with $b\neq a$.
Then $i^{AdS_7\times S^4}$ is $-P(x_a)/(1-x_a)$ expanded for $|x_a|>1$.
By (\ref{geom_in}) and (\ref{geom_out}) multiplied by $x_a^n$, each term $c_nx_a^n$ gives the tower $c_n\sum_{k\ge n}x_a^k$ of the modes with the charges $n,n+1,\cdots$ on $AdS_4\times S^7$
and the tower $c_n\sum_{k<n}x_a^k=c_n\sum_{k>-n}u_1^k$ of the modes with the charges $n-1,n-2,\cdots$ on $AdS_7\times S^4$.
Thus (\ref{sugra_rel}) pairs the towers with the same multiplicity $c_n$, whose sign is the statistics, and with complementary ranges of the charge, as in the half-BPS limit.
For example at the first order in $x_b$ the towers are $x_b\sum_{k\ge0}x_a^k$ on $AdS_4\times S^7$ and $x_b\sum_{k\ge1}u_1^k$ on $AdS_7\times S^4$.
The opposite sign in (\ref{sugra_5b}) thus appears only because both sides are expanded in the same region $|x_a|<1$.

\subsubsection{Unexcited branes and the sum rules}
The term $1$ in (\ref{sugra_rel}) is the mode with $k=0$, which is neutral under all the symmetries and is not a single-particle state of the supergravity on either background.
Since it is of zeroth order in all the fugacities, it is seen in the half-BPS limit.
There the grand canonical index of the M2-branes is $\sum_N\Lambda^N/(x_a;x_a)_N=\PE[\Lambda(1+i^{AdS_4\times S^7})]$ by (\ref{half_M2}), so that the index of $N$ M2-branes is that of $N$ identical bosons with the single-particle index $1+i^{AdS_4\times S^7}$.
We thus interpret the term $1$ as the ground state of a single brane, i.e.~a brane without excitations.
In the same way $\sum_m\Lambda^m/(u_1;u_1)_m=\PE[\Lambda(1+i^{AdS_7\times S^4})]$ for the M5-branes at $p_i=0$.
By the relation (\ref{sugra_rel}) the term $1$ can be attached to either background.
Attaching it to the background whose branes are summed over, the sum rules (\ref{inv_sum}) and (\ref{GG_sum}) read
\begin{align}
\label{sum_unexc}
\sum_{N=0}^{\infty}\widehat{\cI}^{N\,\mathrm{M2}}&=\PE\bigl[1+i^{AdS_4\times S^7}\bigr],&
\sum_{m=0}^{\infty}\cI^{m\,\mathrm{M5}}&=\PE\bigl[1+i^{AdS_7\times S^4}\bigr],
\end{align}
where the single-particle indices on the right-hand sides are expanded in the regions of the left-hand sides, in which they have no constant terms, before the plethystic exponentials are taken.
Namely the sum over the branes with the fugacity $\Lambda=1$ is the plethystic exponential of the single-particle index of the gravitons and of the brane without excitations, expanded in the region of the other background.
It is the inverse of the supergravity index of the other background.
In the half-BPS limit the first relation in (\ref{sum_unexc}) follows from the picture of the identical bosons.
The identity $\sum_N\Lambda^N/(x_a;x_a)_N=\PE[\Lambda/(1-x_a)]$ holds at each order in $\Lambda$ as rational functions of $x_a$, and for $|x_a|>1$ its single-particle index $1/(1-x_a)=1+i^{AdS_4\times S^7}$ has no constant term, so that $\Lambda=1$ gives Euler's identity (\ref{Euler}) with $m=0$.
For general fugacities the index of $N$ M2-branes is not that of $N$ identical bosons even for $N=1$, while (\ref{sum_unexc}) states that the sum over $N$ still takes the form of the grand canonical index of the identical bosons at $\Lambda=1$.

\subsubsection{Theories of type D}
We write the large $N$ limit (\ref{I_inf_RP2}) as $\cI^{\infty\,\mathbb{RP}^2}=\PE[i^{(AdS_4\times S^7)/\mathbb{Z}_2}]$.
We interpret $i^{(AdS_4\times S^7)/\mathbb{Z}_2}$ as the single-particle index of the supergravity on the quotient of $AdS_4\times S^7$ by the $\mathbb{Z}_2$ in section \ref{sec_inv_typeD}, which acts on both factors.
We split (\ref{f_C5}) as $i^{\mathbb{C}^5}(t)=j(t)+j(t^{-1})$ with $j(t)=(\sum_{i=1}^5t_i-1)/\prod_{i=1}^5(1-t_i)$, where $t^{-1}$ denotes the inversion of all the weights.
For the weights in (\ref{sugra_5}), $j(t)$ is the sum over $k$ of the terms with $h_k(\mathbf{u})$ and $e_1(\mathbf{p})e_3(\mathbf{p})h_{k-2}(\mathbf{u})$ in (\ref{ik}), and $j(t^{-1})$ is that of the other terms.
Then (\ref{i_S4Z2}) and (\ref{I_inf_RP2}) give
\begin{align}
\label{sugra_5_D}
i^{AdS_7\times S^4/\mathbb{Z}_2}(u_1,u_2;p_1,p_2,p_3)&=\frac12\bigl[i^{\mathbb{C}^5}(t)+j(t')-j(t'^{-1})\bigr],\\
\label{sugra_5b_D}
i^{(AdS_4\times S^7)/\mathbb{Z}_2}(x_1,x_2,x_3,x_4)+1&=-\frac12\bigl[i^{\mathbb{C}^5}(t)+j(t')-j(t'^{-1})\bigr],
\end{align}
with $t=(p_1,p_2,p_3,u_1^{-1},u_2^{-1})$ and $t=(x_1,x_2,x_3,x_4,q^{-1})$, respectively.
Here $t'$ is $t$ with $t_4$ and $t_5$ replaced by $-t_4$ and $-t_5$.
Namely the $\mathbb{Z}_2$ rotates the planes with the weights $t_4$ and $t_5$ by $\pi$, and in addition gives the sign $-1$ to the terms of $j(t^{-1})$.
As for (\ref{sugra_5}) and (\ref{sugra_5b}), the two indices are thus the expansions of the same function in the two regions of $t_4$, and they satisfy the counterpart of (\ref{sugra_rel}) for $a=4$.

\section{K-theoretic melting crystal}
\label{sec_melting}
In this section we regard the sums in the plane partition form (\ref{A_DT}) and in the formula (\ref{M2_DT}) for the grand canonical index as expectation values in a single statistical model,
and we describe the M2-branes, the M5-branes and the supergravity in this model.

\subsection{M-brane generating function}
\label{sec_Xi}
\begin{figure}[htbp]
\centering
\begin{tikzpicture}[scale=0.55]
\node at (-7,0.3) {$\young(321,22,1)$};
\node at (-7,-5.5) {\small (a)};
\filldraw[fill=gray!45,draw=black,line width=0.4pt] (-2.598,-2.500) -- (-3.464,-2.000) -- (-3.464,-1.000) -- (-2.598,-1.500) -- cycle;
\filldraw[fill=gray!25,draw=black,line width=0.4pt] (2.598,-2.500) -- (3.464,-2.000) -- (3.464,-1.000) -- (2.598,-1.500) -- cycle;
\filldraw[fill=gray!8,draw=black,line width=0.4pt] (0.000,3.000) -- (0.866,3.500) -- (0.000,4.000) -- (-0.866,3.500) -- cycle;
\filldraw[fill=gray!45,draw=black,line width=0.4pt] (-2.598,-1.500) -- (-3.464,-1.000) -- (-3.464,0.000) -- (-2.598,-0.500) -- cycle;
\filldraw[fill=gray!8,draw=black,line width=0.4pt] (0.866,2.500) -- (1.732,3.000) -- (0.866,3.500) -- (0.000,3.000) -- cycle;
\filldraw[fill=gray!25,draw=black,line width=0.4pt] (2.598,-1.500) -- (3.464,-1.000) -- (3.464,0.000) -- (2.598,-0.500) -- cycle;
\filldraw[fill=gray!25,draw=black,line width=0.4pt] (1.732,-3.000) -- (2.598,-2.500) -- (2.598,-1.500) -- (1.732,-2.000) -- cycle;
\filldraw[fill=gray!8,draw=black,line width=0.4pt] (-0.866,2.500) -- (0.000,3.000) -- (-0.866,3.500) -- (-1.732,3.000) -- cycle;
\filldraw[fill=gray!45,draw=black,line width=0.4pt] (-1.732,-3.000) -- (-2.598,-2.500) -- (-2.598,-1.500) -- (-1.732,-2.000) -- cycle;
\filldraw[fill=gray!25,draw=black,line width=0.4pt] (1.732,-2.000) -- (2.598,-1.500) -- (2.598,-0.500) -- (1.732,-1.000) -- cycle;
\filldraw[fill=gray!8,draw=black,line width=0.4pt] (-1.732,2.000) -- (-0.866,2.500) -- (-1.732,3.000) -- (-2.598,2.500) -- cycle;
\filldraw[fill=gray!45,draw=black,line width=0.4pt] (-1.732,-2.000) -- (-2.598,-1.500) -- (-2.598,-0.500) -- (-1.732,-1.000) -- cycle;
\filldraw[fill=gray!8,draw=black,line width=0.4pt] (0.000,-1.000) -- (0.866,-0.500) -- (0.000,0.000) -- (-0.866,-0.500) -- cycle;
\filldraw[fill=gray!8,draw=black,line width=0.4pt] (0.000,2.000) -- (0.866,2.500) -- (0.000,3.000) -- (-0.866,2.500) -- cycle;
\filldraw[fill=gray!8,draw=black,line width=0.4pt] (1.732,2.000) -- (2.598,2.500) -- (1.732,3.000) -- (0.866,2.500) -- cycle;
\filldraw[fill=gray!45,draw=black,line width=0.4pt] (-0.866,-3.500) -- (-1.732,-3.000) -- (-1.732,-2.000) -- (-0.866,-2.500) -- cycle;
\filldraw[fill=gray!25,draw=black,line width=0.4pt] (-0.866,-0.500) -- (0.000,0.000) -- (0.000,1.000) -- (-0.866,0.500) -- cycle;
\filldraw[fill=gray!25,draw=black,line width=0.4pt] (0.866,-3.500) -- (1.732,-3.000) -- (1.732,-2.000) -- (0.866,-2.500) -- cycle;
\filldraw[fill=gray!45,draw=black,line width=0.4pt] (0.866,-0.500) -- (0.000,0.000) -- (0.000,1.000) -- (0.866,0.500) -- cycle;
\filldraw[fill=gray!45,draw=black,line width=0.4pt] (-2.598,-0.500) -- (-3.464,0.000) -- (-3.464,1.000) -- (-2.598,0.500) -- cycle;
\filldraw[fill=gray!25,draw=black,line width=0.4pt] (2.598,-0.500) -- (3.464,0.000) -- (3.464,1.000) -- (2.598,0.500) -- cycle;
\filldraw[fill=gray!8,draw=black,line width=0.4pt] (2.598,1.500) -- (3.464,2.000) -- (2.598,2.500) -- (1.732,2.000) -- cycle;
\filldraw[fill=gray!45,draw=black,line width=0.4pt] (2.598,0.500) -- (1.732,1.000) -- (1.732,2.000) -- (2.598,1.500) -- cycle;
\filldraw[fill=gray!25,draw=black,line width=0.4pt] (2.598,0.500) -- (3.464,1.000) -- (3.464,2.000) -- (2.598,1.500) -- cycle;
\filldraw[fill=gray!8,draw=black,line width=0.4pt] (1.732,0.000) -- (2.598,0.500) -- (1.732,1.000) -- (0.866,0.500) -- cycle;
\filldraw[fill=gray!45,draw=black,line width=0.4pt] (1.732,-1.000) -- (0.866,-0.500) -- (0.866,0.500) -- (1.732,0.000) -- cycle;
\filldraw[fill=gray!25,draw=black,line width=0.4pt] (1.732,-1.000) -- (2.598,-0.500) -- (2.598,0.500) -- (1.732,0.000) -- cycle;
\filldraw[fill=gray!8,draw=black,line width=0.4pt] (0.000,-3.000) -- (0.866,-2.500) -- (0.000,-2.000) -- (-0.866,-2.500) -- cycle;
\filldraw[fill=gray!45,draw=black,line width=0.4pt] (0.000,-4.000) -- (-0.866,-3.500) -- (-0.866,-2.500) -- (0.000,-3.000) -- cycle;
\filldraw[fill=gray!25,draw=black,line width=0.4pt] (0.000,-4.000) -- (0.866,-3.500) -- (0.866,-2.500) -- (0.000,-3.000) -- cycle;
\filldraw[fill=gray!8,draw=black,line width=0.4pt] (-0.866,1.500) -- (0.000,2.000) -- (-0.866,2.500) -- (-1.732,2.000) -- cycle;
\filldraw[fill=gray!45,draw=black,line width=0.4pt] (-0.866,0.500) -- (-1.732,1.000) -- (-1.732,2.000) -- (-0.866,1.500) -- cycle;
\filldraw[fill=gray!25,draw=black,line width=0.4pt] (-0.866,0.500) -- (0.000,1.000) -- (0.000,2.000) -- (-0.866,1.500) -- cycle;
\filldraw[fill=gray!8,draw=black,line width=0.4pt] (0.866,-1.500) -- (1.732,-1.000) -- (0.866,-0.500) -- (0.000,-1.000) -- cycle;
\filldraw[fill=gray!45,draw=black,line width=0.4pt] (0.866,-2.500) -- (0.000,-2.000) -- (0.000,-1.000) -- (0.866,-1.500) -- cycle;
\filldraw[fill=gray!25,draw=black,line width=0.4pt] (0.866,-2.500) -- (1.732,-2.000) -- (1.732,-1.000) -- (0.866,-1.500) -- cycle;
\filldraw[fill=gray!8,draw=black,line width=0.4pt] (0.866,1.500) -- (1.732,2.000) -- (0.866,2.500) -- (0.000,2.000) -- cycle;
\filldraw[fill=gray!45,draw=black,line width=0.4pt] (0.866,0.500) -- (0.000,1.000) -- (0.000,2.000) -- (0.866,1.500) -- cycle;
\filldraw[fill=gray!25,draw=black,line width=0.4pt] (0.866,0.500) -- (1.732,1.000) -- (1.732,2.000) -- (0.866,1.500) -- cycle;
\filldraw[fill=gray!8,draw=black,line width=0.4pt] (-2.598,1.500) -- (-1.732,2.000) -- (-2.598,2.500) -- (-3.464,2.000) -- cycle;
\filldraw[fill=gray!45,draw=black,line width=0.4pt] (-2.598,0.500) -- (-3.464,1.000) -- (-3.464,2.000) -- (-2.598,1.500) -- cycle;
\filldraw[fill=gray!25,draw=black,line width=0.4pt] (-2.598,0.500) -- (-1.732,1.000) -- (-1.732,2.000) -- (-2.598,1.500) -- cycle;
\filldraw[fill=gray!8,draw=black,line width=0.4pt] (-1.732,0.000) -- (-0.866,0.500) -- (-1.732,1.000) -- (-2.598,0.500) -- cycle;
\filldraw[fill=gray!45,draw=black,line width=0.4pt] (-1.732,-1.000) -- (-2.598,-0.500) -- (-2.598,0.500) -- (-1.732,0.000) -- cycle;
\filldraw[fill=gray!25,draw=black,line width=0.4pt] (-1.732,-1.000) -- (-0.866,-0.500) -- (-0.866,0.500) -- (-1.732,0.000) -- cycle;
\filldraw[fill=gray!8,draw=black,line width=0.4pt] (-0.866,-1.500) -- (0.000,-1.000) -- (-0.866,-0.500) -- (-1.732,-1.000) -- cycle;
\filldraw[fill=gray!45,draw=black,line width=0.4pt] (-0.866,-2.500) -- (-1.732,-2.000) -- (-1.732,-1.000) -- (-0.866,-1.500) -- cycle;
\filldraw[fill=gray!25,draw=black,line width=0.4pt] (-0.866,-2.500) -- (0.000,-2.000) -- (0.000,-1.000) -- (-0.866,-1.500) -- cycle;
\draw[->,dashed,thick,blue!60!black] (0.000,0.800) -- (0.000,3.800);
\filldraw[fill=blue!22,draw=black,line width=0.4pt] (0.866,5.100) -- (1.732,5.600) -- (1.732,6.600) -- (0.866,6.100) -- cycle;
\filldraw[fill=blue!10,draw=black,line width=0.4pt] (0.000,7.600) -- (0.866,8.100) -- (0.000,8.600) -- (-0.866,8.100) -- cycle;
\filldraw[fill=blue!10,draw=black,line width=0.4pt] (-1.732,7.600) -- (-0.866,8.100) -- (-1.732,8.600) -- (-2.598,8.100) -- cycle;
\filldraw[fill=blue!40,draw=black,line width=0.4pt] (-1.732,6.600) -- (-2.598,7.100) -- (-2.598,8.100) -- (-1.732,7.600) -- cycle;
\filldraw[fill=blue!40,draw=black,line width=0.4pt] (0.000,3.600) -- (-0.866,4.100) -- (-0.866,5.100) -- (0.000,4.600) -- cycle;
\filldraw[fill=blue!22,draw=black,line width=0.4pt] (0.000,3.600) -- (0.866,4.100) -- (0.866,5.100) -- (0.000,4.600) -- cycle;
\filldraw[fill=blue!10,draw=black,line width=0.4pt] (1.732,7.600) -- (2.598,8.100) -- (1.732,8.600) -- (0.866,8.100) -- cycle;
\filldraw[fill=blue!22,draw=black,line width=0.4pt] (1.732,6.600) -- (2.598,7.100) -- (2.598,8.100) -- (1.732,7.600) -- cycle;
\filldraw[fill=blue!40,draw=black,line width=0.4pt] (-0.866,5.100) -- (-1.732,5.600) -- (-1.732,6.600) -- (-0.866,6.100) -- cycle;
\filldraw[fill=blue!10,draw=black,line width=0.4pt] (-0.866,7.100) -- (0.000,7.600) -- (-0.866,8.100) -- (-1.732,7.600) -- cycle;
\filldraw[fill=blue!40,draw=black,line width=0.4pt] (-0.866,6.100) -- (-1.732,6.600) -- (-1.732,7.600) -- (-0.866,7.100) -- cycle;
\filldraw[fill=blue!10,draw=black,line width=0.4pt] (0.866,7.100) -- (1.732,7.600) -- (0.866,8.100) -- (0.000,7.600) -- cycle;
\filldraw[fill=blue!22,draw=black,line width=0.4pt] (0.866,6.100) -- (1.732,6.600) -- (1.732,7.600) -- (0.866,7.100) -- cycle;
\filldraw[fill=blue!40,draw=black,line width=0.4pt] (0.000,4.600) -- (-0.866,5.100) -- (-0.866,6.100) -- (0.000,5.600) -- cycle;
\filldraw[fill=blue!22,draw=black,line width=0.4pt] (0.000,4.600) -- (0.866,5.100) -- (0.866,6.100) -- (0.000,5.600) -- cycle;
\filldraw[fill=blue!10,draw=black,line width=0.4pt] (0.000,6.600) -- (0.866,7.100) -- (0.000,7.600) -- (-0.866,7.100) -- cycle;
\filldraw[fill=blue!40,draw=black,line width=0.4pt] (0.000,5.600) -- (-0.866,6.100) -- (-0.866,7.100) -- (0.000,6.600) -- cycle;
\filldraw[fill=blue!22,draw=black,line width=0.4pt] (0.000,5.600) -- (0.866,6.100) -- (0.866,7.100) -- (0.000,6.600) -- cycle;
\draw[->] (5.900,-2.400) -- (6.853,-1.850) node[right] {\small $t_1$};
\draw[->] (5.900,-2.400) -- (4.947,-1.850) node[left] {\small $t_2$};
\draw[->] (5.900,-2.400) -- (5.900,-3.500) node[below] {\small $t_3$};
\node at (0,-5.5) {\small (b)};
\filldraw[fill=blue!40,draw=black,line width=0.4pt] (12.922,1.300) -- (12.561,1.925) -- (11.839,1.925) -- (11.478,1.300) -- (11.839,0.675) -- (12.561,0.675) -- cycle;
\node at (12.200,1.300) {\small $2$};
\filldraw[fill=blue!13,draw=black,line width=0.4pt] (12.922,0.050) -- (12.561,0.675) -- (11.839,0.675) -- (11.478,0.050) -- (11.839,-0.575) -- (12.561,-0.575) -- cycle;
\node at (12.200,0.050) {\small $1$};
\filldraw[fill=blue!13,draw=black,line width=0.4pt] (12.922,-1.200) -- (12.561,-0.575) -- (11.839,-0.575) -- (11.478,-1.200) -- (11.839,-1.825) -- (12.561,-1.825) -- cycle;
\node at (12.200,-1.200) {\small $1$};
\filldraw[fill=blue!13,draw=black,line width=0.4pt] (11.839,1.925) -- (11.478,2.550) -- (10.757,2.550) -- (10.396,1.925) -- (10.757,1.300) -- (11.478,1.300) -- cycle;
\node at (11.117,1.925) {\small $1$};
\filldraw[fill=blue!13,draw=black,line width=0.4pt] (11.839,0.675) -- (11.478,1.300) -- (10.757,1.300) -- (10.396,0.675) -- (10.757,0.050) -- (11.478,0.050) -- cycle;
\node at (11.117,0.675) {\small $1$};
\filldraw[fill=white,draw=black,line width=0.4pt] (11.839,-0.575) -- (11.478,0.050) -- (10.757,0.050) -- (10.396,-0.575) -- (10.757,-1.200) -- (11.478,-1.200) -- cycle;
\node at (11.117,-0.575) {\small $0$};
\filldraw[fill=blue!13,draw=black,line width=0.4pt] (10.757,2.550) -- (10.396,3.175) -- (9.674,3.175) -- (9.313,2.550) -- (9.674,1.925) -- (10.396,1.925) -- cycle;
\node at (10.035,2.550) {\small $1$};
\filldraw[fill=white,draw=black,line width=0.4pt] (10.757,1.300) -- (10.396,1.925) -- (9.674,1.925) -- (9.313,1.300) -- (9.674,0.675) -- (10.396,0.675) -- cycle;
\node at (10.035,1.300) {\small $0$};
\filldraw[fill=white,draw=black,line width=0.4pt] (10.757,0.050) -- (10.396,0.675) -- (9.674,0.675) -- (9.313,0.050) -- (9.674,-0.575) -- (10.396,-0.575) -- cycle;
\node at (10.035,0.050) {\small $0$};
\filldraw[fill=blue!13,draw=black,line width=0.4pt] (14.004,1.925) -- (13.643,2.550) -- (12.922,2.550) -- (12.561,1.925) -- (12.922,1.300) -- (13.643,1.300) -- cycle;
\node at (13.282,1.925) {\small $1$};
\filldraw[fill=blue!13,draw=black,line width=0.4pt] (14.004,0.675) -- (13.643,1.300) -- (12.922,1.300) -- (12.561,0.675) -- (12.922,0.050) -- (13.643,0.050) -- cycle;
\node at (13.282,0.675) {\small $1$};
\filldraw[fill=white,draw=black,line width=0.4pt] (14.004,-0.575) -- (13.643,0.050) -- (12.922,0.050) -- (12.561,-0.575) -- (12.922,-1.200) -- (13.643,-1.200) -- cycle;
\node at (13.282,-0.575) {\small $0$};
\filldraw[fill=blue!13,draw=black,line width=0.4pt] (12.922,2.550) -- (12.561,3.175) -- (11.839,3.175) -- (11.478,2.550) -- (11.839,1.925) -- (12.561,1.925) -- cycle;
\node at (12.200,2.550) {\small $1$};
\filldraw[fill=white,draw=black,line width=0.4pt] (11.839,3.175) -- (11.478,3.800) -- (10.757,3.800) -- (10.396,3.175) -- (10.757,2.550) -- (11.478,2.550) -- cycle;
\node at (11.117,3.175) {\small $0$};
\filldraw[fill=blue!13,draw=black,line width=0.4pt] (15.087,2.550) -- (14.726,3.175) -- (14.004,3.175) -- (13.643,2.550) -- (14.004,1.925) -- (14.726,1.925) -- cycle;
\node at (14.365,2.550) {\small $1$};
\filldraw[fill=white,draw=black,line width=0.4pt] (15.087,1.300) -- (14.726,1.925) -- (14.004,1.925) -- (13.643,1.300) -- (14.004,0.675) -- (14.726,0.675) -- cycle;
\node at (14.365,1.300) {\small $0$};
\filldraw[fill=white,draw=black,line width=0.4pt] (15.087,0.050) -- (14.726,0.675) -- (14.004,0.675) -- (13.643,0.050) -- (14.004,-0.575) -- (14.726,-0.575) -- cycle;
\node at (14.365,0.050) {\small $0$};
\filldraw[fill=white,draw=black,line width=0.4pt] (14.004,3.175) -- (13.643,3.800) -- (12.922,3.800) -- (12.561,3.175) -- (12.922,2.550) -- (13.643,2.550) -- cycle;
\node at (13.282,3.175) {\small $0$};
\filldraw[fill=white,draw=black,line width=0.4pt] (12.922,3.800) -- (12.561,4.425) -- (11.839,4.425) -- (11.478,3.800) -- (11.839,3.175) -- (12.561,3.175) -- cycle;
\node at (12.200,3.800) {\small $0$};
\node at (12.2,-5.5) {\small (c)};
\end{tikzpicture}
\caption{A plane partition $\pi$ (a) as the Young diagram of its floor with the heights,
(b) as the atoms (blue) removed from the corner of the crystal (gray), of which a part is shown,
and (c) as the depths $h_b(\pi)$ of the columns projected along the $(1,1,1)$ direction. In (b) the third axis points downward.}
\label{fig_crystal}
\end{figure}
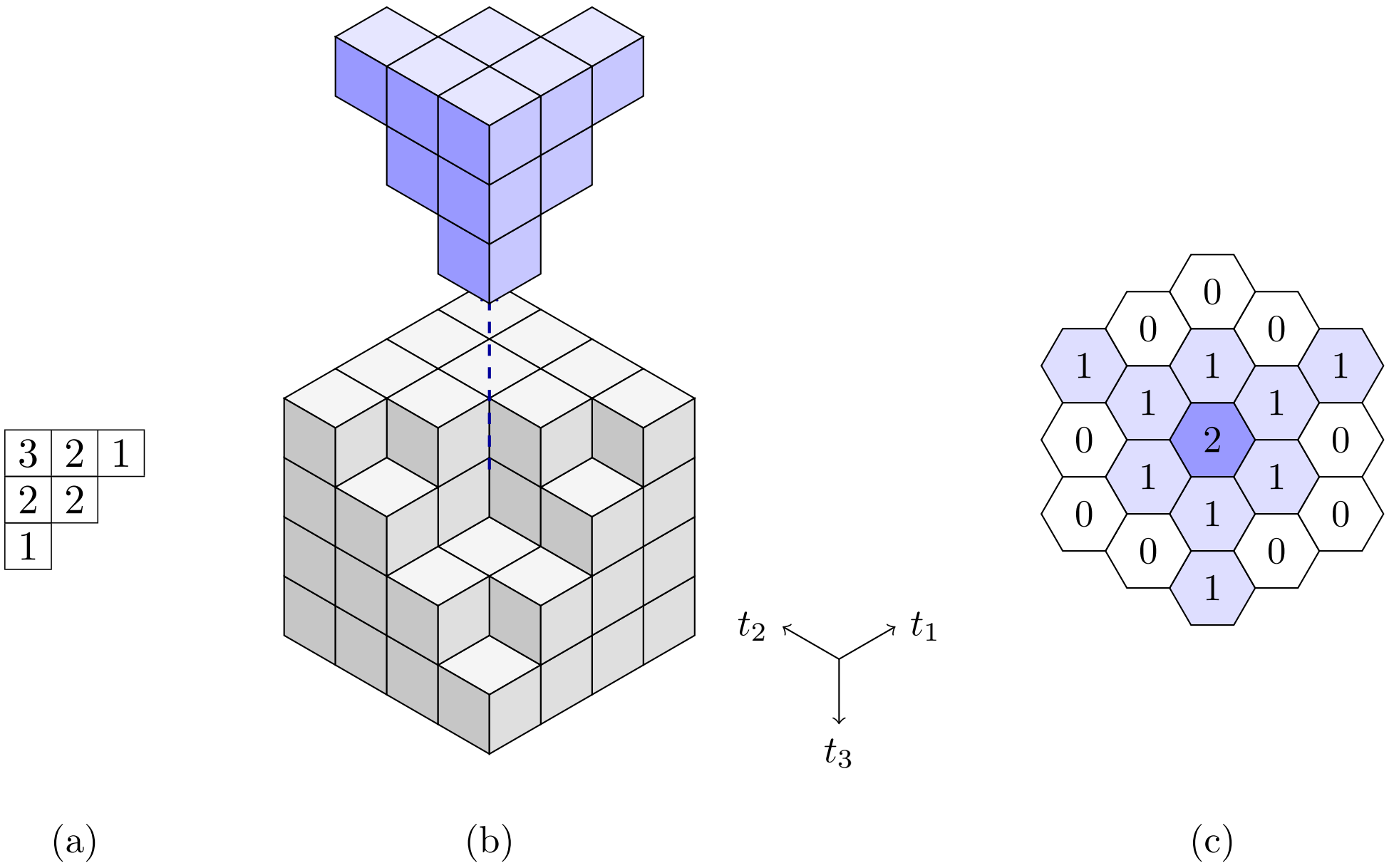

For a function $\mathcal{O}_{\pi}$ of the plane partitions we define
\begin{align}
\label{DT_avg}
\langle\mathcal{O}\rangle_{t,q}&=\frac{1}{Z_{\mathrm{DT}}(q;t)}\sum_{\pi}q^{|\pi|}\,W_{\pi}(t_1,t_2,t_3)\,\mathcal{O}_{\pi}.
\end{align}
For $t_1t_2t_3=1$ all the weights $W_{\pi}$ are equal to $1$ (section \ref{sec_crystal}) and $Z_{\mathrm{DT}}$ in (\ref{Z_DT}) becomes the MacMahon function $\PE[q/(1-q)^2]$.
Then (\ref{DT_avg}) is the expectation value in the model of the melting crystal \cite{Okounkov:2003sp},
in which $\pi$ is the set of the atoms removed from a corner of a cubic crystal, i.e.~its boxes are the removed atoms, and each atom has the Boltzmann weight $q$.
For general $t$ the weights $W_{\pi}$ are those of the K-theoretic DT theory of $\mathbb{C}^3$, which are not positive in general,
and we call (\ref{DT_avg}) the expectation value in the \textit{K-theoretic melting crystal}.
A statistical model with these complex weights on the plane partitions appears in \cite{Nekrasov:2017cih} as a specialization of a model of the solid partitions.
We place the atoms of the crystal at the positions $a\in\mathbb{Z}_{\ge0}^3$ and assign the weight $t_1^{a_1}t_2^{a_2}t_3^{a_3}$ to the atom at $a$ (Figure \ref{fig_crystal}).
The sum of the weights of the removed atoms is then the character $V_{\pi}$ in (\ref{V_def}).
We denote the sum of the weights of the atoms which remain in the crystal by
\begin{align}
\label{chI_def}
\mathrm{ch}\,I_{\pi}&=\sum_{a\in\mathbb{Z}_{\ge0}^3\setminus\pi}t_1^{a_1}t_2^{a_2}t_3^{a_3}
=\underbrace{\frac{1}{(1-t_1)(1-t_2)(1-t_3)}}_{\text{all the atoms}}-\underbrace{V_{\pi}(t_1,t_2,t_3)}_{\text{removed atoms}},
\end{align}
where the second equality holds for $|t_i|<1$, and for general $t$ we define $\mathrm{ch}\,I_{\pi}$ by the last expression.
Equivalently, we regard the atom at $a$ as the monomial on $\mathbb{C}^3$ with the exponents $a$.
Then $\mathrm{ch}\,I_{\pi}$ is the character of the monomial ideal $I_{\pi}$ spanned by the monomials of the remaining atoms,
and $V_{\pi}$ is that of the quotient of the polynomial ring by $I_{\pi}$, which is spanned by the monomials of the removed atoms.
Let
\begin{align}
\label{ipi_def}
i_{\pi}&=(1-t_1t_2t_3)\,\mathrm{ch}\,I_{\pi},
\end{align}
which for $t=(x_1,x_2,x_4)$ is the argument of the plethystic exponential in (\ref{M2_DT_N}) divided by $\Lambda$.
The atoms at $b+n(1,1,1)$ with $n\ge0$ form a column in the direction $(1,1,1)$, which we label by the position $b$ of its first atom, i.e.~$b\in\mathbb{Z}_{\ge0}^3$ with $\min(b_1,b_2,b_3)=0$,
so that each atom belongs to a unique column.
Projected on the plane orthogonal to $(1,1,1)$, the columns form a triangular lattice, as in the solid-on-solid models of crystal surfaces.
We call the number of the removed atoms in the column $b$,
\begin{align}
\label{depth_def}
h_b(\pi)&=\bigl|\{n\ge0\ |\ b+n(1,1,1)\in\pi\}\bigr|,
\end{align}
the \textit{depth} of the column $b$.
Since the atom $a+(1,1,1)$ remains whenever $a$ remains, the removed atoms in the column $b$ are its first $h_b(\pi)$ atoms,
and for $|t_i|<1$ the term $t_1t_2t_3\,\mathrm{ch}\,I_{\pi}$ in (\ref{ipi_def}) is the sum of the weights of the remaining atoms except the first one in each column.
Hence
\begin{align}
\label{ipi_depth}
i_{\pi}&=\sum_{b\in\mathbb{Z}_{\ge0}^3,\ \min(b_1,b_2,b_3)=0}t_1^{b_1}t_2^{b_2}t_3^{b_3}\,(t_1t_2t_3)^{h_b(\pi)},
\end{align}
i.e.~each column contributes to $i_{\pi}$ the weight of its first remaining atom, which is determined by its depth $h_b(\pi)$.
For the plane partition in Figure \ref{fig_crystal} we have $h_b=2$ for the column $b=(0,0,0)$ at the corner, $h_b=1$ for the nine columns which contain the other removed atoms and $h_b=0$ for the others (panel (c)).
We define the \textit{M-brane generating function} of the K-theoretic melting crystal by
\begin{align}
\label{Xi_crystal}
\Xi_{\mathrm{DT}}(\Lambda;t;q)&=\bigl\langle\PE[\Lambda i_{\pi}]\bigr\rangle_{t,q},
\end{align}
which is explicitly
\begin{align}
\label{Xi_DT}
&\Xi_{\mathrm{DT}}(\Lambda;t;q)=\frac{1}{Z_{\mathrm{DT}}(q;t)}\PE\left[\frac{\Lambda(1-t_1t_2t_3)}{(1-t_1)(1-t_2)(1-t_3)}\right]
\nonumber\\
&\times\sum_{\pi}q^{|\pi|}\,W_{\pi}(t_1,t_2,t_3)\prod_{(i,j,k)\in\pi}\frac{1-\Lambda t_1^it_2^jt_3^k}{1-\Lambda t_1^{i+1}t_2^{j+1}t_3^{k+1}},
\end{align}
since the product over the removed atoms is $\PE[-\Lambda(1-t_1t_2t_3)V_{\pi}]$.
In contrast to $Z_{\mathrm{DT}}$, neither $\Xi_{\mathrm{DT}}$ nor a closed formula for it appears, to our knowledge, in the literature on the DT theory.
The conjecture (\ref{M2_DT}) is $\sum_N\Lambda^N\cI^{N\,\mathrm{M2}}=\Xi_{\mathrm{DT}}(\Lambda;(x_1,x_2,x_4);q)$,
and as in section \ref{sec_inv_gc} the plane partition form (\ref{A_DT}) in the variables (\ref{dict_exch}) gives the M5-brane indices by $\Xi_{\mathrm{DT}}$ at $\Lambda=u_2^m$.
In terms of $\Xi_{\mathrm{DT}}$ and of the expectation value (\ref{DT_avg}) in the crystal, the conjecture (\ref{M2_DT}) and the plane partition form (\ref{A_DT}) read
\begin{align}
\label{M2_crystal}
\cI^{N\,\mathrm{M2}}(x_1,x_2,x_3,x_4)&=\frac{1}{N!}\frac{\partial^N}{\partial\Lambda^N}\Xi_{\mathrm{DT}}\bigl(\Lambda;(x_1,x_2,x_4);q\bigr)\Bigr|_{\Lambda=0}
\nonumber\\
&=\bigl\langle\PE[\Lambda i_{\pi}]\bigr|_{\Lambda^N}\bigr\rangle_{(x_1,x_2,x_4),\,q},
\\
\label{M5_crystal}
\frac{\cI^{m\,\mathrm{M5}}(u_1,u_2;p_1,p_2,p_3)}{\cI^{\infty\,\mathrm{M5}}(u_1,u_2;p_1,p_2,p_3)}&=\Xi_{\mathrm{DT}}\bigl(\Lambda=u_2^m;\,(p_1,p_2,u_2^{-1});\,u_1\bigr)
\nonumber\\
&=\bigl\langle\PE[u_2^mi_{\pi}]\bigr\rangle_{(p_1,p_2,u_2^{-1}),\,u_1},
\end{align}
where the first term of $\mathrm{ch}\,I_{\pi}$ in $i_{\pi}$ in (\ref{M5_crystal}) is expanded in $u_2$, i.e.~for $|t_3|>1$, by $1/(1-t_3)=-\sum_{k\ge1}u_2^k$.
Namely $\Lambda$ is the fugacity of the number of the M2-branes, and $\Xi_{\mathrm{DT}}$ generates the M2-brane indices by the derivatives at $\Lambda=0$, while at $\Lambda=u_2^m$ it gives the ratio of the M5-brane indices.
Here the Boltzmann weight of an atom is $q=x_1x_2x_3x_4$ in (\ref{M2_crystal}), as defined in (\ref{x_def}), and $u_1$ in (\ref{M5_crystal}).
In both cases the fugacity which does not appear in $t$, i.e.~$x_3$ and $p_3$, is $q/(t_1t_2t_3)$, which follows from $u_1u_2=p_1p_2p_3$ for $p_3$,
so that it enters only through $q$ and, as $x_3$ in section \ref{sec_inv_gc}, counts the removed atoms.
The three directions of the crystal are the planes $z_1$, $z_2$ and $z_4$ in (\ref{M2_crystal}) and, with the identification (\ref{dict_exch}), in (\ref{M5_crystal}),
while for the Coulomb branch expansion with the identification (\ref{var_M5}) they are $z_1$, $z_2$ and the plane along the M2-branes (section \ref{sec_inv_gc}).

\subsection{M2-branes, M5-branes and supergravity in the crystal}
\label{sec_branes_crystal}
\subsubsection{M2-branes}
For each $\pi$ the summand of the conjecture (\ref{M2_crystal}) has the form of the symmetric product limit (\ref{sym_LambdaN}) with $x_3\leftrightarrow x_4$,
in which $\cI^{1\,\mathrm{M2}}|_{x_3=0}=i_{\emptyset}$ is replaced by $i_{\pi}$.
For $N=1$ the conjecture (\ref{M2_crystal}) reads
\begin{align}
\label{M2_N1}
\cI^{1\,\mathrm{M2}}(x_1,x_2,x_3,x_4)&=\frac{1}{Z_{\mathrm{DT}}(q;t)}\sum_{\pi}q^{|\pi|}\,W_{\pi}(t)\,i_{\pi},
\end{align}
with $t=(x_1,x_2,x_4)$, i.e.~the index (\ref{I1}) of the free hypermultiplet and twisted hypermultiplet is the average of $i_{\pi}$ over the crystal.
We therefore interpret $i_{\pi}$ as the index of a single M2-brane in the configuration $\pi$,
and $\PE[\Lambda i_{\pi}]|_{\Lambda^N}$ is the index of the symmetric product of $N$ copies of this M2-brane.

By the expansion (\ref{ipi_depth}), for $|t_i|<1$ the index $i_{\pi}$ is the sum of the weights of the first remaining atoms in the columns, so that
\begin{align}
\label{PE_lines}
\PE[\Lambda i_{\pi}]&=\prod_{b}\frac{1}{1-\Lambda\,t^b\,(t_1t_2t_3)^{h_b(\pi)}},
\end{align}
where the product is over the columns $b$, i.e.~over the positions $b$ with $\min(b_1,b_2,b_3)=0$, and $t^b=t_1^{b_1}t_2^{b_2}t_3^{b_3}$.
Hence the conjecture (\ref{M2_crystal}) reads
\begin{align}
\label{M2_height}
\cI^{N\,\mathrm{M2}}(x_1,x_2,x_3,x_4)&=\sum_{\{b^{(1)},\cdots,b^{(N)}\}}t^{b^{(1)}+\cdots+b^{(N)}}\,\bigl\langle(t_1t_2t_3)^{h_{b^{(1)}}(\pi)+\cdots+h_{b^{(N)}}(\pi)}\bigr\rangle_{t,q},
\end{align}
with $t=(x_1,x_2,x_4)$, where the sum is over the multisets $\{b^{(1)},\cdots,b^{(N)}\}$ of $N$ columns.
Namely each term places the $N$ M2-branes in the columns $b^{(1)},\cdots,b^{(N)}$, which need not be distinct.
An M2-brane in the column $b$ has the weight $t^b$ of its first atom and the factor $t_1t_2t_3$ for each removed atom in the column, i.e.~it feels the depth $h_b(\pi)$ of the column.
We have $\langle(t_1t_2t_3)^{h_b(\pi)}\rangle_{t,q}=\sum_{n\ge0}P(h_b=n)\,(t_1t_2t_3)^n$ with the probability $P(h_b=n)$ that the depth of the column $b$ is $n$.
Hence the expectation value $\langle(t_1t_2t_3)^{h_b(\pi)}\rangle_{t,q}$ determines the probabilities of the depth of the column $b$,
and that in (\ref{M2_height}) for general $N$ is the correlation function of the factors $(t_1t_2t_3)^{h_b}$ of the $N$ columns, which determines the joint probabilities of their depths.
Thus the index of the M2-branes probes the statistics of the shape of the surface of the crystal, i.e.~its average shape and the correlations of its fluctuations.
The probabilities are formal, since the weights $q^{|\pi|}W_{\pi}$ are not positive in general and have poles on the loci $t_i^a=t_j^b$ for individual plane partitions.
In the formula (\ref{M2_DT}) the M2-branes do not interact with each other directly, and their correlations arise only from the fluctuations of the shape of the crystal,
which are of the order $x_3$, since $x_3$ counts the removed atoms.

For example, at the first order in $x_3$ only $\emptyset$ and $\young(1)$ contribute to (\ref{DT_avg}), and the single atom removed in $\young(1)$ is the first atom of the column $(0,0,0)$.
Hence $\langle(t_1t_2t_3)^{h_b(\pi)}\rangle_{t,q}=1+\mathcal{O}(x_3^2)$ for $b\neq(0,0,0)$, while for the column at the corner the weight (\ref{W_box}) with $q=x_3t_1t_2t_3$ gives
\begin{align}
\label{corner_depth}
\bigl\langle(t_1t_2t_3)^{h_{(0,0,0)}(\pi)}\bigr\rangle_{t,q}&=1+x_3\,\frac{(1-t_1t_2t_3)(1-t_1t_2)(1-t_1t_3)(1-t_2t_3)}{(1-t_1)(1-t_2)(1-t_3)}+\mathcal{O}(x_3^2).
\end{align}
For $N=1$ the sum over the columns in (\ref{M2_height}) is therefore $i_{\emptyset}$ plus the term of the first order in (\ref{corner_depth}),
which is the index (\ref{I1}) of a single M2-brane to the first order in $x_3$ at fixed $(x_1,x_2,x_4)$.

\subsubsection{M5-branes}
In terms of the crystal, the plane partition form (\ref{A_DT}) of the index of the $m$ M5-branes reads
\begin{align}
\label{M5_atoms}
\cI^{m\,\mathrm{M5}}
&=\PE\bigl[(t_3^{-m}-1)\,i_{\emptyset}\bigr]\sum_{\pi:\,\mathrm{ht}(\pi)\le m}u_1^{|\pi|}\,W_{\pi}(t)\prod_{a\in\pi}\frac{1-t_1^{a_1}t_2^{a_2}t_3^{a_3-m}}{1-t_1^{a_1+1}t_2^{a_2+1}t_3^{a_3-m+1}},
\end{align}
with $t=(p_1,p_2,u_2^{-1})$, where the product is over the removed atoms and $i_{\emptyset}$ is expanded in $u_2$ as in (\ref{M5_crystal}).
Namely the $m$ M5-branes stop the melting of the crystal along the third axis after $m$ atoms, since the factor of the atom at $(0,0,m)$ vanishes,
and they assign to each removed atom a factor which depends on its position relative to this atom.
Up to the factor $\PE[(t_3^{-m}-1)i_{\emptyset}]$ of the crystal without removed atoms, the index of the M5-branes is thus the partition function of the crystal of height at most $m$ with these factors of the removed atoms.
For $t_1t_2t_3=1$, i.e.~for the unrefined index (\ref{unrefined}), the prefactor, the weights $W_{\pi}$ and the factors of the removed atoms are equal to $1$,
and (\ref{M5_atoms}) becomes the partition function $\sum_{\pi:\,\mathrm{ht}(\pi)\le m}p_3^{|\pi|}$ of the melting crystal of height at most $m$ with $q=p_3$, i.e.~(\ref{MacMahon_limit}).
Since $\mathrm{ht}(\pi)\le m$ if and only if the atom at $(0,0,m)$ remains, i.e.~the column $(0,0,m)$ on the third axis has the depth zero,
the M2-branes probe the distribution of the depths of the columns, while the M5-branes restrict the depth of the column $(0,0,m)$ to zero.

It is stated in \cite{Nekrasov:2014nea} that the K-theoretic DT theory describes the sector of M-theory with the M2-branes and without the M5-branes,
and that a description of the M5-branes in the DT theory is a direction for future research.
If the formula (\ref{A}) is the index of the M5-branes, the relation (\ref{M5_atoms}) gives such a description.
In it the sum is restricted to the monomial ideals $I_{\pi}$ which contain the $m$-th power of the coordinate of the weight $t_3$,
i.e.~to the subschemes of $\mathbb{C}^3$ contained in the $m$-fold thickening of the divisor on which this coordinate vanishes.

In Type IIA string theory the melting crystal describes the bound states of D0-branes with a D6-brane \cite{Iqbal:2003ds,Dijkgraaf:2006um,Ooguri:2009ijd}.
For the Coulomb branch expansion the three directions of the crystal are the planes $z_1$ and $z_2$ and the plane along the M2-branes (section \ref{sec_Xi}), i.e.~the three complex planes along the D6-brane of the Type IIA description of the ADHM theory (section \ref{sec_three}).
We interpret the removed atoms in (\ref{M5_atoms}) as the D0-branes bound to this D6-brane, which the $m$ D4-branes ending on it stop at the height $m$.

\subsubsection{Supergravity}
The supergravity indices are the limits of the indices of the M2-branes and the M5-branes for $N\rightarrow\infty$ and $m\rightarrow\infty$.
By the product (\ref{PE_lines}) an M2-brane has the weight $1$ only in the column $b=(0,0,0)$ at the corner with $h_b=0$, i.e.~only for $\pi=\emptyset$.
For $N\rightarrow\infty$ all but finitely many M2-branes are in this column, as in Bose-Einstein condensation,
so that only $\pi=\emptyset$ contributes to (\ref{M2_crystal}) as a formal series, and $\PE[\Lambda i_{\emptyset}]|_{\Lambda^N}$ becomes $\PE[i_{\emptyset}-1]$, in which $-1$ removes this column.
Indeed for $\pi\neq\emptyset$ the weight of every column in (\ref{PE_lines}) is of positive degree in $t_i$, so that the coefficient of $\Lambda^N$ is of degree at least $N$.
Hence the conjecture (\ref{M2_crystal}) gives
\begin{align}
\label{sugra_M2}
\cI^{\infty\,\mathrm{M2}}&=\frac{1}{Z_{\mathrm{DT}}(q;t)}\,\PE[i_{\emptyset}-1],
\end{align}
with $t=(x_1,x_2,x_4)$ and $i_{\emptyset}=\frac{1-t_1t_2t_3}{(1-t_1)(1-t_2)(1-t_3)}$,
where $1/Z_{\mathrm{DT}}$ is the probability that the crystal does not melt at all, i.e.~that of $\pi=\emptyset$ in (\ref{DT_avg}).
By Nekrasov's formula (\ref{Z_DT}) it agrees with the supergravity index (\ref{I_inf}) on $AdS_4\times S^7$.
For $m\rightarrow\infty$ the M5-branes do not restrict the height of the crystal, and the plane partition form (\ref{A_DT}) gives the supergravity index on $AdS_7\times S^4$,
\begin{align}
\label{sugra_M5}
\cI^{\infty\,\mathrm{M5}}&=Z_{\mathrm{DT}}(u_1;t)\,\PE[-i_{\emptyset}],
\end{align}
with $t=(p_1,p_2,u_2^{-1})$, where $Z_{\mathrm{DT}}$ is the partition function of the crystal.
The ratio of (\ref{M5_atoms}) to (\ref{sugra_M5}) is therefore, up to the factor $\PE[u_2^mi_{\emptyset}]$, the probability that the height of the crystal is at most $m$, with the factors of the removed atoms,
which for $t_1t_2t_3=1$ is $\sum_{\pi:\,\mathrm{ht}(\pi)\le m}p_3^{|\pi|}/\sum_{\pi}p_3^{|\pi|}=\prod_{j=1}^{\infty}(1-p_3^{m+j})^j$ by MacMahon's formula.
Thus the factor $Z_{\mathrm{DT}}$, which normalizes the expectation value (\ref{DT_avg}), appears in the supergravity indices with the opposite powers.
Dividing the conjecture (\ref{M2_crystal}) by the supergravity index (\ref{sugra_M2}) and multiplying the relation (\ref{M5_crystal}) by the supergravity index (\ref{sugra_M5}), we remove this normalization and obtain the sums over the plane partitions
\begin{align}
\label{M2_pair}
\frac{\cI^{N\,\mathrm{M2}}}{\cI^{\infty\,\mathrm{M2}}}&=\sum_{\pi}q^{|\pi|}\,W_{\pi}(t)\,\frac{\PE[\Lambda i_{\pi}]|_{\Lambda^N}}{\PE[i_{\emptyset}-1]},
\\
\label{M5_pair}
\cI^{m\,\mathrm{M5}}&=\sum_{\pi}u_1^{|\pi|}\,W_{\pi}(t)\,\frac{\PE[t_3^{-m}i_{\pi}]}{\PE[i_{\emptyset}]},
\end{align}
with $t=(x_1,x_2,x_4)$ and $t=(p_1,p_2,u_2^{-1})$, respectively, where $i_{\pi}$ and $i_{\emptyset}$ in (\ref{M5_pair}) are expanded in $u_2$ as in (\ref{M5_crystal}).
In both formulas the denominator is the numerator for $\pi=\emptyset$ with $N\rightarrow\infty$ and with $m=0$, respectively,
and (\ref{M5_pair}) is the plane partition form (\ref{A_DT}) itself.

We summarize the indices and the corresponding quantities of the crystal in Table \ref{tab_crystal}.
The computation of the indices thus becomes a problem of the K-theoretic melting crystal.
The indices of the $N$ M2-branes are the correlation functions of the depths of $N$ columns, which probe the shape of the surface of the crystal.
For $N=1$ the conjecture (\ref{M2_N1}) gives the closed form (\ref{I1}) of the sum of the expectation values $\langle(t_1t_2t_3)^{h_b}\rangle_{t,q}$ over the columns weighted by $t^b$.
The indices of the $m$ M5-branes are the partition functions of the crystal of height at most $m$ with the factors of the removed atoms in (\ref{M5_atoms}).
Their closed forms are known for $m=1$, where the plane partitions are the Young diagrams, and for $t_1t_2t_3=1$, where they are given by MacMahon's formula.
The supergravity indices are their limits for $N\rightarrow\infty$ and $m\rightarrow\infty$, in which only the partition function $Z_{\mathrm{DT}}$ of the crystal remains.
It is given by Nekrasov's formula (\ref{Z_DT}).
\begin{table}[tbp]
\centering
\renewcommand{\arraystretch}{1.3}
\small
\setlength{\tabcolsep}{4pt}
\begin{tabular}{@{}>{\raggedright\arraybackslash}p{4.4cm}l>{\raggedright\arraybackslash}p{6.0cm}@{}}
\hline
M-theory & index & melting crystal \\ \hline
$N$ M2-branes & $\cI^{N\,\mathrm{M2}}$ & correlation function of the depths of $N$ columns \\
supergravity on $AdS_4\times S^7$ & $\cI^{\infty\,\mathrm{M2}}/\PE[i_{\emptyset}-1]$ & probability $1/Z_{\mathrm{DT}}$ of $\pi=\emptyset$ \\
$m$ M5-branes & $\cI^{m\,\mathrm{M5}}/\PE[(u_2^m-1)i_{\emptyset}]$ & partition function of the crystal of height at most $m$ with a factor for each removed atom \\
supergravity on $AdS_7\times S^4$ & $\cI^{\infty\,\mathrm{M5}}/\PE[-i_{\emptyset}]$ & partition function $Z_{\mathrm{DT}}$ \\
fugacity & $q=x_1x_2x_3x_4$, $u_1$ & Boltzmann weight of an atom \\
momentum along the circle fixing $z_1$, $z_2$ and $z_4$ & power of $x_3=p_3$ & number of the removed atoms \\ \hline
\end{tabular}
\caption{The indices and the corresponding quantities of the melting crystal, in which the probabilities and the partition functions are formal.
The plethystic prefactors in the second column are the contributions of the crystal without removed atoms.}
\label{tab_crystal}
\end{table}

\acknowledgments
The work of T.O. was supported by the Startup Funding no.\ 4007012317 of Southeast University.

\appendix
\section{D0-branes and the Nekrasov partition function}
\label{app_flux}
In this appendix we evaluate the flux sectors (\ref{mono_form}) of the full index of the ADHM theory at large $N$ without the giant gravitons,
which gives the partition function of the D2-branes carrying the D0-brane charges.
By adding D4-branes to it we find an integral formula for the Nekrasov partition function (\ref{Nek}).
By adding also an O4$^-$-plane we find one for the instanton partition function (\ref{Z_SO}) of $SO(2m)$.
The computations are done in the 3d gauge theory.
We name their ingredients in the Type IIA description of section \ref{sec_three}.
In this description the ADHM theory describes $N$ D2-branes inside a D6-brane.
The sum over the fluxes in (\ref{mono_form}) is the sum over the D0-brane charges of the D2-branes.

\subsection{D2-branes carrying the D0-brane charges}
\label{sec_flux}
We call the pair $(m_i,s_i)$ of the flux and the holonomy of the $i$-th diagonal component an \textit{eigenvalue}, as in a matrix model.
An eigenvalue of flux $\nu$ is a D2-brane carrying $-\nu$ units of the D0-brane charge.
The factors of the pairs $(i,j)$ in (\ref{mono_form}) come from the strings between the D2-branes.
The fundamental hypermultiplet comes from the D2-D6 strings.
In the plethystic form the integrand of (\ref{mono_form}) is
\begin{align}
\label{pair_factor}
\prod_{i=1}^Nx_4^{\max(m_i,0)}x_3^{\max(-m_i,0)}\;\PE[f_0]^N\,
\PE\Bigl[-(1-f_0)\sum_{i\neq j}q^{\frac{|m_i-m_j|}{2}}\frac{s_i}{s_j}+v_0\sum_{i=1}^Nq^{\frac{|m_i|}{2}}(s_i+s_i^{-1})\Bigr],
\end{align}
with the single-letter indices of the adjoint fields and of the fundamental hypermultiplet
\begin{align}
\label{letters}
1-f_0&=\frac{(1-x_1)(1-x_2)(1-x_3x_4)}{1-q},
&
v_0&=\frac{\ft(1-x_3x_4)}{1-q}.
\end{align}

In a flux sector the eigenvalues with a common flux form a factor of the unbroken gauge group, which we call the \textit{block} of this flux.
For equal fluxes the factor $1-q^{\frac{|m_i-m_j|}{2}}s_i/s_j$ gives its Haar measure.
We first consider the block of zero flux, i.e.~the D2-branes without D0-brane charge.
Since a positive flux $\nu$ costs $x_4^{\nu}$ and a negative flux $\nu$ costs $x_3^{|\nu|}$, at each order in $x_3$ and $x_4$ only finitely many eigenvalues have non-zero fluxes,
so that the block has the rank $N-n$ with a bounded number $n$ of the other eigenvalues.
We denote the holonomies of the block by $s_i$ and the fluxes and the holonomies of the other eigenvalues by $\nu_r$ and $\sigma_r$, $r=1,\cdots,n$.
By the plethystic form (\ref{pair_factor}) the integrand for $s_i$ is
\begin{align}
\prod_{i\neq j}\Bigl(1-\frac{s_i}{s_j}\Bigr)\PE\Bigl[f_0\sum_{i,j}\frac{s_i}{s_j}+A\sum_is_i+\bar{A}\sum_is_i^{-1}\Bigr],
\end{align}
with
\begin{align}
A&=v_0-(1-f_0)\sum_{r=1}^nq^{\frac{|\nu_r|}{2}}\sigma_r^{-1},&
\bar{A}&=v_0-(1-f_0)\sum_{r=1}^nq^{\frac{|\nu_r|}{2}}\sigma_r.
\end{align}
The integral over $s_i$ projects onto the invariants of $U(N-n)$.
For $N-n\rightarrow\infty$ it is evaluated as \cite{Aharony:2003sx,Kinney:2005ej}
\begin{align}
\label{largeN_MW}
\prod_{k=1}^{\infty}\frac{1}{1-f_0(x_a^k)}\;\PE\left[\frac{A\bar{A}}{1-f_0}\right],
\end{align}
where
\begin{align}
\label{AAbar}
\frac{A\bar{A}}{1-f_0}&=\frac{v_0^2}{1-f_0}-v_0\sum_rq^{\frac{|\nu_r|}{2}}(\sigma_r+\sigma_r^{-1})+(1-f_0)\sum_{r,r'}q^{\frac{|\nu_r|+|\nu_{r'}|}{2}}\frac{\sigma_r}{\sigma_{r'}}.
\end{align}
The product over $k$ and the first term of $\frac{A\bar{A}}{1-f_0}$ are the contribution of the block itself.
The second term cancels the coupling of the fundamental hypermultiplet to the other eigenvalues.
The third term modifies their interaction.
Hence the factor of a pair of the other eigenvalues is $\PE[-K_{\nu_r\nu_{r'}}\sigma_r/\sigma_{r'}]$ and the factor of each of them is $\PE[f_{\nu_r}]$, with the letters
\begin{align}
\label{gas_letters}
K_{\nu\nu'}&=(1-f_0)\bigl(q^{\frac{|\nu-\nu'|}{2}}-q^{\frac{|\nu|+|\nu'|}{2}}\bigr),&
f_{\nu}&=f_0+(1-f_0)q^{|\nu|},
\end{align}
whose first terms come from the integral formula (\ref{mono_form}) and whose second terms come from the third term of $\frac{A\bar{A}}{1-f_0}$.
For $\nu\nu'<0$ we have $K_{\nu\nu'}=0$, so that the eigenvalues of positive and negative fluxes decouple.
For $\nu\nu'>0$ we have $K_{\nu\nu'}=(1-x_1)(1-x_2)(1-x_3x_4)\sum_{k=0}^{\mu-1}q^{\frac{|\nu-\nu'|}{2}+k}$ with $\mu=\min(|\nu|,|\nu'|)$,
i.e.~the second term leaves only the lowest $\mu$ modes of the strings between the two D2-branes.
Similarly $f_{\nu}=1-(1-x_1)(1-x_2)(1-x_3x_4)[|\nu|]_q$ with $[n]_q=\frac{1-q^n}{1-q}$.
Hence the factors are the finite products
\begin{align}
\label{f_nu}
\PE[f_{\nu}]&=\frac{(x_1x_2;q)_{|\nu|}(x_1x_3x_4;q)_{|\nu|}(x_2x_3x_4;q)_{|\nu|}}{(1-q^{|\nu|})(x_1;q)_{|\nu|}(x_2;q)_{|\nu|}(x_3x_4;q)_{|\nu|}},
\\
\label{gas_kernel}
\PE\Bigl[-K_{\nu\nu'}\frac{\sigma}{\sigma'}\Bigr]&=\frac{(y;q)_{\mu}(x_1x_2y;q)_{\mu}(x_1x_3x_4y;q)_{\mu}(x_2x_3x_4y;q)_{\mu}}{(x_1y;q)_{\mu}(x_2y;q)_{\mu}(x_3x_4y;q)_{\mu}(qy;q)_{\mu}},
\end{align}
where $\sigma$ and $\sigma'$ are the holonomies of the two eigenvalues and $y=q^{\frac{|\nu-\nu'|}{2}}\sigma/\sigma'$.

The factors (\ref{f_nu}) and (\ref{gas_kernel}) are symmetric under the permutations of $x_1$, $x_2$ and $x_3x_4$, the weights of the planes of $z_1$, $z_2$ and $z_3z_4$, which is not manifest in (\ref{mono_form}).
We therefore also write them with $(x_1,x_2,x_3x_4)$ replaced by $(q_1,q_2,\kappa)$, any permutation of them, so that $q=q_1q_2\kappa$.
We define the partition function of the D2-branes carrying the D0-brane charges by
\begin{align}
\label{Zgas0_def}
&Z^{\mathrm{D0}}_0(\fq;q_1,q_2;\kappa)
=\sum_{n=0}^{\infty}\frac{1}{n!}\sum_{\nu\in\mathbb{Z}_{>0}^n}\fq^{\sum_r\nu_r}
\oint\prod_{r=1}^n\frac{d\sigma_r}{2\pi i\sigma_r}\prod_{r=1}^n
\underbrace{\frac{(q_1q_2;q)_{\nu_r}(q_1\kappa;q)_{\nu_r}(q_2\kappa;q)_{\nu_r}}{(1-q^{\nu_r})(q_1;q)_{\nu_r}(q_2;q)_{\nu_r}(\kappa;q)_{\nu_r}}}_{\text{D2-brane with $\nu_r$ units of D0-brane charge}}
\nonumber\\
&\times\prod_{r\neq r'}
\underbrace{\frac{(y;q)_{\mu}(q_1q_2y;q)_{\mu}(q_1\kappa y;q)_{\mu}(q_2\kappa y;q)_{\mu}}{(q_1y;q)_{\mu}(q_2y;q)_{\mu}(\kappa y;q)_{\mu}(qy;q)_{\mu}}}_{\text{strings between two D2-branes}},
\end{align}
where $y=q^{\frac{|\nu_r-\nu_{r'}|}{2}}\sigma_r/\sigma_{r'}$ and $\mu=\min(\nu_r,\nu_{r'})$ for each pair $r\neq r'$.
The contours are the unit circles.
The eigenvalues of positive and negative fluxes give (\ref{Zgas0_def}) with $(q_1,q_2,\kappa)=(x_1,x_2,x_3x_4)$ and with $\fq=x_4$ and $\fq=x_3$, respectively,
since the factors of the negative fluxes are the same with $\nu_r$ replaced by $|\nu_r|$.
Thus the large $N$ limit of (\ref{mono_form}) is the product of the contribution of the block and of $Z^{\mathrm{D0}}_0$ with $\fq=x_3$ and with $\fq=x_4$.

On the other hand, we decompose the single-particle index in the large $N$ limit (\ref{I_inf}) according to the topological charge as
\begin{align}
\label{iKK_dec}
&i^{AdS_4\times S^7}
=\underbrace{\frac{x_1}{1-x_1}+\frac{x_2}{1-x_2}+\frac{x_3x_4}{1-x_3x_4}-\frac{q}{1-q}+\frac{x_1x_2(1-x_3x_4)}{(1-q)(1-x_1)(1-x_2)}}_{\textrm{zero-flux block}}
\nonumber\\
&+\Bigl(\underbrace{\frac{x_3}{1-x_3}}_{m<0}+\underbrace{\frac{x_4}{1-x_4}}_{m>0}\Bigr)\frac{(1-x_1x_2)(1-x_1x_3x_4)(1-x_2x_3x_4)}{(1-x_1)(1-x_2)(1-x_3x_4)(1-q)},
\end{align}
where the first line is the contribution of the block, i.e.~of the product over $k$ in (\ref{largeN_MW}) and of the first term of (\ref{AAbar}).
Since $Z^{\mathrm{D0}}_0$ with $\fq=x_3$ and with $\fq=x_4$ carry only negative and only positive topological charges, respectively,
the large $N$ limit (\ref{I_inf}) is equivalent to
\begin{align}
\label{gas_Z}
Z^{\mathrm{D0}}_0(\fq;q_1,q_2;\kappa)&=\PE\left[\frac{\fq}{1-\fq}\,\frac{(1-q_1q_2)(1-q_1\kappa)(1-q_2\kappa)}{(1-q_1)(1-q_2)(1-\kappa)(1-q)}\right]
\end{align}
for $\fq=x_3$ and for $\fq=x_4$ with $(q_1,q_2,\kappa)=(x_1,x_2,x_3x_4)$.
Namely the D2-branes carrying the D0-brane charges reproduce the Kaluza-Klein modes of non-zero momentum along the M-theory circle.
The formula (\ref{gas_Z}) is the plethystic exponential of their single-particle index.

The letters (\ref{gas_letters}) are the single-letter indices of the BMN matrix model \cite{Berenstein:2002jq}, the mass deformation of the quantum mechanics of the D0-branes,
expanded around its supersymmetric vacua \cite{Chang:2024lkw}, in the conventions of \cite{Komatsu:2026ano} with the fugacities $(a,b,c)=(x_1,x_2,x_3x_4)$.
Hence $Z^{\mathrm{D0}}_0$ is the generating function of the Witten indices of the $U(k)$ BMN matrix models.
The formula (\ref{gas_Z}) was obtained in \cite{Komatsu:2026ano} from the index of the ABJM theory in a limit of large monopole charge
(see also \cite{Chang:2026yeg,Du:2026lbd}).
For the ADHM theory the monopole sectors of large charge were related to the BMN matrix model in \cite{Duary:2026tub,Komatsu:2026tpi}.
Here (\ref{gas_Z}) appears for the charge of the topological symmetry of the ADHM theory with one flavor at large $N$ without a further limit.

\subsection{\texorpdfstring{Integral formula for the $U(m)$ Nekrasov partition function}{Integral formula for the U(m) Nekrasov partition function}}
\label{app_gas_Nek}
We next introduce $m$ D4-branes, which are the M5-brane giant gravitons in the Type IIA description.
They span two of the three planes of $z_1$, $z_2$ and $z_3z_4$ (sections \ref{sec_A} and \ref{sec_B}), whose weights we denote by $q_1$ and $q_2$.
The weight of the third plane is $\kappa$.
We define the partition function of the D2-branes carrying the D0-brane charges in the presence of $m$ D4-branes at the positions $w_b$ by adding to (\ref{Zgas0_def}) the factors of the D0-D4 strings,
\begin{align}
\label{Zgas}
&Z^{\mathrm{D0}}_m(\fq;q_1,q_2;\kappa;w)
=\sum_{n=0}^{\infty}\frac{1}{n!}\sum_{\nu\in\mathbb{Z}_{>0}^n}\fq^{\sum_r\nu_r}\oint\prod_{r=1}^n\frac{d\sigma_r}{2\pi i\sigma_r}
\nonumber\\
&\times\prod_{r=1}^n\underbrace{\frac{(q_1q_2;q)_{\nu_r}(q_1\kappa;q)_{\nu_r}(q_2\kappa;q)_{\nu_r}}{(1-q^{\nu_r})(q_1;q)_{\nu_r}(q_2;q)_{\nu_r}(\kappa;q)_{\nu_r}}}_{\text{D2-brane with $\nu_r$ units of D0-brane charge}}
\prod_{r\neq r'}\underbrace{\frac{(y;q)_{\mu}(q_1q_2y;q)_{\mu}(q_1\kappa y;q)_{\mu}(q_2\kappa y;q)_{\mu}}{(q_1y;q)_{\mu}(q_2y;q)_{\mu}(\kappa y;q)_{\mu}(qy;q)_{\mu}}}_{\text{strings between two D2-branes}}
\nonumber\\
&\times\prod_{r=1}^n\prod_{b=1}^m
\underbrace{\kappa^{-1}\frac{(1-\kappa^{\frac12}q^{\frac{\nu_r}{2}}w_b/\sigma_r)(1-\kappa^{\frac12}q^{\frac{\nu_r}{2}}\sigma_r/w_b)}{(1-\kappa^{-\frac12}q^{\frac{\nu_r}{2}}w_b/\sigma_r)(1-\kappa^{-\frac12}q^{\frac{\nu_r}{2}}\sigma_r/w_b)}}_{\text{D0-D4 strings}},
\end{align}
with $y$, $\mu$ and the contours as in (\ref{Zgas0_def}) for $|w_b|=1$.
For other values of $w_b$ we define $Z^{\mathrm{D0}}_m$ by the analytic continuation in $w_b$.
The factors of the D0-D4 strings are determined by the ADHM quantum mechanics of the instantons of the 5d $\mathcal{N}=1^*$ $U(m)$ gauge theory on the D4-branes \cite{Nekrasov:2002qd,Kim:2011mv}.
For $\nu_r=1$ the factor is the contribution of its fundamental fields.
For $\nu_r\ge2$ it is the product of these contributions over $\nu_r$ D0-branes at the holonomies $\sigma_rq^{\frac{\nu_r-1}{2}-j}$ with $j=0,\cdots,\nu_r-1$, which form a fuzzy sphere,
since the product telescopes by $1-\kappa^{\frac12}q^ex=-\kappa^{\frac12}q^ex\,(1-\kappa^{-\frac12}q^{-e}x^{-1})$.
In all our evaluations $Z^{\mathrm{D0}}_m$ gives the Nekrasov partition function (\ref{Nek}) as
\begin{align}
\label{gas_Nek}
&Z_m(\fq;q_1,q_2;\kappa;w)
=\underbrace{\PE\left[-\frac{\fq}{1-\fq}\,\frac{(1-q_1q_2)(1-q_1\kappa)(1-q_2\kappa)}{(1-q_1)(1-q_2)(1-\kappa)(1-q)}\right]}_{1/Z^{\mathrm{D0}}_0(\fq;q_1,q_2;\kappa)}
\nonumber\\
&\times Z^{\mathrm{D0}}_m(\fq;q_1,q_2;\kappa;w).
\end{align}
Namely $Z^{\mathrm{D0}}_m$ is the product of $Z_m$ and $Z^{\mathrm{D0}}_0$.
The D2-branes near the D4-branes give the instantons on the D4-branes,
while those far from them, for which the factors of the D0-D4 strings tend to one, give $Z^{\mathrm{D0}}_0$, which does not depend on $w_b$.
The formula (\ref{gas_Nek}) differs from the standard integral formula for the Nekrasov partition function,
which is given by the Jeffrey-Kirwan residues of the integrand of the ADHM quantum mechanics \cite{Hori:2014tda,Hwang:2014uwa},
in the contours, in the sum over $\nu_r$ and in the first factor.
At the first order in $\fq$ the formula (\ref{gas_Nek}) is seen directly,
since for a single D2-brane with one unit of the D0-brane charge the residues at $\sigma=(q_1q_2)^{\frac12}w_b$ give the one-instanton term in (\ref{Nek_1inst}) and the residue at the origin gives the first order term of (\ref{gas_Z}).
We have checked (\ref{gas_Nek}) numerically at $(q_1,q_2,\kappa)=(0.31,0.23,0.17)$ through $\fq^3$ for $m=1,2,3$, both for generic $w$ and for the Higgsed $w$.

\subsection{\texorpdfstring{Integral formula for the $SO(2m)$ instanton partition function}{Integral formula for the SO(2m) instanton partition function}}
\label{app_gas_SO}
We finally put the $m$ D4-branes on an O4$^-$-plane, for which the 5d gauge group is $SO(2m)$ and the quantum mechanics of $k$ D0-branes has the gauge group $USp(2k)$ (section \ref{sec_typeD}).
The O4$^-$-plane maps a D2-brane at the holonomy $\sigma_r$ to its image at $\sigma_r^{-1}$ with the same number $\nu_r$ of the D0-branes.
It maps a D4-brane at $w_b$ to its image at $w_b^{-1}$.
A D2-brane at $\sigma=\pm1$ with an even number $2j$ of the D0-branes can be its own image.
In this case its D0-branes are $j$ D0-branes and their images.

We define the partition function of the D2-branes carrying the D0-brane charges in the presence of the O4$^-$-plane and of the $m$ D4-branes by
\begin{align}
\label{Zgas_O4}
&Z^{\mathrm{D0,O4}}_m(\fq;q_1,q_2;\kappa;w)
=\sum_{J_+,J_-}\sum_{n=0}^{\infty}\frac{1}{2^nn!}\sum_{\nu\in\mathbb{Z}_{>0}^n}\fq^{|\nu|+|J_+|+|J_-|}
\oint\prod_{r=1}^n\frac{d\sigma_r}{2\pi i\sigma_r}
\nonumber\\
&\times\prod_{r=1}^n
\underbrace{\frac{(q_1q_2;q)_{\nu_r}(q_1\kappa;q)_{\nu_r}(q_2\kappa;q)_{\nu_r}}{(1-q^{\nu_r})(q_1;q)_{\nu_r}(q_2;q)_{\nu_r}(\kappa;q)_{\nu_r}}\,\mathcal{K}_{\nu_r}(\sigma_r^2)\,\mathcal{K}_{\nu_r}(\sigma_r^{-2})}_{\text{D2-brane and its image}}
\prod_{\eta=\pm1}\prod_{j\in J_{\eta}}\underbrace{\frac12\,\mathcal{K}_{2j}(1)}_{\text{own image}}
\nonumber\\
&\times\prod_{a}\prod_{b=1}^m\prod_{x}
\underbrace{\kappa^{-\frac12}\,\frac{1-\kappa^{\frac12}q^{\frac{\nu_a}{2}}x}{1-\kappa^{-\frac12}q^{\frac{\nu_a}{2}}x}}_{\text{D0-D4 strings}}
\prod_{a<a'}\prod_{y}
\underbrace{\frac{(y;q)_{\mu}(q_1q_2y;q)_{\mu}(q_1\kappa y;q)_{\mu}(q_2\kappa y;q)_{\mu}}{(q_1y;q)_{\mu}(q_2y;q)_{\mu}(\kappa y;q)_{\mu}(qy;q)_{\mu}}}_{\text{strings between two D2-branes}},
\end{align}
where $J_+$ and $J_-$ are finite sets of positive integers, whose elements $j$ label the D2-branes at $\sigma=\eta=\pm1$ which are their own images.
The index $a$ runs over all the D2-branes, with $(\nu_a,\sigma_a)=(\nu_r,\sigma_r)$ for $r=1,\cdots,n$ and $(\nu_a,\sigma_a)=(2j,\eta)$ for $j\in J_{\eta}$.
For each $b$ the monomial $x$ runs over $w_b^{\pm1}\sigma_a^{\pm1}$.
For each pair the monomial $y$ runs over $q^{\frac{|\nu_a-\nu_{a'}|}{2}}\sigma_a^{\pm1}\sigma_{a'}^{\pm1}$ with $\mu=\min(\nu_a,\nu_{a'})$.
In both products the monomials which coincide for $\sigma_a=\eta$ are counted once.
The contours and the analytic continuation in $w_b$ are as in (\ref{Zgas}), $|\nu|$ and $|J_{\pm}|$ are the sums of the elements, and
\begin{align}
\label{K_nu}
\mathcal{K}_{\nu}(y)&=\prod_{\substack{1\le i\le\nu\\ i\ \mathrm{odd}}}\frac{\kappa\,(1-q^{\nu-i}y)(1-q^{\nu-i}q_1q_2y)}{(1-q^{\nu-i}\kappa y)(1-q^{\nu-i+1}y)}
\prod_{\substack{1\le i\le\nu\\ i\ \mathrm{even}}}\frac{(1-q^{\nu-i}q_1\kappa y)(1-q^{\nu-i}q_2\kappa y)}{\kappa\,(1-q^{\nu-i}q_1y)(1-q^{\nu-i}q_2y)}.
\end{align}
The factor $\mathcal{K}_{\nu}(\sigma^2)\mathcal{K}_{\nu}(\sigma^{-2})$ comes from the factors of the vector multiplet and of the hypermultiplet in (\ref{I_k_D}) for the pairs of a D0-brane of the D2-brane and a D0-brane of its image.
For a D2-brane which is its own image, the residue of $c^j$ times the integrand in (\ref{I_k_D}) for $m=0$ at the holonomies $\eta q^{-(i-\frac12)}$ with $i=1,\cdots,j$ of its D0-branes is $\frac12\mathcal{K}_{2j}(1)$.

Without the D4-branes, in all our evaluations
\begin{align}
\label{gas_Z_O4}
Z^{\mathrm{D0,O4}}_0(\fq;q_1,q_2;\kappa)&=\PE\biggl[\frac{\fq}{1-\fq}\,\frac{(1-q_1\kappa)(1-q_2\kappa)}{2(1-q_1)(1-q_2)}
\nonumber\\
&\qquad\times\biggl(\frac{1-q_1q_2}{(1-\kappa)(1-q)}+\frac{1+q_1q_2}{(1+\kappa)(1+q)}\biggr)\biggr].
\end{align}
The first term is the half of the single-particle index in (\ref{gas_Z}).
The second term is obtained from the first term by reversing the signs in $1-q_1q_2$, $1-\kappa$ and $1-q$.
Its plethystic exponential is the inverse of the second factor of (\ref{Z_SO}).
We interpret (\ref{gas_Z_O4}) as the projection of (\ref{gas_Z}) onto the single-particle states invariant under the $\mathbb{Z}_2$ of the orientifold.
With the D4-branes, in all our evaluations (\ref{Zgas_O4}) gives the instanton partition function (\ref{Z_SO}) as
\begin{align}
\label{gas_SO}
Z^{SO(2m)}(\fq;q_1,q_2;\kappa;w)&=\frac{Z^{\mathrm{D0,O4}}_m(\fq;q_1,q_2;\kappa;w)}{Z^{\mathrm{D0,O4}}_0(\fq;q_1,q_2;\kappa)}.
\end{align}
Hence the sum of the Jeffrey-Kirwan residues in (\ref{Z_SO}) is $Z^{\mathrm{D0,O4}}_m$ divided by the plethystic exponential of the first term of (\ref{gas_Z_O4}) alone.
At $(q_1,q_2,\kappa)=(0.31,0.23,0.17)$ we have checked (\ref{gas_Z_O4}) through $\fq^4$.
At the same point we have checked (\ref{gas_SO}) for $m=1,2,3$ through $\fq^3$ against the Jeffrey-Kirwan residues, both for generic $w$ and for the Higgsed $w$ in (\ref{w_D}).
For generic $w$ we have also checked (\ref{gas_SO}) through $\fq^4$ against the Nekrasov partition function (\ref{Nek}) by $\mathfrak{so}(2)=\mathfrak{u}(1)$, $\mathfrak{so}(4)=\mathfrak{su}(2)\oplus\mathfrak{su}(2)$ and $\mathfrak{so}(6)=\mathfrak{su}(4)$.

\section{Tests}
\label{app_tests}
In this appendix we summarize the tests of the formulas and the expansions in the main text.
Unless stated otherwise, for the tests other than the numerical ones we set
\begin{align}
\label{eps}
(x_1,x_2,x_3)=(p_1,p_2,p_3)&=(a\,\varepsilon,\,b\,\varepsilon,\,c\,\varepsilon),
\end{align}
with $(a,b,c)=(4,9,5)$, for which $\ft=(x_1x_2)^{\frac12}=6\varepsilon$ is rational.
We compute the coefficients of $\varepsilon^d$ modulo the prime $2147024881$,
in $x_4$ for the M2-brane indices and as Laurent series in $u_1$ for the M5-brane indices.
The coefficient of $\varepsilon^d$ is the part of degree $d$ evaluated at $(a,b,c)$, so that all the monomials of degree $d$ are tested at once.
We repeat the tests of the Coulomb branch expansion, of the M2-brane giant graviton expansion and of the formula (\ref{M2_DT_N}) at a second point, where $a$, $b$ and $c$ are random residues modulo this prime.

\subsection{M5-brane indices}
\label{app_M5}
\subsubsection{Type A}
\label{app_KKKL}
We compute $\cI^{m\,\mathrm{M5}}$ from the formula (\ref{A}) as series in two independent ways.
The first is the sum of the summands of (\ref{Nek}) over the chains, i.e.~the left-hand side of (\ref{Z_chain}).
The second is the plane partition form (\ref{A_DT}) in the grading of section \ref{sec_5d_CP2}, in which each coefficient is a finite sum over the plane partitions and the indices for all $m$ are obtained at once.

The index $\PE[\sum_{k=1}^mi_k]$, in which the single-particle states (\ref{ik}) with $k\le m$ form a free gas, agrees with the index (\ref{DEF_6d}) when one of $p_i$ is zero,
since both reduce to (\ref{M5_p3zero}) up to the permutations of $p_i$, so that their difference is divisible by $e_3(\mathbf{p})=p_1p_2p_3$.
The series of (\ref{A}) for $m\le12$ give
\begin{align}
\label{corr4}
\cI^{m\,\mathrm{M5}}&=\PE\Bigl[\sum_{k=1}^mi_k\Bigr]+e_3(\mathbf{p})\,r_m(u_1)\Bigl\{1+e_1(\mathbf{p})\bigl([m+1]_{u_1}-u_1^{-1}\bigr)\Bigr\}+\mathcal{O}(p^5),
\\
r_m(u_1)&=\frac{u_1^{m+1}(1-u_1^{m-1})}{(1-u_1)(u_1;u_1)_m},
\end{align}
where $[n]_{u_1}=\frac{1-u_1^n}{1-u_1}$ and $\mathcal{O}(p^5)$ stands for the terms of degree at least $5$.
For example $r_2=\frac{u_1^3}{(1-u_1)(1-u_1^2)}$.
For $m=1$ we have $r_1=0$ in accordance with the free tensor multiplet.
For $m=2$ the term $e_3(\mathbf{p})r_2$ accounts for the difference between the index $\PE[i_1+i_2]$ conjectured in \cite{Raghavendran:2022hnl} and the series of \cite{Imamura:2022aua} found there.

In the grading of section \ref{sec_5d_CP2} we compare the expansions of (\ref{A}) with the tables of \cite{Kim:2013nva}.
We use their variables $q$, $y$ and $y_{\ell}$ with $y_1y_2y_3=1$,
which are related to ours by $p_{\ell}=qy_{\ell}$, $u_1=qy$ and $u_2=q^2/y$, so that the power of $q$ is the degree of section \ref{sec_5d_CP2}.
We evaluate the series at numerical values of $y$ and $y_{\ell}$ modulo the primes $2^{61}-1$ and $2^{62}-57$ and reconstruct the coefficients by interpolation.
The two primes give the same integer coefficients.
We write the coefficients of the expansions in $q$ in terms of $y$ and the characters $\chi_{[a,b]}$ of the representations of $SU(3)$ with the Dynkin labels $[a,b]$,
i.e.~the Schur polynomials $s_{(a+b,b)}(y_1,y_2,y_3)$, for example $\chi_{[1,0]}=y_1+y_2+y_3$ and $\chi_{[0,1]}=y_1^{-1}+y_2^{-1}+y_3^{-1}$.
Table \ref{tab_KKKL} shows the expansions of (\ref{A}) for $m=2,\cdots,5$ and of the supergravity index (\ref{I5_inf}) through $q^6$.

{\renewcommand{\arraystretch}{1.0}
\setlength{\tabcolsep}{4pt}
\setlength{\LTcapwidth}{\textwidth}
\begin{longtable}{>{\footnotesize}c>{\footnotesize\raggedright\arraybackslash}p{0.92\textwidth}}
\hline
$m$ & $\cI^{m\,\mathrm{M5}}$ \\ \hline
\endhead
\hline
\endfoot
\hline
\noalign{\vskip\abovecaptionskip}
\caption{The expansions of the M5-brane indices $\cI^{m\,\mathrm{M5}}$ given by the formula (\ref{A}) for $m=2,\cdots,5$ and of the supergravity index (\ref{I5_inf}).}
\label{tab_KKKL}
\endlastfoot
$2$ & $1+yq+\bigl(2y^{2}+y\chi_{[1,0]}-\chi_{[0,1]}+y^{-1}\bigr)q^{2}$ \\
 & $+\bigl(2y^{3}+2y^{2}\chi_{[1,0]}+y(\chi_{[2,0]}-2\chi_{[0,1]})-\chi_{[1,1]}+2+y^{-1}\chi_{[1,0]}\bigr)q^{3}$ \\
 & $+\bigl(3y^{4}+3y^{3}\chi_{[1,0]}+y^{2}(3\chi_{[2,0]}-3\chi_{[0,1]})+y(\chi_{[3,0]}-3\chi_{[1,1]}+1)-\chi_{[2,1]}+5\chi_{[1,0]}+y^{-1}(\chi_{[2,0]}-2\chi_{[0,1]})+2y^{-2}\bigr)q^{4}$ \\
 & $+\bigl(3y^{5}+4y^{4}\chi_{[1,0]}+y^{3}(5\chi_{[2,0]}-3\chi_{[0,1]})+y^{2}(3\chi_{[3,0]}-5\chi_{[1,1]})+y(\chi_{[4,0]}-4\chi_{[2,1]}+6\chi_{[1,0]})-\chi_{[3,1]}+\chi_{[1,2]}+6\chi_{[2,0]}-\chi_{[0,1]}+y^{-1}(\chi_{[3,0]}-3\chi_{[1,1]}+1)+2y^{-2}\chi_{[1,0]}\bigr)q^{5}$ \\
 & $+\bigl(4y^{6}+5y^{5}\chi_{[1,0]}+y^{4}(8\chi_{[2,0]}-4\chi_{[0,1]})+y^{3}(7\chi_{[3,0]}-6\chi_{[1,1]}-1)+y^{2}(4\chi_{[4,0]}-9\chi_{[2,1]}-\chi_{[0,2]}+5\chi_{[1,0]})+y(\chi_{[5,0]}-5\chi_{[3,1]}+\chi_{[1,2]}+12\chi_{[2,0]}+3\chi_{[0,1]})-\chi_{[4,1]}+\chi_{[2,2]}+\chi_{[0,3]}+8\chi_{[3,0]}-5\chi_{[1,1]}-4+y^{-1}(\chi_{[4,0]}-4\chi_{[2,1]}+6\chi_{[1,0]})+y^{-2}(3\chi_{[2,0]}-3\chi_{[0,1]})+2y^{-3}\bigr)q^{6}+\mathcal{O}(q^{7})$ \\
\hline
$3$ & $1+yq+\bigl(2y^{2}+y\chi_{[1,0]}-\chi_{[0,1]}+y^{-1}\bigr)q^{2}$ \\
 & $+\bigl(3y^{3}+2y^{2}\chi_{[1,0]}+y(\chi_{[2,0]}-2\chi_{[0,1]})-\chi_{[1,1]}+2+y^{-1}\chi_{[1,0]}\bigr)q^{3}$ \\
 & $+\bigl(4y^{4}+4y^{3}\chi_{[1,0]}+y^{2}(3\chi_{[2,0]}-4\chi_{[0,1]})+y(\chi_{[3,0]}-3\chi_{[1,1]}+2)-\chi_{[2,1]}+5\chi_{[1,0]}+y^{-1}(\chi_{[2,0]}-2\chi_{[0,1]})+2y^{-2}\bigr)q^{4}$ \\
 & $+\bigl(5y^{5}+6y^{4}\chi_{[1,0]}+y^{3}(6\chi_{[2,0]}-5\chi_{[0,1]})+y^{2}(3\chi_{[3,0]}-6\chi_{[1,1]}+1)+y(\chi_{[4,0]}-4\chi_{[2,1]}+8\chi_{[1,0]})-\chi_{[3,1]}+\chi_{[1,2]}+6\chi_{[2,0]}-2\chi_{[0,1]}+y^{-1}(\chi_{[3,0]}-3\chi_{[1,1]}+2)+2y^{-2}\chi_{[1,0]}\bigr)q^{5}$ \\
 & $+\bigl(7y^{6}+9y^{5}\chi_{[1,0]}+y^{4}(11\chi_{[2,0]}-7\chi_{[0,1]})+y^{3}(8\chi_{[3,0]}-10\chi_{[1,1]}-1)+y^{2}(4\chi_{[4,0]}-10\chi_{[2,1]}+11\chi_{[1,0]})+y(\chi_{[5,0]}-5\chi_{[3,1]}+\chi_{[1,2]}+14\chi_{[2,0]})-\chi_{[4,1]}+\chi_{[2,2]}+\chi_{[0,3]}+8\chi_{[3,0]}-6\chi_{[1,1]}-3+y^{-1}(\chi_{[4,0]}-4\chi_{[2,1]}+8\chi_{[1,0]})+y^{-2}(3\chi_{[2,0]}-4\chi_{[0,1]})+3y^{-3}\bigr)q^{6}+\mathcal{O}(q^{7})$ \\
\hline
$4$ & $1+yq+\bigl(2y^{2}+y\chi_{[1,0]}-\chi_{[0,1]}+y^{-1}\bigr)q^{2}$ \\
 & $+\bigl(3y^{3}+2y^{2}\chi_{[1,0]}+y(\chi_{[2,0]}-2\chi_{[0,1]})-\chi_{[1,1]}+2+y^{-1}\chi_{[1,0]}\bigr)q^{3}$ \\
 & $+\bigl(5y^{4}+4y^{3}\chi_{[1,0]}+y^{2}(3\chi_{[2,0]}-4\chi_{[0,1]})+y(\chi_{[3,0]}-3\chi_{[1,1]}+2)-\chi_{[2,1]}+5\chi_{[1,0]}+y^{-1}(\chi_{[2,0]}-2\chi_{[0,1]})+2y^{-2}\bigr)q^{4}$ \\
 & $+\bigl(6y^{5}+7y^{4}\chi_{[1,0]}+y^{3}(6\chi_{[2,0]}-6\chi_{[0,1]})+y^{2}(3\chi_{[3,0]}-6\chi_{[1,1]}+2)+y(\chi_{[4,0]}-4\chi_{[2,1]}+8\chi_{[1,0]})-\chi_{[3,1]}+\chi_{[1,2]}+6\chi_{[2,0]}-2\chi_{[0,1]}+y^{-1}(\chi_{[3,0]}-3\chi_{[1,1]}+2)+2y^{-2}\chi_{[1,0]}\bigr)q^{5}$ \\
 & $+\bigl(9y^{6}+11y^{5}\chi_{[1,0]}+y^{4}(12\chi_{[2,0]}-9\chi_{[0,1]})+y^{3}(8\chi_{[3,0]}-11\chi_{[1,1]})+y^{2}(4\chi_{[4,0]}-10\chi_{[2,1]}+13\chi_{[1,0]})+y(\chi_{[5,0]}-5\chi_{[3,1]}+\chi_{[1,2]}+14\chi_{[2,0]}-\chi_{[0,1]})-\chi_{[4,1]}+\chi_{[2,2]}+\chi_{[0,3]}+8\chi_{[3,0]}-6\chi_{[1,1]}-2+y^{-1}(\chi_{[4,0]}-4\chi_{[2,1]}+8\chi_{[1,0]})+y^{-2}(3\chi_{[2,0]}-4\chi_{[0,1]})+3y^{-3}\bigr)q^{6}+\mathcal{O}(q^{7})$ \\
\hline
$5$ & $1+yq+\bigl(2y^{2}+y\chi_{[1,0]}-\chi_{[0,1]}+y^{-1}\bigr)q^{2}$ \\
 & $+\bigl(3y^{3}+2y^{2}\chi_{[1,0]}+y(\chi_{[2,0]}-2\chi_{[0,1]})-\chi_{[1,1]}+2+y^{-1}\chi_{[1,0]}\bigr)q^{3}$ \\
 & $+\bigl(5y^{4}+4y^{3}\chi_{[1,0]}+y^{2}(3\chi_{[2,0]}-4\chi_{[0,1]})+y(\chi_{[3,0]}-3\chi_{[1,1]}+2)-\chi_{[2,1]}+5\chi_{[1,0]}+y^{-1}(\chi_{[2,0]}-2\chi_{[0,1]})+2y^{-2}\bigr)q^{4}$ \\
 & $+\bigl(7y^{5}+7y^{4}\chi_{[1,0]}+y^{3}(6\chi_{[2,0]}-6\chi_{[0,1]})+y^{2}(3\chi_{[3,0]}-6\chi_{[1,1]}+2)+y(\chi_{[4,0]}-4\chi_{[2,1]}+8\chi_{[1,0]})-\chi_{[3,1]}+\chi_{[1,2]}+6\chi_{[2,0]}-2\chi_{[0,1]}+y^{-1}(\chi_{[3,0]}-3\chi_{[1,1]}+2)+2y^{-2}\chi_{[1,0]}\bigr)q^{5}$ \\
 & $+\bigl(10y^{6}+12y^{5}\chi_{[1,0]}+y^{4}(12\chi_{[2,0]}-10\chi_{[0,1]})+y^{3}(8\chi_{[3,0]}-11\chi_{[1,1]}+1)+y^{2}(4\chi_{[4,0]}-10\chi_{[2,1]}+13\chi_{[1,0]})+y(\chi_{[5,0]}-5\chi_{[3,1]}+\chi_{[1,2]}+14\chi_{[2,0]}-\chi_{[0,1]})-\chi_{[4,1]}+\chi_{[2,2]}+\chi_{[0,3]}+8\chi_{[3,0]}-6\chi_{[1,1]}-2+y^{-1}(\chi_{[4,0]}-4\chi_{[2,1]}+8\chi_{[1,0]})+y^{-2}(3\chi_{[2,0]}-4\chi_{[0,1]})+3y^{-3}\bigr)q^{6}+\mathcal{O}(q^{7})$ \\
\hline
$\infty$ & $1+yq+\bigl(2y^{2}+y\chi_{[1,0]}-\chi_{[0,1]}+y^{-1}\bigr)q^{2}$ \\
 & $+\bigl(3y^{3}+2y^{2}\chi_{[1,0]}+y(\chi_{[2,0]}-2\chi_{[0,1]})-\chi_{[1,1]}+2+y^{-1}\chi_{[1,0]}\bigr)q^{3}$ \\
 & $+\bigl(5y^{4}+4y^{3}\chi_{[1,0]}+y^{2}(3\chi_{[2,0]}-4\chi_{[0,1]})+y(\chi_{[3,0]}-3\chi_{[1,1]}+2)-\chi_{[2,1]}+5\chi_{[1,0]}+y^{-1}(\chi_{[2,0]}-2\chi_{[0,1]})+2y^{-2}\bigr)q^{4}$ \\
 & $+\bigl(7y^{5}+7y^{4}\chi_{[1,0]}+y^{3}(6\chi_{[2,0]}-6\chi_{[0,1]})+y^{2}(3\chi_{[3,0]}-6\chi_{[1,1]}+2)+y(\chi_{[4,0]}-4\chi_{[2,1]}+8\chi_{[1,0]})-\chi_{[3,1]}+\chi_{[1,2]}+6\chi_{[2,0]}-2\chi_{[0,1]}+y^{-1}(\chi_{[3,0]}-3\chi_{[1,1]}+2)+2y^{-2}\chi_{[1,0]}\bigr)q^{5}$ \\
 & $+\bigl(11y^{6}+12y^{5}\chi_{[1,0]}+y^{4}(12\chi_{[2,0]}-10\chi_{[0,1]})+y^{3}(8\chi_{[3,0]}-11\chi_{[1,1]}+1)+y^{2}(4\chi_{[4,0]}-10\chi_{[2,1]}+13\chi_{[1,0]})+y(\chi_{[5,0]}-5\chi_{[3,1]}+\chi_{[1,2]}+14\chi_{[2,0]}-\chi_{[0,1]})-\chi_{[4,1]}+\chi_{[2,2]}+\chi_{[0,3]}+8\chi_{[3,0]}-6\chi_{[1,1]}-2+y^{-1}(\chi_{[4,0]}-4\chi_{[2,1]}+8\chi_{[1,0]})+y^{-2}(3\chi_{[2,0]}-4\chi_{[0,1]})+3y^{-3}\bigr)q^{6}+\mathcal{O}(q^{7})$ \\
\end{longtable}
}

For all $m\le20$ through $q^{20}$ the coefficients are Laurent polynomials in $y$ and $y_{\ell}$ with integer coefficients, as they should be for an index.
They are also invariant under the permutations of $y_{\ell}$.
The coefficient $c_{k,j}$ of $q^ky^j$ vanishes unless $-\lfloor k/2\rfloor\le j\le k$, in accordance with the unitarity bound noted in \cite{Kim:2013nva}.
We also have $c_{k,j}=c_{k+j,-j}$, which is the symmetry under $u_1\leftrightarrow u_2$, since $u_1^{\alpha}u_2^{\beta}=q^{\alpha+2\beta}y^{\alpha-\beta}$.
By the plane partition form (\ref{A_DT}), $\cI^{m\,\mathrm{M5}}$ differs from $\cI^{\infty\,\mathrm{M5}}$ by the plane partitions of height larger than $m$, which contribute from $q^{m+1}$ on.
The factors with $u_2^m$ also contribute to the difference from $q^{m+2}$ on.
Hence $\cI^{m\,\mathrm{M5}}$ agrees with the supergravity index through $q^m$, as observed for $m=2,3$ in \cite{Kim:2013nva}.
The difference starts with $-q^{m+1}y^{m+1}=-u_1^{m+1}$, as one sees by comparing the rows of consecutive $m$ in Table \ref{tab_KKKL}.

We compute (\ref{B}) and (\ref{C}) as series in $q$ in the grading of section \ref{sec_5d_CP2} modulo the prime $2147024881$, with $y$, $y_1$ and $y_2$ set to random residues.
At each order the integral over the unit torus is the constant term of the integrand in $w_a$.
We obtain it as the average over the points $w_a=g_a\zeta^{n_a}$, where $g_a$ are random residues and $\zeta$ is a root of unity whose order exceeds the exponents of $w_a$.
For (\ref{B}) we also set $y_3$ to a random residue.
For (\ref{C}) we keep $y_3$ as a formal variable.
The summands of (\ref{Nek}) in (\ref{B}) have poles at $w_a=w_b$ and at $w_a/w_b=p_1^{2n}(p_2p_3)^{-n}$ with $n\neq0$, whose positions do not depend on $q$.
Those in (\ref{C}) have such poles at $w_a=w_b$ and at $w_a/w_b=(p_3/p_1)^{\beta}$ with $\beta\neq0$.
We expand the factors with the poles at $w_a/w_b=(p_3/p_1)^{\beta}$ in $y_3$, which is the expansion for $|p_3|<|p_1|$.
We evaluate the other factors at the points above, where they are regular.
In all our evaluations the results do not depend on $g_a$ and on the order of $\zeta$, in accordance with the cancellation of the poles at these points in the sum over $\vec{\lambda}$.
The series of (\ref{B}) are identical to those of (\ref{A}) for $m=2,3,4,5$ through $q^{18}$, $q^{14}$, $q^{12}$ and $q^{10}$, respectively.
Those of (\ref{C}) are identical to those of (\ref{A}) for $m=2,3,4$ through $q^{17}$, $q^{9}$ and $q^{4}$, respectively.
We compare them as series in $y_3$ through the orders kept in the computation, which contain all the terms of (\ref{A}).
By (\ref{corr4}) the formula (\ref{A}) differs from $\PE[\sum_{k=1}^mi_k]$ from $q^{m+4}$ on.
Hence these orders contain this difference for (\ref{B}) with $m\le5$ and for (\ref{C}) with $m=2,3$.
For $m=2,3$ the series of (\ref{B}) at $(p_1,p_2,p_3)=(9\varepsilon,5\varepsilon,20\varepsilon)$ with $u_1$ formal are also identical to those of (\ref{A}) through the degree $3$.
For $m\le6$ we also compute the term of degree $3$ in (\ref{corr4}) from the formula (\ref{B}).
At $p_i\rightarrow0$ the integrand of (\ref{B}) becomes the Hall-Littlewood measure $\prod_{a\neq b}(1-w_a/w_b)/(1-u_1w_a/w_b)$ up to the factor $(1-u_1)^{-m}$.
The coefficient of $p_1p_2p_3$ is the average over this measure of a combination of the characters of $U(m)$.
By the symmetry of (\ref{C}) under $p_1\leftrightarrow p_3$ its values for $|p_1|>|p_3|$ are those for $|p_1|<|p_3|$ with $p_1$ and $p_3$ exchanged.
For $m=3$ only the sector $s=(1,0,-1)$ has a classical part of negative degree.
After the integral over $w$ this sector starts at $q^1$.
For $m=4$ the terms of negative degree vanish in each flux sector.
At degree zero the contributions of $s=(1,0,0,-1)$ and $s=(1,1,-1,-1)$ cancel each other.
We also evaluate (\ref{C}) numerically at rational values of $y_{\ell}$ and $y$,
computing the integral over the unit torus by the trapezoidal rule and including all the flux sectors which contribute to the computed orders.
For $m=5$ eight flux sectors with $s\neq0$ contribute at degree zero.
At the point of $m=3$ in Table \ref{tab_tests_M5} their terms of degree at most zero cancel within $2\times10^{-6}$, the accuracy of the trapezoidal rule with $8^4$ points.
In the unrefined limit $u_1=p_3$ we have $Z_m=1$ at the circles $1$ and $2$ and $Z_m=(p_3;p_3)_{\infty}^{-m}$ at the circle $3$.
Then the sum over the fluxes gives $\prod_{k=1}^{m-1}(1-p_3^k)^{m-k}$ for $m\le4$ at $(p_1,p_2,p_3)=(\frac27,\frac{3}{11},\frac{5}{13})$, so that (\ref{C}) gives (\ref{unrefined}).
For $u_1=p_1$ the same holds with the circles $1$ and $3$ exchanged.

Table \ref{tab_tests_M5} lists the tests of the three formulas.
\begin{table}[htbp]
\centering
\footnotesize
\renewcommand{\arraystretch}{1.25}
\setlength{\tabcolsep}{3pt}
\begin{tabular}{@{}>{\raggedright\arraybackslash}p{3.8cm}>{\raggedright\arraybackslash}p{4.8cm}>{\raggedright\arraybackslash}p{6.0cm}@{}}
\hline
formula & test & range \\ \hline
Higgsed Nekrasov partition function (\ref{A}) & expansions of \cite{Kim:2013nva} & identical through $q^2$ for all $m$ and through $q^3$ for $m=2,3$ \\
 & series of \cite{Imamura:2022aua} from the ABJM theory & identical for $m=2,\cdots,5$ through the third order in $p_i$ \\
 & symmetries under the permutations of $p_i$ and under $u_1\leftrightarrow u_2$ & identical for $m\le20$ through $q^{20}$ \\ \hline
5d Coulomb branch integral (\ref{B}) & agreement with (\ref{A}) & identical for $m=2,3,4,5$ through $q^{18}$, $q^{14}$, $q^{12}$ and $q^{10}$, respectively \\
 & the term of degree $3$ in (\ref{corr4}) & identical for $m\le6$ \\ \hline
$\mathbb{CP}^2$ flux sum (\ref{C}) & agreement with (\ref{A}) & identical for $m=2,3,4$ through $q^{17}$, $q^{9}$ and $q^{4}$, respectively \\
 & & numerical with relative differences below $10^{-13}$ for $m=3,4$ through $q^{10}$ and $q^5$ at $(y_1,y_2,y_3;y)=(\frac23,-\frac98,-\frac43;\frac35)$ and $(\frac12,-\frac89,-\frac94;\frac35)$, respectively \\
 & degree zero for $m=5$ & numerical within $2\times10^{-6}$ at $(\frac23,-\frac98,-\frac43;\frac35)$ \\
\hline
\end{tabular}
\caption{The tests of the three formulas for the M5-brane indices.}
\label{tab_tests_M5}
\end{table}

\subsubsection{Type D}
\label{app_typeD}
We evaluate the residues in (\ref{I_k_D}) numerically for $k\le3$, i.e.~through $p_3^3$, separating the degenerate poles by small deformations of the denominators.
At the order $p_3^4$ we use the integral formula (\ref{gas_SO}) instead.
For $m=4,5,6$ we obtain the part of order $p_3^2$ through $q^6$ in the grading of section \ref{sec_5d_CP2} as an exact series.
We evaluate it at $16^3$ points of the torus $(|p_1|,|p_2|,|u_2|)=(0.06,0.06,0.08)$ with about $190$ digits and reconstruct its coefficients by the discrete Fourier transform, which gives integers within $10^{-11}$.
The symmetries under the permutations of $p_i$ and under $u_1\leftrightarrow u_2$ relate each of these coefficients, except that of $(p_1p_2p_3)^2$, to coefficients of order at most $p_3^1$, which are given by the prefactor (\ref{A_pert_D}) and the first order term (\ref{Z1_D}).
All these $70$ relations hold for $m=4,5,6$.
The coefficient of $(p_1p_2p_3)^2$ agrees with the unrefined limit, in which (\ref{A_D}) becomes (\ref{W_D}) with $p_1$ replaced by $p_3$.
In addition, at $(p_1,u_2)=(0.23,0.17)$ the symmetry under $p_2\leftrightarrow p_3$ holds through $p_3^3$ within $10^{-24}$ for $m=4,5,6$.
The symmetry under $u_1\leftrightarrow u_2$ holds there through $p_3^3$ within $10^{-19}$ for $m=4,5$.
The symmetries relate every coefficient of order at least $p_3^3$ through $q^6$ to one of order at most $p_3^2$, from which we obtain Table \ref{tab_D}.
Table \ref{tab_tests_D} lists the tests.
Table \ref{tab_D} shows the expansions of (\ref{A_D}) for $m=4,5,6$ and of the supergravity index (\ref{D_inf}) through $q^6$ in the variables of Table \ref{tab_KKKL}.
For the defects we evaluate $Z^{SO(2m)}$ at Coulomb branch parameters shifted from the points (\ref{w_D_rho}) by $10^{-16}$, with $(p_1,p_2)=(0.23,0.31)$ and the flavor fugacities $(y_1,y_2,y_3,y_4)=(e^{-0.57},e^{-0.21},e^{-0.34},e^{-0.83})$.

\begin{table}[htbp]
\centering
\footnotesize
\renewcommand{\arraystretch}{1.25}
\setlength{\tabcolsep}{3pt}
\begin{tabular}{@{}>{\raggedright\arraybackslash}p{3.8cm}>{\raggedright\arraybackslash}p{4.8cm}>{\raggedright\arraybackslash}p{6.0cm}@{}}
\hline
formula & test & range \\ \hline
Higgsed $SO(2m)$ instanton partition function (\ref{A_D}) & $(\cI^{2\,\mathrm{M5}}/\cI^{1\,\mathrm{M5}})^2$ and $\cI^{4\,\mathrm{M5}}/\cI^{1\,\mathrm{M5}}$ for $D_2=A_1\times A_1$ and $D_3=A_3$ & identical through $q^6$, numerical through $p_3^4$ within $10^{-29}$ at $(p_1,p_2,u_2)=(0.23,0.31,0.17)$ \\
 & symmetries under the permutations of $p_i$ and under $u_1\leftrightarrow u_2$ & identical for the $70$ relations at the order $p_3^2$ through $q^6$ for $m=4,5,6$, numerical through $p_3^3$ within $10^{-19}$ at $(p_1,u_2)=(0.23,0.17)$ \\
 & supergravity index (\ref{D_inf}) for large $m$ & identical through $q^6$ for $m=7,8$, numerical through $p_3^4$ within $10^{-18}$ at $(p_1,p_2,u_2)=(0.23,0.31,0.17)$ with $u_2^{m-1}=10^{-40}$ \\
 & vacuum character (\ref{W_D}) for $u_2\rightarrow p_1$ and for $u_1\rightarrow p_3$ & numerical through $p_3^4$ for $m=4,5$ and for $m=2,\cdots,6$, respectively, at $(p_1,p_2)=(0.23,0.31)$ \\
 & expansion (\ref{RP2}) & identical at the first order in $p_3$, numerical through $p_3^4$ within $10^{-14}$ at $(p_1,p_2,u_2)=(0.23,0.31,0.17)$ \\
 & $\cI^{D_2}_{\tau}$ and $\cI^{2\,\mathrm{M5}}/\cI^{1\,\mathrm{M5}}$ with the fugacities squared & identical prefactors, numerical through $p_3^4$ within $10^{-27}$ at $(p_1,p_2,u_2)=(0.23,0.31,0.17)$ \\
defect index (\ref{A_D_rho}) & $Z^{SO(4)}$ and $Z^{SO(6)}$ at generic $w_a$ and those of type A for $D_2=A_1\times A_1$ and $D_3=A_3$ & numerical through $p_3^3$ and $p_3^2$ within $10^{-45}$ at $u_2=0.17$ \\
 & vacuum character (\ref{A_D_rho_W}) for $u_2\rightarrow p_1$ & numerical through $p_3^2$ for all the partitions with $m=4$ \\
 & (\ref{A_D_rho_semi}) for $u_1\rightarrow p_3$ & numerical through $p_3^2$ for the nine partitions with $m=4$ other than $[5,3]$ \\
\hline
\end{tabular}
\caption{The tests of the formulas (\ref{A_D}) and (\ref{A_D_rho}) for the theories of type D.}
\label{tab_tests_D}
\end{table}

\begin{table}[htbp]
{\renewcommand{\arraystretch}{1.0}
\setlength{\tabcolsep}{4pt}
\centering
\begin{tabular}{>{\footnotesize}c>{\footnotesize\raggedright\arraybackslash}p{0.92\textwidth}}
\hline
$m$ & $\cI^{D_m}$ \\ \hline
$4$ & $1+y^{2}q^{2}+\bigl(y^{2}\chi_{[1,0]}-y\chi_{[0,1]}+1\bigr)q^{3}$ \\
 & $+\bigl(3y^{4}+y^{2}\chi_{[2,0]}-y(\chi_{[1,1]}+1)+2\chi_{[1,0]}-y^{-1}\chi_{[0,1]}+y^{-2}\bigr)q^{4}$ \\
 & $+\bigl(3y^{4}\chi_{[1,0]}-3y^{3}\chi_{[0,1]}+y^{2}(\chi_{[3,0]}+3)-y(\chi_{[2,1]}+\chi_{[1,0]})+2\chi_{[2,0]}+\chi_{[0,1]}-y^{-1}(\chi_{[1,1]}+1)+y^{-2}\chi_{[1,0]}\bigr)q^{5}$ \\
 & $+\bigl(4y^{6}+4y^{4}\chi_{[2,0]}-y^{3}(4\chi_{[1,1]}+4)+y^{2}(\chi_{[4,0]}+8\chi_{[1,0]})-y(\chi_{[3,1]}+\chi_{[2,0]}+4\chi_{[0,1]})+2\chi_{[3,0]}+\chi_{[1,1]}+4-y^{-1}(\chi_{[2,1]}+\chi_{[1,0]})+y^{-2}\chi_{[2,0]}\bigr)q^{6}+\mathcal{O}(q^{7})$ \\
\hline
$5$ & $1+y^{2}q^{2}+\bigl(y^{2}\chi_{[1,0]}-y\chi_{[0,1]}+1\bigr)q^{3}$ \\
 & $+\bigl(2y^{4}+y^{2}\chi_{[2,0]}-y(\chi_{[1,1]}+1)+2\chi_{[1,0]}-y^{-1}\chi_{[0,1]}+y^{-2}\bigr)q^{4}$ \\
 & $+\bigl(y^{5}+2y^{4}\chi_{[1,0]}-2y^{3}\chi_{[0,1]}+y^{2}(\chi_{[3,0]}+2)-y(\chi_{[2,1]}+\chi_{[1,0]})+2\chi_{[2,0]}+\chi_{[0,1]}-y^{-1}(\chi_{[1,1]}+1)+y^{-2}\chi_{[1,0]}\bigr)q^{5}$ \\
 & $+\bigl(3y^{6}+y^{5}\chi_{[1,0]}+y^{4}(3\chi_{[2,0]}-\chi_{[0,1]})-y^{3}(3\chi_{[1,1]}+2)+y^{2}(\chi_{[4,0]}+6\chi_{[1,0]})-y(\chi_{[3,1]}+\chi_{[2,0]}+3\chi_{[0,1]})+2\chi_{[3,0]}+\chi_{[1,1]}+3-y^{-1}(\chi_{[2,1]}+\chi_{[1,0]})+y^{-2}\chi_{[2,0]}\bigr)q^{6}+\mathcal{O}(q^{7})$ \\
\hline
$6$ & $1+y^{2}q^{2}+\bigl(y^{2}\chi_{[1,0]}-y\chi_{[0,1]}+1\bigr)q^{3}$ \\
 & $+\bigl(2y^{4}+y^{2}\chi_{[2,0]}-y(\chi_{[1,1]}+1)+2\chi_{[1,0]}-y^{-1}\chi_{[0,1]}+y^{-2}\bigr)q^{4}$ \\
 & $+\bigl(2y^{4}\chi_{[1,0]}-2y^{3}\chi_{[0,1]}+y^{2}(\chi_{[3,0]}+2)-y(\chi_{[2,1]}+\chi_{[1,0]})+2\chi_{[2,0]}+\chi_{[0,1]}-y^{-1}(\chi_{[1,1]}+1)+y^{-2}\chi_{[1,0]}\bigr)q^{5}$ \\
 & $+\bigl(4y^{6}+3y^{4}\chi_{[2,0]}-y^{3}(3\chi_{[1,1]}+3)+y^{2}(\chi_{[4,0]}+6\chi_{[1,0]})-y(\chi_{[3,1]}+\chi_{[2,0]}+3\chi_{[0,1]})+2\chi_{[3,0]}+\chi_{[1,1]}+3-y^{-1}(\chi_{[2,1]}+\chi_{[1,0]})+y^{-2}\chi_{[2,0]}\bigr)q^{6}+\mathcal{O}(q^{7})$ \\
\hline
$\infty$ & $1+y^{2}q^{2}+\bigl(y^{2}\chi_{[1,0]}-y\chi_{[0,1]}+1\bigr)q^{3}$ \\
 & $+\bigl(2y^{4}+y^{2}\chi_{[2,0]}-y(\chi_{[1,1]}+1)+2\chi_{[1,0]}-y^{-1}\chi_{[0,1]}+y^{-2}\bigr)q^{4}$ \\
 & $+\bigl(2y^{4}\chi_{[1,0]}-2y^{3}\chi_{[0,1]}+y^{2}(\chi_{[3,0]}+2)-y(\chi_{[2,1]}+\chi_{[1,0]})+2\chi_{[2,0]}+\chi_{[0,1]}-y^{-1}(\chi_{[1,1]}+1)+y^{-2}\chi_{[1,0]}\bigr)q^{5}$ \\
 & $+\bigl(3y^{6}+3y^{4}\chi_{[2,0]}-y^{3}(3\chi_{[1,1]}+3)+y^{2}(\chi_{[4,0]}+6\chi_{[1,0]})-y(\chi_{[3,1]}+\chi_{[2,0]}+3\chi_{[0,1]})+2\chi_{[3,0]}+\chi_{[1,1]}+3-y^{-1}(\chi_{[2,1]}+\chi_{[1,0]})+y^{-2}\chi_{[2,0]}\bigr)q^{6}+\mathcal{O}(q^{7})$ \\
\hline
\end{tabular}
\caption{The expansions of the indices $\cI^{D_m}$ given by the formula (\ref{A_D}) for $m=4,5,6$, computed through the order $p_3^2$ and completed by the symmetries, and of the supergravity index (\ref{D_inf}).}
\label{tab_D}
}
\end{table}

The coefficients are Laurent polynomials in $y$ and $y_{\ell}$ with integer coefficients.
For $m\le6$ the expansions agree with that of the supergravity index (\ref{D_inf}) through $q^{m-1}$.
The difference starts with $q^my^m=u_1^m$, the image of the weight $u_2^m$ of the BPS operator of the Pfaffian under $u_1\leftrightarrow u_2$.
For $m=7,8$ they agree with (\ref{D_inf}) through $q^6$.

\subsection{M5-brane giant graviton expansion}
\label{app_fwd}
\label{app_M2}
We compute $\cI^{N\,\mathrm{M2}}$ from the sum over the flux sectors (\ref{mono_form}), with the integrals over $s_i$ taken exactly as the averages over roots of unity.
At each order in $\varepsilon$ only finitely many negative fluxes contribute, since they carry the weights $x_3^{|m_i|}$.
The integrand does not change when the smallest non-negative flux or a difference of two adjacent non-negative fluxes exceeds a bound,
so that the sums over them are geometric series with the denominators $1-x_4^k$, where $k\le N$ is the number of the eigenvalues whose fluxes are shifted.
Hence the part of $\cI^{N\,\mathrm{M2}}$ of degree $d$ in $x_1$, $x_2$ and $x_3$ has the form
\begin{align}
\label{rational_M2}
\cI^{N\,\mathrm{M2}}\Bigr|_{\textrm{degree }d}&=\frac{P^{(d)}_N(x_4)}{(x_4;x_4)_N},
\end{align}
where $P^{(d)}_N(x_4)$ is a polynomial in $x_4$ whose coefficients are homogeneous polynomials of degree $d$ in $x_1$, $x_2$ and $x_3$.
We have computed $P^{(d)}_N$ for $N\le5$ with $d\le6$ and for $N=6$ with $d\le4$.
The results reproduce (\ref{I1}) for $N=1$.
For $N=2,3,4$ they reproduce through the degree $4$ and through $x_4^{30}$ the symmetric product limit (\ref{solvable}) with $x_3\leftrightarrow x_4$ at $x_3=0$.
For $N=2,3,4$ they are symmetric under $x_1\leftrightarrow x_3$ through the degrees $6$, $6$ and $5$, under $x_1\leftrightarrow x_2$ through the degrees $4$, $4$ and $5$ and under $x_3\leftrightarrow x_4$ through the degrees $5$, $4$ and $4$, respectively.
These exchange the fugacities entering (\ref{mono_form}) in different ways and generate the permutations of $x_a$.

Since the three formulas agree with each other and the M2-brane indices are symmetric under the permutations of $x_a$,
the Coulomb branch, Higgs branch and dibaryon expansions are the same identity for the same functions $\cI^{m\,\mathrm{M5}}$.
Hence it suffices to test one of them with one of the formulas.
We test the Coulomb branch expansion (\ref{GG}) with $a=4$ and the formula (\ref{A}).
The Higgs branch expansion with the formula (\ref{B}) also holds for $m\le3$ and $N\le4$ through the degree $3$.
The dibaryon expansion with the formula (\ref{C}) also holds for $m\le2$ and $N\le5$ through the degree $4$.
We do not list these tests, since (\ref{B}) and (\ref{C}) agree with (\ref{A}).
For the dibaryon expansion we take $(a,b,c)=(1,4,2)$ and $(9,1,5)$ instead of $(4,9,5)$ in (\ref{eps}), so that the poles of the integrand of (\ref{C}) at $w_a/w_b=(p_3/p_1)^{\beta}$ are far from the unit torus.
We evaluate (\ref{C}) numerically as in appendix \ref{app_KKKL} at $28$ values of $u_1$ on a circle, from which its coefficients of $\varepsilon^du_1^j$ with $d\le4$ are integers within $2\times10^{-4}$.
We find that, for $m\le4$ with $d\le6$, $m=5$ with $d\le5$, $m=6$ with $d\le4$, $m=7,8$ with $d\le3$ and $9\le m\le12$ with $d\le2$, the part of degree $d$ of the series of (\ref{A}) has the form
\begin{align}
\label{rational_M5}
\cI^{m\,\mathrm{M5}}\Bigr|_{\textrm{degree }d}&=\frac{L^{(d)}_m(u_1)}{(u_1;u_1)_m},
\end{align}
where $L^{(d)}_m$ is a Laurent polynomial in $u_1$ whose highest power is $u_1^{md}$.
We reconstruct the coefficients at each degree as these rational functions and continue them to $u_1=x_4^{-1}$.
By the form (\ref{rational_M5}) the $m$-th term of (\ref{GG}) starts at $x_4^{m(N-d)+\frac{m(m+1)}{2}}$ at the degree $d$, so that at each order only finitely many $m$ contribute.
We include the terms with $m\le n$.
Then the difference of the two sides of (\ref{GG}) starts exactly at the power $x_4^{(n+1)(N-d)+\frac{(n+1)(n+2)}{2}}$ at which the term with $m=n+1$ starts.
We have confirmed this whenever the computed terms cover this power, for $N\le6$ with $d\le4$ and for $N\le5$ with $d\le6$, up to $x_4^{40}$.
The same holds at the second point and, for $N\le5$, at $(a,b,c)=(1,4,2)$ and $(9,1,5)$, where we use the series of (\ref{A}) through $u_1^{26-d}$.
These orders include the corrections (\ref{corr4}).
For $N=0$ the test is that of the sum rule (\ref{GG_sum}).
For $d>N$ the terms with small $m$ contain negative powers of $x_4$, which cancel among different $m$.

For the theories of type D we test the expansion (\ref{GG_RP2}) for $N\le4$.
The indices $\cI^{N\,\mathbb{RP}^2}$ on its left-hand side are given by (\ref{I_RP2}) for $N=1$ and by the coefficients of $\Lambda^N$ of (\ref{GC_RP2}) for $N=2,3,4$.
We expand both sides in $x_1$, $x_2$ and $x_3$ through the total degree $7$ in $x_1$ and $x_2$ and the first order in $x_3$, where the instanton part is (\ref{Z1_D}).
We evaluate the coefficients at $x_4=0.3$ and at $x_4=0.55$ with the terms of $m\le26$ and $m\le40$, respectively.
The two sides agree within $10^{-104}$, while with $\cI^{D_m^{\pm}}$ replaced by $\cI^{D_m}$ they differ already at the zeroth order in $x_1$, $x_2$ and $x_3$.
In the half-BPS limit $x_1,x_2,x_3\rightarrow0$ the grand canonical index (\ref{GC_RP2}) is $\PE[\Lambda+\Lambda^2x_4^2/(1-x_4^2)]$.
In this limit the expansion (\ref{GG_RP2}) for $N=0$ and $N=1$ is Euler's identity
\begin{align}
(x_4^2;x_4^2)_{\infty}&=\sum_{m=0}^{\infty}\frac{(-1)^mx_4^{m(m+1)}}{(x_4^2;x_4^2)_m}.
\nonumber
\end{align}

We obtain the expansions of $\cI^{N\,\mathbb{RP}^2}$ from the grand canonical index (\ref{GC_RP2}).
Its orders $x_3^0$ and $x_3^1$ are given exactly by the prefactor and by (\ref{Z1_D}).
At the order $x_3^2$ we evaluate the residues in (\ref{I_k_D}) as in appendix \ref{app_typeD}, with $u_2=x_4^{-1}$ and with $u_2^m$ replaced by $\Lambda$.
We take $8^3\times10$ points of the torus $(|x_1|,|x_2|,|x_4|,|\Lambda|)=(0.031,0.027,0.043,0.05)$ and reconstruct the coefficients through the total degree $6$ in $x_1$, $x_2$ and $x_4$ by the discrete Fourier transform, which gives integers within $10^{-8}$.
The torus $(0.023,0.029,0.037,0.041)$ gives the same integers.
At these three orders the coefficient of $\Lambda$ is identical to (\ref{I_RP2}) through the total degree $8$ in $x_a$.
For each $N\le5$ the coefficients of $\Lambda^N$ satisfy all the $79$ relations among the computed terms which follow from the symmetry under the permutations of $x_1$, $x_2$ and $x_3$, of which $43$ involve the order $x_3^2$.
With this symmetry the three orders give $\cI^{N\,\mathbb{RP}^2}$ through the total degree $8$ in $x_a$.
We set $x_a=q^{1/4}\xi_a$, so that $\xi_1\xi_2\xi_3\xi_4=1$ and the part of degree $n$ in $x_a$ is the coefficient of $q^{n/4}$.
We write this coefficient as a homogeneous polynomial of degree $n$ in $\xi_a$ in terms of $\xi_4$ and the Schur polynomials $s_{\lambda}$ of $\xi_1$, $\xi_2$ and $\xi_3$.
For example, $s_{1}=\xi_1+\xi_2+\xi_3$, $s_{11}=\xi_1\xi_2+\xi_1\xi_3+\xi_2\xi_3$ and $s_{111}=\xi_1\xi_2\xi_3$.
Table \ref{tab_RP2} shows the expansions for $N\le4$ and that of (\ref{I_inf_RP2}) through $q^{3/2}$.
For $N\le4$ they agree with that of (\ref{I_inf_RP2}) through $q^{N/4}$.

\begin{table}[htbp]
{\renewcommand{\arraystretch}{1.0}
\setlength{\tabcolsep}{4pt}
\centering
\begin{tabular}{>{\footnotesize}c>{\footnotesize\raggedright\arraybackslash}p{0.92\textwidth}}
\hline
$N$ & $\cI^{N\,\mathbb{RP}^2}$ \\ \hline
$1$ & $1+s_{1}q^{1/4}+s_{2}q^{1/2}+\bigl(s_{3}-\xi_4s_{11}\bigr)q^{3/4}$ \\
 & $+\bigl(s_{4}-\xi_4(s_{21}+s_{111})\bigr)q$ \\
 & $+\bigl(s_{5}-\xi_4(s_{31}+s_{211})+\xi_4^{2}s_{111}\bigr)q^{5/4}$ \\
 & $+\bigl(s_{6}-\xi_4(s_{41}+s_{311})+2\xi_4^{2}s_{211}\bigr)q^{3/2}+\mathcal{O}(q^{7/4})$ \\
\hline
$2$ & $1+s_{1}q^{1/4}+\bigl(2s_{2}+\xi_4^{2}\bigr)q^{1/2}+\bigl(2s_{3}+s_{21}-\xi_4s_{11}+\xi_4^{2}s_{1}\bigr)q^{3/4}$ \\
 & $+\bigl(3s_{4}+s_{31}+s_{22}-\xi_4(2s_{21}+2s_{111})+\xi_4^{2}s_{2}+\xi_4^{4}\bigr)q$ \\
 & $+\bigl(3s_{5}+2s_{41}+s_{32}-\xi_4(3s_{31}+s_{22}+4s_{211})+\xi_4^{2}(s_{3}+s_{111})-\xi_4^{3}s_{11}+\xi_4^{4}s_{1}\bigr)q^{5/4}$ \\
 & $+\bigl(4s_{6}+2s_{51}+2s_{42}-\xi_4(4s_{41}+2s_{32}+6s_{311}+2s_{221})+\xi_4^{2}(s_{4}+4s_{211})-\xi_4^{3}(s_{21}+2s_{111})+\xi_4^{4}s_{2}+\xi_4^{6}\bigr)q^{3/2}+\mathcal{O}(q^{7/4})$ \\
\hline
$3$ & $1+s_{1}q^{1/4}+\bigl(2s_{2}+\xi_4^{2}\bigr)q^{1/2}+\bigl(3s_{3}+s_{21}-\xi_4s_{11}+2\xi_4^{2}s_{1}\bigr)q^{3/4}$ \\
 & $+\bigl(4s_{4}+2s_{31}+2s_{22}-\xi_4(2s_{21}+2s_{111})+\xi_4^{2}(3s_{2}+s_{11})+\xi_4^{4}\bigr)q$ \\
 & $+\bigl(5s_{5}+4s_{41}+3s_{32}+s_{221}-\xi_4(4s_{31}+s_{22}+5s_{211})+\xi_4^{2}(4s_{3}+2s_{21}+s_{111})-2\xi_4^{3}s_{11}+2\xi_4^{4}s_{1}\bigr)q^{5/4}$ \\
 & $+\bigl(7s_{6}+5s_{51}+6s_{42}+s_{411}+s_{33}+s_{321}+s_{222}-\xi_4(6s_{41}+4s_{32}+10s_{311}+4s_{221})+\xi_4^{2}(5s_{4}+3s_{31}+s_{22}+4s_{211})-\xi_4^{3}(4s_{21}+4s_{111})+\xi_4^{4}(3s_{2}+s_{11})+\xi_4^{6}\bigr)q^{3/2}+\mathcal{O}(q^{7/4})$ \\
\hline
$4$ & $1+s_{1}q^{1/4}+\bigl(2s_{2}+\xi_4^{2}\bigr)q^{1/2}+\bigl(3s_{3}+s_{21}-\xi_4s_{11}+2\xi_4^{2}s_{1}\bigr)q^{3/4}$ \\
 & $+\bigl(5s_{4}+2s_{31}+2s_{22}-\xi_4(2s_{21}+2s_{111})+\xi_4^{2}(4s_{2}+s_{11})+2\xi_4^{4}\bigr)q$ \\
 & $+\bigl(6s_{5}+5s_{41}+4s_{32}+s_{221}-\xi_4(4s_{31}+s_{22}+5s_{211})+\xi_4^{2}(6s_{3}+4s_{21}+s_{111})-2\xi_4^{3}s_{11}+3\xi_4^{4}s_{1}\bigr)q^{5/4}$ \\
 & $+\bigl(9s_{6}+7s_{51}+9s_{42}+s_{411}+2s_{33}+2s_{321}+2s_{222}-\xi_4(7s_{41}+4s_{32}+11s_{311}+4s_{221})+\xi_4^{2}(9s_{4}+7s_{31}+4s_{22}+5s_{211})-\xi_4^{3}(5s_{21}+5s_{111})+\xi_4^{4}(6s_{2}+s_{11})+2\xi_4^{6}\bigr)q^{3/2}+\mathcal{O}(q^{7/4})$ \\
\hline
$\infty$ & $1+s_{1}q^{1/4}+\bigl(2s_{2}+\xi_4^{2}\bigr)q^{1/2}+\bigl(3s_{3}+s_{21}-\xi_4s_{11}+2\xi_4^{2}s_{1}\bigr)q^{3/4}$ \\
 & $+\bigl(5s_{4}+2s_{31}+2s_{22}-\xi_4(2s_{21}+2s_{111})+\xi_4^{2}(4s_{2}+s_{11})+2\xi_4^{4}\bigr)q$ \\
 & $+\bigl(7s_{5}+5s_{41}+4s_{32}+s_{221}-\xi_4(4s_{31}+s_{22}+5s_{211})+\xi_4^{2}(7s_{3}+4s_{21}+s_{111})-2\xi_4^{3}s_{11}+4\xi_4^{4}s_{1}\bigr)q^{5/4}$ \\
 & $+\bigl(11s_{6}+8s_{51}+10s_{42}+s_{411}+2s_{33}+2s_{321}+2s_{222}-\xi_4(7s_{41}+4s_{32}+11s_{311}+4s_{221})+\xi_4^{2}(12s_{4}+9s_{31}+5s_{22}+5s_{211})-\xi_4^{3}(5s_{21}+5s_{111})+\xi_4^{4}(9s_{2}+2s_{11})+3\xi_4^{6}\bigr)q^{3/2}+\mathcal{O}(q^{7/4})$ \\
\hline
\end{tabular}
\caption{The expansions of the indices $\cI^{N\,\mathbb{RP}^2}$ given by (\ref{GC_RP2}) for $N=1,\cdots,4$, computed through the order $x_3^2$ and completed by the symmetry, and of the index (\ref{I_inf_RP2}).}
\label{tab_RP2}
}
\end{table}

We also test the expansion (\ref{GG_RP2}) at the order $x_3^2$.
On its left-hand side we expand the term of $Z^{SO(2m)}$ of the order $x_3^2$ in $\Lambda$ by the discrete Fourier transform on the circle $|\Lambda|=0.05$, and on its right-hand side we evaluate it at $\Lambda=\pm x_4^{-m}$.
Through the degree $4$ in $x_1$ and $x_2$ the two sides agree within $10^{-23}$ for $N\le4$ at $x_4=0.3$ and at $x_4=0.55$, with the terms of $m\le20$ and $m\le26$, respectively.
These degrees include the range of Table \ref{tab_RP2}.

\subsection{M2-brane giant graviton expansion}
\label{app_inv}
For the M2-brane giant graviton expansion (\ref{inv}) we continue the coefficients (\ref{rational_M2}) of $\cI^{N\,\mathrm{M2}}$ to $x_4=u_1^{-1}$ as
\begin{align}
\label{Ihat}
\widehat{\cI}^{N\,\mathrm{M2}}\Bigr|_{\textrm{degree }d}&=(-1)^N\,u_1^{\frac{N(N+1)}{2}}\,\frac{P^{(d)}_N(u_1^{-1})}{(u_1;u_1)_N}
\end{align}
and expand them in $u_1$. For example, $1/(1-x_4)$ becomes $-u_1/(1-u_1)$.
Then $\widehat{\cI}^{N\,\mathrm{M2}}$ at the degree $d$ starts at $u_1^{N(N+1)/2-\deg P^{(d)}_N}$.
Hence the $N$-th term of (\ref{inv}) starts at $u_1^{mN+N(N+1)/2-\deg P^{(d)}_N}$.
For $N=1$ we have $\deg P^{(d)}_1=\lfloor 2d/3\rfloor$ from the closed form (\ref{I1}).
In the computed range $\deg P^{(d)}_N\le(N-1)d$ for $N\ge2$, so that there the $N$-th term of (\ref{inv}) starts at $u_1^{mN+N(N+1)/2-(N-1)d}$ or higher.
For $m\ge1$ the leading finite $m$ correction at the degree $d$ is the leading term of the term with $N=1$, which is of order $u_1^{m+1-\lfloor 2d/3\rfloor}$.
We compare $\sum_Nu_1^{mN}\widehat{\cI}^{N\,\mathrm{M2}}$ with the series of $\cI^{m\,\mathrm{M5}}/\cI^{\infty\,\mathrm{M5}}$ obtained from the formula (\ref{A}) through $u_1^{30-d}$ for $m=0,1,\cdots,12$ with $d\le6$.
The two sides agree in the whole range in which the computed terms suffice, i.e.~below the onset of the term with $N=7$ for $d\le4$ and of that with $N=6$ for $d=5,6$.
These are $1894$ coefficients, of which $106$ are for $m=0$ and $142$ for $m=1$.
For $m\le5$ the same holds through $u_1^{32-d}$.
At the second point the same terms confirm $1593$ coefficients through $u_1^{26-d}$.
At $(a,b,c)=(1,4,2)$ and $(9,1,5)$ the terms with $N\le5$ confirm $1538$ coefficients each.
With the terms $N\le n$ the difference of the two sides starts exactly at the power at which the term with $N=n+1$ starts, in all the $520$ cases $(m,d,n)$ except three with $m=0$.
The same holds at the other three points, with the same three exceptions.
In these three cases the terms with $N=1,2$ at $u_1^{-2}$ for $d=5$ and those with $N=1,3$ at $u_1^{-3}$ for $d=6$ cancel each other.
The confirmed range includes the part divisible by $e_3(\mathbf{p})$, which consists of $\binom{d-1}{2}$ monomials at the degree $d$ in $p_i$ and is not fixed by the symmetric product limit (section \ref{sec_inv_analytic}).

In the grading of section \ref{sec_5d_CP2} the difference between $\cI^{m\,\mathrm{M5}}$ and $\cI^{\infty\,\mathrm{M5}}$, which starts at $q^{m+1}$ (appendix \ref{app_KKKL}), is given by the term of a single M2-brane giant graviton,
\begin{align}
\label{KKKL_diff}
\cI^{m\,\mathrm{M5}}&=\cI^{\infty\,\mathrm{M5}}\bigl(1+u_1^m\,\widehat{\cI}^{1\,\mathrm{M2}}\bigr)+\mathcal{O}(q^{2m+3}),
\\
\widehat{\cI}^{1\,\mathrm{M2}}&=-\frac{u_1}{1-u_1}\,\frac{(u_1u_2;u_2)_{\infty}}{(u_2/u_1;u_2)_{\infty}}\prod_{i=1}^{3}\frac{(u_2/p_i;u_2)_{\infty}}{(p_i;u_2)_{\infty}},
\end{align}
where $\widehat{\cI}^{1\,\mathrm{M2}}$ is (\ref{I1}) at $x_4=u_1^{-1}$ continued by the formula (\ref{Ihat}).
For $m\le20$ it holds through $q^{20}$.
For $m\le8$ the two sides differ at $q^{2m+3}$, where the term of two M2-brane giant gravitons starts.
Table \ref{tab_tests_GG} summarizes the tests of the giant graviton expansions.
\begin{table}[htbp]
\centering
\footnotesize
\renewcommand{\arraystretch}{1.25}
\setlength{\tabcolsep}{3pt}
\begin{tabular}{@{}>{\raggedright\arraybackslash}p{4.4cm}>{\raggedright\arraybackslash}p{3.4cm}>{\raggedright\arraybackslash}p{6.8cm}@{}}
\hline
statement & formula & range \\ \hline
M5-brane giant graviton expansion (\ref{GG}) for $a=4$ & (\ref{A}) & identical for $N\le5$ through the degree $6$ and for $N=6$ through the degree $4$, up to $x_4^{40}$ \\
M2-brane giant graviton expansion (\ref{inv}) & (\ref{A}) & identical for $1894$ coefficients with $m\le12$ and $d\le6$ through $u_1^{30-d}$, of which $106$ for $m=0$ and $142$ for $m=1$ \\
term of a single M2-brane giant graviton (\ref{KKKL_diff}) & (\ref{A}) & identical for $m\le20$ through $q^{20}$ \\
expansion (\ref{GG_RP2}) for $N\le4$ & (\ref{A_D}) & numerical at $x_4=0.3$ and $x_4=0.55$ through the degree $7$ in $x_1$ and $x_2$ and the first order in $x_3$ within $10^{-104}$ and through the degree $4$ in $x_1$ and $x_2$ at the order $x_3^2$ within $10^{-23}$ \\
\hline
\end{tabular}
\caption{The tests of the giant graviton expansions.}
\label{tab_tests_GG}
\end{table}

\subsection{Grand canonical index}
\label{app_gc}
In this subsection we test the formula (\ref{M2_DT}) for the grand canonical index of the M2-branes against the full indices, in the Coulomb limit and in the symmetric product limit, by the symmetry under $x_3\leftrightarrow x_4$ and at its poles.
We compare (\ref{M2_DT_N}) with the indices $\cI^{N\,\mathrm{M2}}$ of appendix \ref{app_M2} at the points (\ref{eps}) with numerical values of $x_4$.
At these points $q^{|\pi|}W_{\pi}(x_1,x_2,x_4)$ starts at $\varepsilon^{|\pi|}$ for $|\pi|\le10$.
Assuming this for all $\pi$, we include the plane partitions with $|\pi|\le d$ at the degree $d$.
\begin{table}[htbp]
\centering
\footnotesize
\renewcommand{\arraystretch}{1.25}
\setlength{\tabcolsep}{3pt}
\begin{tabular}{@{}>{\raggedright\arraybackslash}p{3.0cm}>{\raggedright\arraybackslash}p{6.0cm}>{\raggedright\arraybackslash}p{5.6cm}@{}}
\hline
statement & test & range \\ \hline
formula (\ref{M2_DT}) & M2-brane indices, without the series of (\ref{A}) & identical for $N\le5$ through the degree $6$ and for $N=6$ through the degree $4$ at $x_4=7$, $x_4=1234567$ and $60$ random residues of $x_4$ \\
 & symmetry under $x_3\leftrightarrow x_4$, which is not manifest & identical for $N\le6$ through $x_3^5$ and $x_4^5$ as rational functions of $(x_1,x_2,x_4)$ \\
Coulomb limit (\ref{Coulomb_DT}) & identity of the sums over the plane partitions & identical through $x_3^3$ as rational functions of $(x_1/x_2,x_4,\Lambda)$, and through $x_3^6$ at $(x_4,x_1/x_2)=(\frac27,\frac{33}{25})$ for all $\Lambda$ and at $(x_1/x_2,x_4,\Lambda)=(\frac{107}{19},\frac{37}{109},\frac{43}{2})$, $(\frac{79}{61},\frac{89}{71},\frac{41}{97})$ and $(\frac{5}{43},\frac{79}{3},\frac{19}{97})$ \\
symmetric product limit (\ref{sym_DT}) & identity of the sums over the plane partitions & identical through $x_3^7$ at $(\Lambda,x_1,x_2)=(\frac{71}{97},\frac{103}{7},\frac{67}{47})$, $(\frac{13}{103},\frac{67}{71},\frac{73}{17})$ and $(\frac{2}{103},\frac{31}{43},\frac{71}{89})$ \\ \hline
\end{tabular}
\caption{The tests of the formula for the grand canonical index.}
\label{tab_tests_GC}
\end{table}

In the Coulomb limit $x_1,x_2\rightarrow0$ with $x_3$ and $x_4$ fixed, $q$ vanishes, but the sum over the plane partitions in (\ref{M2_DT}) does not truncate, since $x_3$ counts the removed atoms.
Since $q^{|\pi|}=x_3^{|\pi|}(x_1x_2x_4)^{|\pi|}$, the factor $q^{|\pi|}W_{\pi}(x_1,x_2,x_4)$ becomes $x_3^{|\pi|}w_{\pi}$ with
\begin{align}
\label{w_pi}
w_{\pi}&=\lim_{\epsilon\rightarrow0}\,(\epsilon^2x_1x_2x_4)^{|\pi|}\,W_{\pi}(\epsilon x_1,\epsilon x_2,x_4),
\end{align}
which is finite for $|\pi|\le10$ and depends on $x_4$ and on the ratio $x_1/x_2$, for example $w_{\tiny\young(1)}=-1/(1-x_4)$ by the weight (\ref{W_box}).
In this limit the product over the removed atoms becomes $\prod_{k=0}^{\mathrm{ht}(\pi)-1}(1-\Lambda x_4^k)$.
The first two factors of (\ref{M2_DT}) become $\PE\bigl[\frac{\Lambda}{1-x_4}+\frac{x_3}{(1-x_3)(1-x_4)}\bigr]$.
In all our evaluations (Table \ref{tab_tests_GC}) the sum over the plane partitions is
\begin{align}
\label{Coulomb_DT}
\sum_{\pi}x_3^{|\pi|}\,w_{\pi}\prod_{k=0}^{\mathrm{ht}(\pi)-1}(1-\Lambda x_4^k)&=\PE\left[-\frac{(1-\Lambda)\,x_3}{(1-x_3)(1-x_4)}\right],
\end{align}
which does not depend on $x_1/x_2$, while the individual $w_{\pi}$ do.
Hence (\ref{M2_DT}) becomes the grand canonical Coulomb index $\PE\bigl[\frac{\Lambda}{(1-x_3)(1-x_4)}\bigr]$, i.e.~(\ref{Higgs_M2}) with $(x_1,x_2)$ replaced by $(x_3,x_4)$.

In the symmetric product limit $x_4\rightarrow0$ with $x_1$, $x_2$ and $x_3$ fixed, $q$ vanishes.
The sum over the plane partitions does not truncate in this limit either.
The factor $q^{|\pi|}W_{\pi}(x_1,x_2,x_4)$ becomes $x_3^{|\pi|}\tilde{w}_{\pi}$ with $\tilde{w}_{\pi}=\lim_{x_4\rightarrow0}(x_1x_2x_4)^{|\pi|}W_{\pi}(x_1,x_2,x_4)$, which is finite for $|\pi|\le7$.
The product over the removed atoms becomes the product $\prod_{(i,j,0)\in\pi}(1-\Lambda x_1^ix_2^j)$ over those with $k=0$.
The first two factors of (\ref{M2_DT}) become $\PE\bigl[\frac{\Lambda}{(1-x_1)(1-x_2)}+\frac{x_3(1-x_1x_2)}{(1-x_3)(1-x_1)(1-x_2)}\bigr]$.
In all our evaluations (Table \ref{tab_tests_GC}) the sum over the plane partitions is
\begin{align}
\label{sym_DT}
\sum_{\pi}x_3^{|\pi|}\,\tilde{w}_{\pi}\prod_{(i,j,0)\in\pi}(1-\Lambda x_1^ix_2^j)&=\PE\left[-\frac{(1-\Lambda)\,x_3(1-x_1x_2)}{(1-x_3)(1-x_1)(1-x_2)}\right].
\end{align}
Hence (\ref{M2_DT}) becomes the grand canonical index (\ref{solvable}) in the symmetric product limit.
Since (\ref{M2_DT}) reduces to its first factor for $x_3\rightarrow0$, this shows the symmetry under $x_3\leftrightarrow x_4$, which is not manifest in (\ref{M2_DT}), in the symmetric product limits.
Beyond these limits we have computed the coefficients of $\Lambda^Nx_3^n$ in (\ref{M2_DT}) for $N\le6$ and $n\le5$ as rational functions of $(x_1,x_2,x_4)$.
They are symmetric under $x_3\leftrightarrow x_4$ through $x_3^5$ and $x_4^5$.

For $m=0$ only the empty plane partition contributes to $C_0$ of section \ref{sec_inv_gc}.
By Nekrasov's formula (\ref{Z_DT}) we then obtain
\begin{align}
\label{Iinf_DT}
\lim_{\Lambda\rightarrow1}(1-\Lambda)\,\Xi_{\mathrm{DT}}
&=\frac{1}{Z_{\mathrm{DT}}}\PE\left[\frac{1-x_1x_2x_4}{(1-x_1)(1-x_2)(1-x_4)}-1\right]=\cI^{\infty\,\mathrm{M2}},
\end{align}
the supergravity index (\ref{I_inf}).
For $m=1$ we have $C_1=\PE[i^{AdS_4\times S^7}+i_1]$ exactly.

Table \ref{tab_tests_GC} lists the tests of the formula for the grand canonical index.

\bibliographystyle{utphys}
\bibliography{ref}

\end{document}